\documentclass{jaa}
\usepackage{natbib}
\usepackage{url}
\usepackage{graphicx}
\usepackage{amsmath}

\begin{document}\sloppy

\title{Helium in Solar Wind: A Review}

\author{Dibyendu Chakrabarty\textsuperscript{1}, Shivam Parashar\textsuperscript{1,2,*}, Yogesh\textsuperscript{3}, Aakash Gupta\textsuperscript{1,2} and Bijoy Dalal\textsuperscript{1,4}}

\affilOne{\textsuperscript{1}Physical Research Laboratory, Ahmedabad 380009, India.\\
\textsuperscript{2}Indian Institute of Technology Gandhinagar, Gandhinagar 382355, India.\\
\textsuperscript{3}Department of Physics and Astronomy, University of Iowa, Iowa City, IA 52242, USA.\\
\textsuperscript{4}Indian Institute of Geomagnetism, Navi Mumbai 410218, India.}


\twocolumn[{

\maketitle

\corres{parasharshivam820@gmail.com}


\begin{abstract}
Despite not being the most abundant species in solar wind, doubly ionized helium ($\mathrm{He}^{2+}$ or alpha particles) is considered fundamentally important to understand the solar wind formation, solar activity cycles, solar wind speed, energetic events like solar flares and coronal mass ejections, solar wind acceleration, anisotropy, heating mechanism and propagation in the heliosphere. Although many aspects of the role of helium in these processes have been investigated in the past few decades, may important aspects remain unclear. In this review, we discuss the variations in the helium abundances in the fast and slow solar wind, corotating interaction regions (CIR), interplanetary coronal mass ejection (ICME) structures, etc. We also discuss preferential heating of helium with respect to singly ionized hydrogen ($\mathrm{H}^+$ or protons), the temperature anisotropy along and across the magnetic field, and differential streaming with respect to protons in the heliosphere. The physical processes that are responsible for the variations in helium closer to the sun or in the heliosphere are also discussed based on the present day understanding. Finally, we identify the unresolved science questions and future directions for the research on the Sun and solar wind using helium as a diagnostic tracer.
\end{abstract}



}]


\pgrange{1--}
\setcounter{page}{1}
\lp{34}

\section{Introduction}
Helium is scarce on the Earth, but interestingly, it is not only the second most abundant element in the solar atmosphere and solar wind, but also in the entire observable universe. Helium is continuously synthesized in the solar core through nuclear fusion. However, this newly produced material remains confined to the radiative interior over the lifetime of the Sun and does not contribute directly to the solar wind. Instead, the helium observed in the solar atmosphere and the heliosphere originates predominantly from the primordial helium incorporated into the proto-solar nebula and subsequently mixed throughout the solar convective envelope \citep{Bochsler2000}. Consequently, the present composition of the Sun reflects both its primordial chemical composition inherited from the molecular cloud that formed the Solar System and the continuous production of helium within the core. Distinguishing between these two reservoirs is essential for understanding the origin of helium measured in the solar atmosphere and the solar wind. While nuclear fusion governs the production of helium in the solar interior, the abundance observed in the chromosphere, corona, and solar wind is controlled primarily by the transport, fractionation, and acceleration processes operating above the convection zone.

In the solar wind, helium is present predominantly as fully ionized alpha particles ($\mathrm{He}^{2+}$) and is the second most abundant species after protons (a term generally used interchangeably with singly ionized hydrogen, $\mathrm{H}^{+}$). Although helium constitutes only about $4$--$5\%$ of the solar wind by number density, it contributes nearly $25\%$ of the solar wind mass density and carries a substantial fraction of its momentum and energy flux \citep{Neugebauer1966, Robbins1970, Marsch1991}. Despite its relatively low abundance, helium plays a crucial role in heliospheric plasma dynamics \citep{Marsch1982, Kasper2007}. Unlike hydrogen, whose abundance remains comparatively uniform, helium exhibits significant spatial and temporal variability throughout the solar atmosphere and heliosphere. These variations often reflect physical processes occurring either in the solar source regions or during solar wind propagation through the heliosphere.

Helium abundance in solar wind is described as:
\begin{equation}
{A_{\rm He} = \frac{n_{\alpha}}{n_{p}} \times 100 = \frac{n_{\rm He^{2+}}}{n_{\rm H^{+}}} \times 100},
\end{equation}

Here, $\mathrm{H}^{+}$ denotes a proton and $\mathrm{He}^{2+}$ denotes an alpha particle. In the literature, $\mathrm{H}^{+}$ and H, as well as $\mathrm{He}^{2+}$ and He, are sometimes used interchangeably when defining $A_{\rm He}$, referring to the proton and alpha-particle populations, respectively. As one can see, $A_{\mathrm{He}}$ in solar wind is defined with respect to hydrogen (H+) as hydrogen constitutes roughly $95\%$ of the solar wind and is the overwhelmingly dominant plasma species. Therefore, variations in ($A_{\mathrm{He}}$) remove measurement subjectivity and can help us identify the solar source regions \citep{Geiss1970, Kasper2007, Alterman2021, Alterman2025}. Fast solar wind streams originating from coronal holes and open magnetic field regions generally exhibit enhanced helium abundances, whereas slow solar wind associated with streamer belts, active-region boundaries, and other closed-field environments is typically helium-depleted \citep{Aellig2001, Kasper2007, Alterman2025b}.

These systematic compositional differences provide important observational constraints on competing theories of slow solar wind formation. In particular, helium abundance offers a means of discriminating between models in which plasma is released from closed magnetic loops through interchange reconnection and those in which plasma escapes directly along open magnetic field lines with different magnetic expansion factors \citep{Fisk2003, Antiochos2011, Abbo2016, Alterman2025}. Extreme variations in helium abundance have also been reported. Very low helium abundances, sometimes below $1\%$, are observed in quiescent streamer cores, whereas coronal mass ejections frequently exhibit substantial helium enhancements that can exceed $30\%$ \citep{Suess2009, Fu2020, Yogesh2022, Ofman2024, Yogesh2024}.

\begin{figure}[h!]
    \centering
    \includegraphics[width=0.5\linewidth]{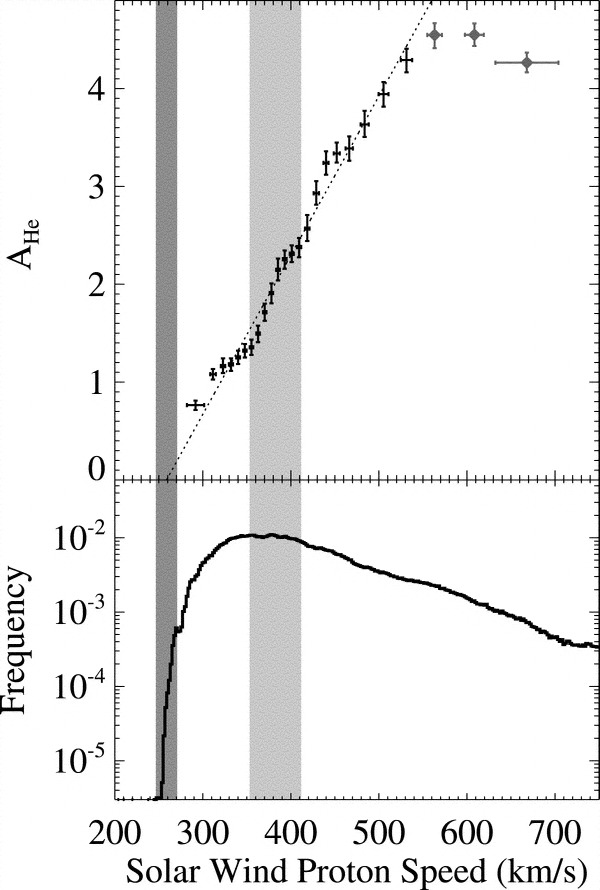}
    \caption{Helium abundance ($A_{\mathrm{He}}$) as a function of solar-wind proton speed measured by the \textit{Wind} spacecraft. Top: The constant and speed-dependent (modulated) components of $A_{\mathrm{He}}$ are shown, with the modulated component highlighted by the light-gray shaded region. The dotted line represents the best fit to the slow-wind component, excluding the three highest-speed points. The dark-gray shaded region indicates the inferred helium-vanishing speed of $259\pm12$ km s$^{-1}$. Bottom: Histogram of solar-wind proton speeds measured by \textit{Wind} over its mission, showing a decrease of approximately three orders of magnitude in observation frequency within $1\sigma$ of the helium-vanishing speed. The gray shaded regions mark the modulated component's speed range (light gray) and the helium-vanishing speed (dark gray). Reproduced by permission of the AAS. Courtesy \citet{Kasper2007}.}
    \label{fig:Kasper2007}
\end{figure}
Figure~\ref{fig:Kasper2007} shows the dependence of helium abundance ($A_{\mathrm{He}}$) on solar-wind proton speed measured by the \textit{Wind} spacecraft. The upper panel demonstrates a strong increase in $A_{\mathrm{He}}$ with increasing solar-wind speed, from helium-poor slow wind to nearly constant abundances in the fast wind. The lower panel shows the distribution of proton speeds observed during the \textit{Wind} mission, illustrating that solar-wind flows tend to approach the so-called ``Helium vanishing speed'' when the frequency of solar-wind occurrence below this speed becomes statistically negligible as helium tends to zero \citep{Kasper2007}. The light-gray shaded band ($\approx 350\text{--}410~\text{km s}^{-1}$) highlights the solar wind speed regime where the helium abundance ($A_{\text{He}}$) exhibits a statistically significant 6-month periodic modulation during solar minimum. This modulation stems from Earth's annual orbital variation across heliographic latitudes ($\pm 7.25^\circ$), where $A_{\text{He}}$ reaches a minimum at the solar equator and increases by roughly 1\% per degree toward higher latitudes. Outside this specific speed range, no significant periodic variation is detected, and $A_{\text{He}}$ is represented strictly by its baseline average \citep{Kasper2007}. Subtracting this latitudinal modulation component reveals a remarkably linear relationship between baseline $A_{\text{He}}$ and solar wind speed \citep{Kasper2007}.
The value of helium vanishing speed is $v = 259 \pm 12~\mathrm{km\,s^{-1}}$, as shown in Figure \ref{fig:Kasper2007}. This helium vanishing speed has been attributed by \citet{Kasper2007} to the influence helium exerts on the Coulomb drag in solar corona as solar wind escapes. Alpha particles are substantially heavier than protons; their escape from the corona requires efficient momentum transfer through Coulomb drag. If the proton flux becomes too small, insufficient momentum is available for helium to overcome solar gravity, causing helium to remain trapped within the corona and effectively establishing a lower limit for sustained solar wind acceleration.

A second important characteristic is the saturation of helium abundance at higher solar-wind speeds. While observational data show that $A_{\mathrm{He}}$ flattens above approximately $500$--$530~\mathrm{km\,s^{-1}}$ \citep{Kasper2007}, the piecewise linear model of \citet{Alterman2025, Alterman2025b} identifies a mathematical saturation knee at $v_s = 433 \pm 4~\mathrm{km\,s^{-1}}$, corresponding to a saturation abundance of ${\approx 4.2\%}$. This transition is generally interpreted as marking the change from intermittently open magnetic structures associated with streamer belts and active-region boundaries to continuously open magnetic field lines rooted within coronal holes. The relatively constant helium abundance observed in fast solar wind indicates that plasma escaping from coronal holes experiences comparatively weak fractionation before entering the heliosphere.

Owing to its high abundance and weak collisional coupling with the proton population, helium (alpha particles) occupies a central role in understanding the origin, acceleration, heating, and evolution of the solar wind. Furthermore, because alpha particles possess twice the charge and four times the mass of protons, they experience gravitational settling, Coulomb drag, wave--particle interactions, and ion-cyclotron resonance differently from the proton population. These processes produce preferential ion heating, differential streaming, and temperature anisotropies that cannot be explained within the framework of single-fluid magnetohydrodynamic models \citep{Asbridge1976, Marsch1982, Neugebauer1996, Kasper2008, Mostafavi2022, Mostafavi_etal_2024_collision, Mostafavi2025, Wang2025, Martinovic2025, Ofman2025, Martinovic2026,  Yogesh2026, Gupta2026}.

In the middle corona, rapid magnetic expansion can partially decouple helium from the proton flow through Coulomb drag, reducing its abundance. At larger heliocentric distances, wave-particle interactions can accelerate alpha particles to velocities exceeding those of protons, thereby modifying both their kinetic properties and the observed abundance. The sensitivity of helium to these processes makes it a  powerful diagnostic for investigating coronal heating and solar wind acceleration.
Theoretical studies further suggest that helium may actively regulate the solar wind rather than merely trace it. \citet{Burgi1992} developed a three-fluid model of the solar wind in which protons, alpha particles, and electrons are treated as separate interacting fluids. The model showed that the presence of alpha particles can significantly modify the proton outflow through proton-alpha friction. The accumulation of alpha particles in the corona enhances the frictional drag on protons, thereby reducing the proton flux. For alpha abundances of a few percent near the coronal base, the proton flux becomes almost independent of the coronal energy input, which may explain why the solar-wind proton flux remains nearly constant. Models developed by \cite{Hansteen1993, Hansteen1994, Hansteen1997} proposed that helium helps stabilize the proton flux observed at 1~AU through its influence on thermal diffusion in the corona. Observational evidence from coronal holes further supports this interpretation, indicating that helium must escape the corona with flow speeds comparable to or exceeding those of hydrogen.

Our present understanding of helium in the solar wind has been shaped by more than six decades of space-era measurements. Early observations by Mariner 2 established the existence of alpha particles in the solar wind \citep{Neugebauer1966}. Subsequent missions, including Helios, the International Sun--Earth Explorer (ISEE)\citep{Ogilvie1977}, the Advanced Composition Explorer (ACE)\citep{Stone1998}, the Solar Terrestrial Relations Observatory (STEREO)\citep{Kaiser2008}, Ulysses\citep{Wenzel1989}, and Wind\citep{Ogilvie1997}, characterized the abundance, velocity distributions, and radial evolution of helium throughout the heliosphere.

More recently, the Parker Solar Probe (PSP)\citep{Fox2016} has provided the first direct measurements within the solar wind acceleration region, revealing previously unknown properties of helium close to the Sun. Similarly, the Solar Orbiter \citep{Muller2013} mission has begun linking in situ plasma measurements with their corresponding solar source regions. The launch of Aditya-L1 \citep{Seetha2017, Janardhan2017,  Tripathi2022, Parate2025}, equipped with the Aditya Solar Wind Particle Experiment (ASPEX) \citep{GOYAL2018, Sebastian2025, Sebastian2026, kumar2026}, has further expanded these capabilities by enabling continuous high-cadence measurements of helium near the Sun-Earth L1 point.

Recent and upcoming missions, such as the Interstellar Mapping and Acceleration Probe (IMAP)\citep{McComas2025} and the Space Weather Follow-On-L1 SWFO-L1 which is now known as Space weather Observations at L1 to Advance Readiness–1 (SOLAR-1) mission \citep{NASA_SWFO_L1}, are expected to further advance investigations of helium in the solar wind. Together, these missions provide an unprecedented opportunity to investigate the complete evolution of helium from the low corona to 1~AU and beyond. Although substantial progress has been achieved, several fundamental questions remain unresolved. The physical origin of helium depletion in the slow solar wind, the processes that determine coronal helium abundance, the dominant mechanisms responsible for preferential alpha-particle heating, the generation of alpha-proton differential streaming, and the evolution of kinetic processes from the low corona to interplanetary space continue to be topics of active research. Addressing these questions requires coordinated observations spanning multiple heliocentric distances, together with advances in numerical simulations and kinetic plasma theory.

This review provides a comprehensive synthesis of the current understanding of helium in the solar atmosphere and heliosphere. We first discuss the physical processes that govern helium abundance in the solar atmosphere, including gravitational settling, diffusion, elemental fractionation, collisional transport, and wave-driven processes. We then review the kinetic evolution of alpha particles, focusing on preferential heating, temperature anisotropy, alpha--proton differential streaming, and kinetic instabilities. Subsequently, we examine the observational characteristics of helium across different solar-wind regimes, including fast and slow solar wind, stream interaction regions, interplanetary coronal mass ejections, magnetic clouds, heliospheric current sheet crossings, and solar energetic particle events. Finally, we summarize the major open questions in helium physics, which will be addressed by future observational opportunities enabled by PSP, Solar Orbiter, Aditya-L1, and upcoming heliophysics missions. In this review, the terms ``helium'' and ``alpha particles'' are used interchangeably to refer to the same ion population in the solar wind. Furthermore, we restrict our discussion to the thermal helium population in the solar wind and do not consider the suprathermal and energetic helium component. By integrating observational, theoretical, and numerical developments, this review highlights helium as one of the most powerful diagnostics for understanding the fundamental physical processes governing the Sun--heliosphere system. Last but not the least, we have tried to capture the important results in the field in this review article. Hence omission of any particular result may be driven by either limited size of the article or inadvertent overlook.

\section{Physical Processes Governing Helium Abundance in the Solar Atmosphere}
Although helium is the second most abundant element in the Sun, its abundance is not uniform throughout the solar atmosphere. As plasma ascends from the photosphere through the chromosphere and corona before escaping into the heliosphere, helium undergoes a sequence of transport, fractionation, and acceleration processes that modify its abundance relative to hydrogen. Unlike most other elements, helium possesses the highest first ionization potential (FIP) (24.6 eV), remaining neutral over much of the chromosphere while low-FIP elements gets ionized. Consequently, helium responds differently to magnetic fields, electric fields, collisional transport, diffusion, and wave--particle interactions. The helium abundance measured in situ therefore does not simply reflect the composition of the solar sources but instead preserves the cumulative effects of multiple physical processes operating throughout the lower solar atmosphere before the plasma becomes frozen into the expanding solar wind \citep{Hirshberg1973, Bochsler2000, Laming2015}.
\begin{figure}[h!]
    \centering
    \includegraphics[width=1\linewidth]{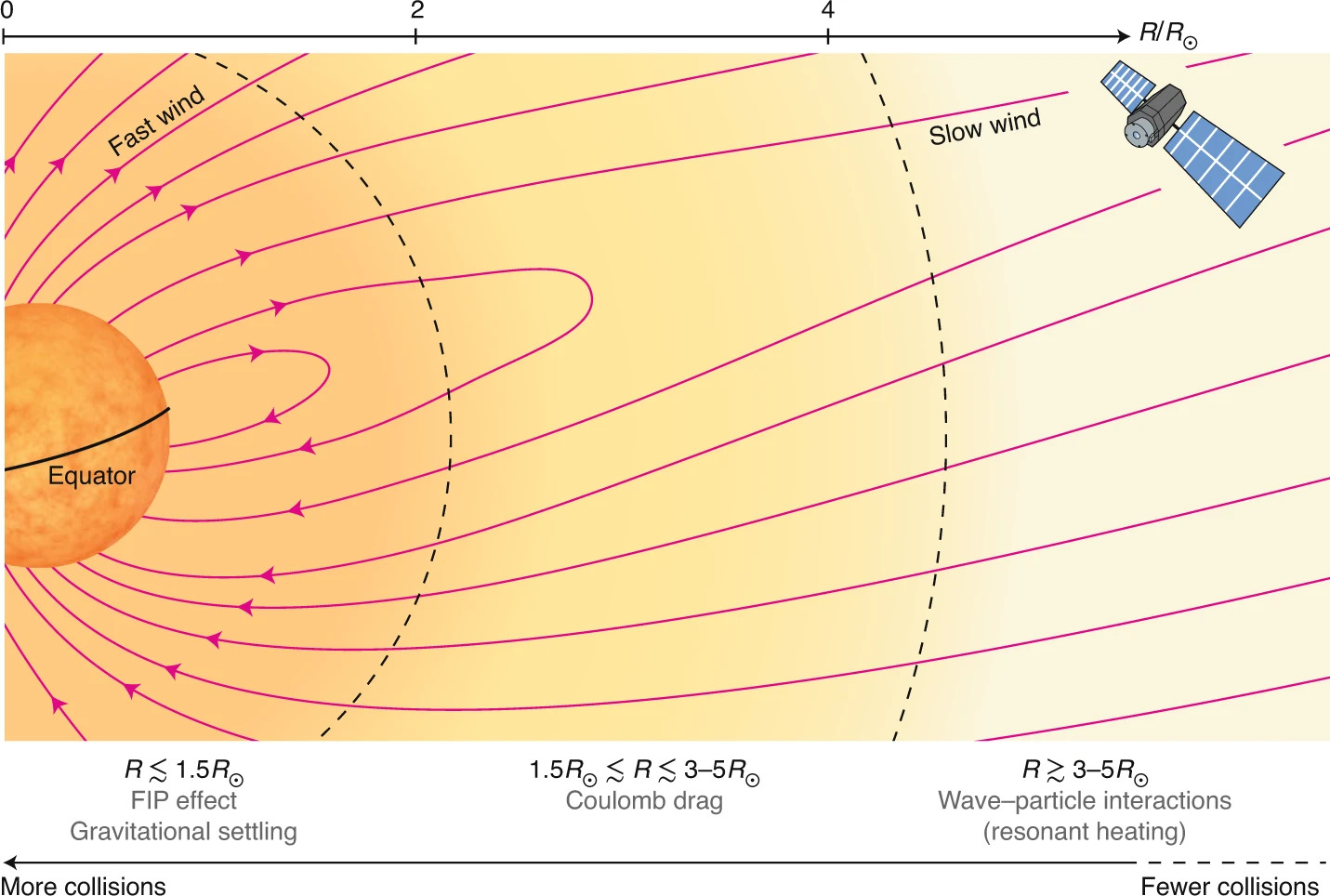}
    \caption{Schematic overview of the physical processes governing helium abundance and alpha-particle evolution from the low corona to the solar wind. Courtesy \citet{Hahn2020}.}
    \label{fig:Physical_processes}
\end{figure}
The physical mechanisms governing helium abundance evolve systematically with height as the plasma transitions from a dense, collision-dominated atmosphere to the nearly collisionless solar wind, as illustrated schematically in Figure~\ref{fig:Physical_processes}. At low coronal heights ($R \lesssim 1.5\,R_{\odot}$), gravitational settling and ionization-dependent fractionation can deplete helium relative to its photospheric abundance. In the middle corona, approximately between $1.5$ and $3$--$5\,R_{\odot}$, Coulomb collisions, thermal diffusion, and ambipolar electric fields regulate the transport of helium and facilitate its incorporation into the accelerating solar wind. Coulomb coupling with the more abundant proton population allows alpha particles to gain momentum from the expanding plasma, while the increasing collisional mean free path gradually weakens this coupling with heliocentric distance. Beyond several solar radii, the declining collisionality allows wave--particle interactions to become increasingly important, driving preferential perpendicular heating, alpha--proton differential streaming, and departures from purely adiabatic temperature evolution. At larger heliocentric distances, these kinetic processes continue to regulate the temperature, anisotropy, and differential flow of alpha particles. Superimposed on these quasi-steady processes are transient phenomena such as solar flares and coronal mass ejections, which can transport compositionally distinct or helium-rich plasma into the heliosphere. Thus, the observed helium abundance and alpha-particle kinetic properties in the solar wind represent the cumulative outcome of gravitational, collisional, electromagnetic, and kinetic processes operating across a wide range of heliocentric distances.

\subsection{Gravitational Settling}
Gravitational settling is one of the earliest processes that modifies helium abundance in the solar atmosphere. Because helium nuclei are four times more massive than protons, they possess a smaller gravitational scale height under hydrostatic conditions. In the absence of plasma outflow, helium therefore tends to become progressively depleted with increasing height in the upper chromosphere and low corona. Standard solar evolution models further predict that, over the lifetime of the Sun, helium has gradually diffused downward from the convection zone into the radiative interior through Coulomb collisions, reducing the convection-zone helium abundance by approximately $10\%$ \citep{Bochsler2000}.

The effect of gravitational settling can be described through the continuity equation for a heavy-ion population in a coronal loop,
\begin{equation}
\frac{\partial n_k}{\partial t}
= -\nabla \cdot (n_k v_k)
\simeq -\frac{2n_k v_k}{L},
\end{equation}
where $n_k$ is the number density of the ion species, $v_k$ is the settling velocity, and $L$ is the coronal-loop length \citep{Laming2019}. The factor of 2 arises because the characteristic settling length in a closed coronal loop is taken as $L/2$, the distance from the apex to either footpoint, rather than the total loop length $L$. Thus, the divergence term is approximated as $-n_k v_k/(L/2)=-2n_k v_k/L$. The settling velocity depends on the ion mass, charge state, and coronal plasma conditions \citep{Geiss1970, Laming2019}. Although gravitational settling naturally explains why helium is generally depleted relative to hydrogen, it cannot by itself account for the observed coronal and solar-wind abundances. The continuous expansion of the solar wind removes plasma before complete gravitational separation can occur, while convective mixing and magnetic activity continually replenish material in the outer atmosphere. Consequently, gravitational settling is now regarded as one of the processes that establishes the initial helium distribution in the low corona, upon which additional fractionation mechanisms subsequently act \citep {Hirshberg1973, Bochsler2000}.

\subsection{First Ionization Potential (FIP) Effect and Ionization Fractionation}
The First Ionization Potential (FIP) effect is the dominant compositional fractionation process operating in the chromosphere and low corona and plays a central role in determining the amount of helium supplied to the solar wind. Unlike low-FIP elements such as Fe, Mg, and Si, which become ionized in the lower chromosphere and are efficiently transported into the corona, helium possesses the highest first ionization potential ($24.6$ eV) and therefore remains neutral to much greater heights. Because neutral atoms are only weakly coupled to magnetic and electric fields, helium is transported less efficiently into the corona, resulting in systematic helium depletion relative to low-FIP elements \citep{Bochsler2000, Laming2015}.

Modern models attribute the FIP effect to the ponderomotive force generated by Alfv\'en waves propagating through the chromosphere. In the low-frequency limit, the resulting ponderomotive acceleration may be expressed in Gaussian (CGS) units as
\begin{equation}
a = \frac{c^{2}}{2}\frac{\partial}{\partial z}
\left(\frac{\delta E^{2}}{B^{2}}\right),
\end{equation}
where $\delta E$ is the wave electric field amplitude, $c$ is the speed of light, $B$ is the ambient magnetic field strength, and $z$ is the coordinate along the magnetic field \citep{Laming2009, Laming2017}. This acceleration acts only on ionized species, preferentially lifting low-FIP ions into the corona while leaving neutral helium largely unaffected until it becomes ionized at higher altitudes.

The resulting elemental fractionation between the upper and lower boundaries of the chromospheric fractionation region can be described by
\begin{equation}
\begin{split}
f_k &=
\frac{\rho_k(z_u)}{\rho_k(z_l)}  \\
&=
\exp\Bigg[
\int_{z_l}^{z_u}
\frac{2\xi_k a \nu_{kn}}
{\left[\xi_k\nu_{kn}
+(1-\xi_k)\nu_{ki}\right]
\left(2k_{\rm B}T/m_k
+v_{\parallel,\mathrm{osc}}^{2}
+2u_k^{2}\right)}
\,dz
\Bigg].
\end{split}
\end{equation}
where $\xi_k$ is the ionization fraction of species $k$, $\nu_{ki}$ and $\nu_{kn}$ are the ion and neutral collision frequencies, $m_k$ is the particle mass, $T$ is the temperature, and $u_k$ is the bulk flow speed \citep{Laming2015}. Consequently, the strength of helium depletion depends strongly on magnetic topology. Open-field coronal holes exhibit little FIP fractionation and maintain relatively stable helium abundances consistent with the fast solar wind, whereas closed magnetic structures associated with active regions and streamer loops often display stronger elemental fractionation and larger spatial variability \citep{Laming2001, Feldman2005, Laming2015}.

Together with gravitational settling, the FIP effect establishes the initial helium abundance entering the solar-wind acceleration region.

\subsection{Helium Transport into the Solar Wind}

Once helium has been fractionated within the chromosphere and low corona, it must be incorporated into the accelerating solar wind. In contrast to the lower atmosphere, where gravitational settling and ionization-dependent fractionation primarily regulate elemental composition, the intermediate corona ($\sim1.5$--$5\,R_{\odot}$) is characterized by the transition from a collision-dominated plasma to an accelerating outflow. During this stage, Coulomb collisions, thermal diffusion, and large-scale electrostatic fields determine how efficiently helium ions are entrained into the expanding solar wind. These transport processes strongly influence the final helium abundance observed in situ, particularly in regions where the collisional coupling between alpha particles and protons becomes weak \citep{Hirshberg1973, Hansteen1994, Bochsler2000}.

\citet{Chapman1958} showed that thermal diffusion in multicomponent plasmas depends on the thermal diffusion factor, which is sensitive to the charge and mass of individual species. Owing to their larger mass and double charge, alpha particles are more strongly influenced by thermal diffusion than protons, leading to localized helium enrichment in regions with strong temperature gradients and partially offsetting gravitational settling \citep{Hirshberg1973, Hansteen1994, Bochsler2000}. Similarly, early studies by \citet{Pannekoek1922}, \citet{Rosseland1924}, and \citet{Nakada1970} demonstrated that the differential mobility of electrons and ions in the corona generates an ambipolar electric field that helps maintain quasi-neutrality. This electrostatic field provides an upward force on helium ions, reducing the effects of gravity and facilitating their transport into the corona. Although neither thermal diffusion nor the ambipolar electric field can account for the observed solar-wind helium abundance, both processes contribute to regulating the coronal helium reservoir and influence the amount of helium available for subsequent acceleration into the solar wind \citep{Hirshberg1973, Bochsler2000}.

\subsubsection{Coulomb Drag}

Among the transport mechanisms operating in the middle corona, Coulomb drag (or dynamic friction) plays the dominant role in determining whether helium becomes incorporated into the accelerating solar wind. As protons are accelerated outward by pressure gradients, wave forces, and magnetic expansion, repeated Coulomb collisions transfer momentum from the proton population to the heavier alpha particles. This collisional momentum exchange effectively drags helium ions outward against solar gravity, reducing the velocity difference between the two species and allowing helium to escape together with the proton flow \citep{Hirshberg1973, Bochsler2000}.

The strength of this collisional coupling can be quantified through the Coulomb drag force acting on heavy ions. For alpha particles embedded in a proton plasma, the frictional force is approximately proportional to the proton density and the relative drift speed between the two species,
\begin{equation}
C=
\frac{4\pi e^{4}\ln\Lambda\, n\, Z^{2}}
{m_p\,kT\,A}
\sqrt{\frac{A}{A+1}\frac{m_p}{2kT}}
\,(V-v),
\end{equation}
Here, $m_p$ is the mass of the proton, $v$ is the velocity of the proton, $n$ is the number density of protons, $V$ is the velocity of heavier ions, $Z$ is the atomic number of the heavier ions, $A$ is the atomic mass of the heavier ions, and $\ln\Lambda$ is the collision cut-off parameter derived from Rutherford scattering, with $\ln\Lambda = 22$ \citep{Geiss1970, Burgi1992}. The drag force therefore increases in dense coronal plasma and acts to reduce the velocity difference between protons and alpha particles, thereby coupling helium to the outward proton flow \citep[][and references therein]{Mostafavi2022, Ran2024}.

The efficiency of Coulomb drag depends strongly on the local plasma density and magnetic geometry. In dense regions, frequent collisions maintain strong coupling between alpha particles and protons, enabling helium to be transported efficiently into the solar wind. However, along rapidly diverging magnetic flux tubes, particularly near streamer boundaries and the edges of coronal holes, the proton density decreases rapidly, causing the collisional coupling to weaken. Under these conditions helium becomes partially decoupled from the accelerating proton flow and cannot be lifted outward as efficiently, producing the helium depletion commonly observed in the slow solar wind \citep{Burgi1986, Bochsler2000}.

\subsection{Collisionless Processes in the Outer Corona}

Beyond approximately $3$--$5\,R_{\odot}$, the solar wind undergoes a fundamental transition from a collision-dominated plasma to a nearly collisionless outflow. At these heliocentric distances, Coulomb collisions become increasingly ineffective at maintaining thermal equilibrium and common bulk velocities between different ion species. Consequently, the evolution of helium is no longer governed primarily by collisional transport but instead by kinetic processes involving electromagnetic fluctuations and resonant wave--particle interactions. Unlike the lower corona, where helium abundance is largely established through fractionation and transport processes, the collisionless outer corona controls how helium is heated, accelerated, and redistributed before entering interplanetary space. These kinetic processes regulate the velocity distribution functions of alpha particles, establish alpha--proton differential streaming, generate temperature anisotropies, and ultimately determine the plasma conditions observed throughout the heliosphere \citep{ Bochsler2000, Marsch2006, Verscharen2019, Mostafavi2025}.

\subsubsection{Wave--Particle Interactions}

Wave-particle interactions constitute the dominant mechanism governing helium dynamics in the collisionless solar wind acceleration region. Because alpha particles possess twice the charge and four times the mass of protons, they resonate with electromagnetic fluctuations at different characteristic frequencies and wavelengths. As a result, they can extract energy from plasma waves more efficiently than protons, leading to preferential heating and acceleration. Observations from Helios \citep{Porsche1977}, SOHO-UVCS \citep{Kohl1995}, Wind \citep{Acuna1995}, and more recently from PSP \citep{Fox2016} consistently demonstrate that alpha particles acquire higher temperatures, larger temperature anisotropies, and significant differential streaming relative to protons shortly after the solar wind becomes collisionless \citep{Marsch1982, Kohl1998, Kasper2008, Kasper2012, Kasper2013, Maruca2013, Kasper2017, Verscharen2019, Mostafavi2025, Gupta2026}.

Among the proposed mechanisms, resonant interactions with ion-cyclotron and Alfv\'en waves have received the greatest observational and theoretical support. In ion-cyclotron resonance, left-hand polarized electromagnetic waves transfer energy efficiently to ions whose gyrofrequency satisfies the resonance condition, preferentially heating heavy ions in the direction perpendicular to the background magnetic field. Ultraviolet spectroscopic observations by SOHO-UVCS revealed oxygen ions exhibiting perpendicular temperatures exceeding $10^8$~K together with strong temperature anisotropies, providing compelling evidence that ion-cyclotron resonance operates in the extended corona \citep{Kohl1997, Kohl1998}. 

In addition to ion-cyclotron resonance, broadband Alfv\'enic turbulence provides a continuous source of energy for heavy ions throughout the expanding solar wind. As large-scale Alfv\'en waves cascade toward smaller spatial scales, they generate kinetic Alfv\'en waves and other dispersive fluctuations capable of transferring energy directly into ion thermal motion. Recent PSP observations indicate that preferential alpha-particle heating is strongest inside the Alfv\'en critical surface, where wave amplitudes and turbulence levels remain exceptionally large \citep{ Mostafavi2025,Yogesh2026}. Other kinetic processes, including stochastic heating, Landau damping, magnetic reconnection, and turbulent intermittency, likely contribute simultaneously, with their relative importance depending on plasma beta, turbulence level, and heliocentric distance \citep{Chandran2010, Verscharen2019, Martinovic2020,  Howes2024, Bowen2025, Martinovic2025, Martinovic2026}.

An important consequence of these wave--particle interactions is the development of alpha--proton differential streaming. Once collisions become too weak to maintain common flow speeds, alpha particles can be accelerated to velocities approaching the local Alfv\'en speed relative to the proton population. Simultaneously, preferential perpendicular heating produces substantial temperature anisotropies ($T_{\perp}>T_{\parallel}$), driving the plasma toward instability thresholds that subsequently regulate both differential flow and ion heating. Thus, wave--particle interactions not only influence helium abundance indirectly through mass-flux continuity but also establish the kinetic properties that characterize alpha particles throughout the heliosphere and motivate the detailed discussion presented in the following section of this review \citep{Marsch1982, Kasper2008, Verscharen2019}.

\subsubsection{Isotope Fractionation}

Although $^4$He dominates the solar helium abundance, the relative abundance of the lighter isotope $^3$He provides an additional diagnostic of fractionation processes operating within the solar atmosphere. Owing to their different masses, the two isotopes do not respond identically to gravitational settling, Coulomb drag, or wave--particle interactions. Consequently, isotope fractionation can modify the coronal $^3$He/$^4$He ratio before the plasma escapes into the heliosphere \citep{Bochsler2000}.

Within the collisional corona, gravitational settling produces only modest isotopic separation because Coulomb collisions efficiently couple the two isotopes to the surrounding proton--electron plasma. However, as the solar wind expands and collisions become progressively weaker, isotope-dependent transport becomes increasingly important. Numerical calculations indicate that inefficient Coulomb drag within equatorial streamer regions may produce variations in the $^3$He/$^4$He ratio approaching $\sim30\%$, particularly where helium itself is already depleted \citep{Burgi1986, Bochsler2000}. Additional fractionation may arise because resonant wave heating depends on the charge-to-mass ratio, allowing different isotopes to experience slightly different acceleration efficiencies during solar-wind expansion.

Although isotope fractionation produces relatively small variations in the ambient solar wind compared with the dramatic $^3$He enrichments observed in impulsive solar energetic particle events, it provides an important constraint on models of helium transport and acceleration. Measurements of isotopic composition therefore offer a sensitive probe of the interplay between collisional transport, wave--particle interactions, and solar-wind acceleration, complementing observations of the elemental helium abundance itself \citep{Bochsler2000, Mason2007}.

\section{Helium Abundance in the Solar Atmosphere}

Helium was first identified in the solar spectrum during the total solar eclipse of 1868 \citep{Hirshberg1973, APS2014}, nearly three decades before it was isolated on Earth in 1895 \citep{APS2014}, making it the first element to be discovered extraterrestrially \citep{Grevesse1998}. Despite being the second most abundant element in the Sun, determining its abundance remains considerably more challenging than for most other elements. Unlike most metals, helium produces virtually no photospheric absorption lines because of its exceptionally high first ionization potential (24.6 eV) and the relatively low temperatures of the solar photosphere. Furthermore, helium is strongly depleted in meteorites, precluding the use of meteoritic abundances as an independent reference. Consequently, the solar helium abundance cannot be determined directly through conventional photospheric spectroscopy and must instead be inferred using a combination of helioseismology, spectroscopic observations of the chromosphere and corona, together with measurements from the solar wind and solar energetic particles \citep{Grevesse1998, Bochsler2000}.

Among these techniques, helioseismology \citep{Hirshberg1973, Basu2004} currently provides the most reliable estimate of the present-day helium abundance in the solar convection zone. By analysing the propagation of acoustic oscillations throughout the solar interior, helioseismic inversions have determined a helium mass fraction of

\begin{equation}
Y = 0.248 \pm 0.002,
\end{equation}

corresponding to a logarithmic abundance

\begin{equation}
A(\mathrm{He}) = 10.93 \pm 0.004,
\end{equation}

or approximately 8.5\% helium by number relative to hydrogen \citep{Grevesse1998}. These values represent the present-day composition of the solar convection zone rather than the primordial composition of the Sun.

Solar evolutionary models indicate that the protosolar helium abundance was appreciably larger than the present-day value. \citet{Grevesse1998} estimated a protosolar helium mass fraction of

\begin{equation}
Y = 0.275 \pm 0.010,
\end{equation}

corresponding to

\begin{equation}
A(\mathrm{He}) = 10.99 \pm 0.02.
\end{equation}

The difference between the protosolar and present-day abundances corresponds to an approximately 10\% depletion of helium over the Sun's lifetime. This decrease is primarily attributed to the gradual settling of helium and other heavy elements from the convection zone into the radiative interior during solar evolution. 

Although the solar convection zone is expected to be chemically well mixed, the helium abundance is not uniform throughout the overlying solar atmosphere. The photosphere serves as the reference layer for elemental abundances, whereas measurements in the chromosphere, transition region, and corona reveal significant spatial and temporal variations. Unlike the relatively constant photospheric abundance  \citep[$8.5\%$;][]{Grevesse1998, Asplund2005, Asplund2009}, coronal helium abundance \citep[$4-5\%$;][]{Laming2001, Laming2003} depends strongly on the local plasma environment and magnetic configuration and is frequently lower than the photospheric \citep{Bochsler2000}. Consequently, the helium abundance measured in the corona and eventually in the solar wind cannot be regarded as a simple reflection of the solar interior. Instead, it records the cumulative effects of processes operating between the photosphere and the corona that modify the amount of helium incorporated into the expanding solar wind.

\subsection{Global Coronal Helium Abundance and Its Dependence on Magnetic Topology}
Despite significant observational progress, determining the absolute helium abundance in the corona remains exceptionally challenging. Helium cannot be measured reliably in the photosphere owing to its high first ionization potential, making ultraviolet observations of the chromosphere and corona essential. Even in the corona, abundance determinations are complicated by several observational limitations, including instrumental stray light, contamination of the He~II 30.4~nm emission by the neighboring Si~XI 30.3~nm line, uncertainties in electron density and temperature diagnostics required to convert line intensities into elemental abundances, and the inherently weak helium emission in the extended corona. Furthermore, because helium abundance exhibits strong spatial and temporal variability associated with magnetic topology, gravitational settling, and Coulomb drag, localized spectroscopic measurements may not accurately represent the global corona. Reliable determination of coronal helium abundance therefore requires high-sensitivity ultraviolet imaging spectroscopy combined with realistic models of the coronal plasma and magnetic field.

Unlike the photosphere, where the helium abundance is expected to remain nearly uniform, observations have demonstrated that helium is highly structured throughout the solar corona and is strongly controlled by the large-scale magnetic field topology. This nonuniformity provides one of the clearest observational signatures that helium abundance is continuously modified after leaving the lower solar atmosphere and before becoming incorporated into the solar wind. Consequently, mapping the global distribution of coronal helium abundance provides an important means of identifying the source regions of different solar wind streams and constraining the physical processes governing elemental fractionation.
\begin{figure}[h!]
    \centering
    \includegraphics[width=1\linewidth]{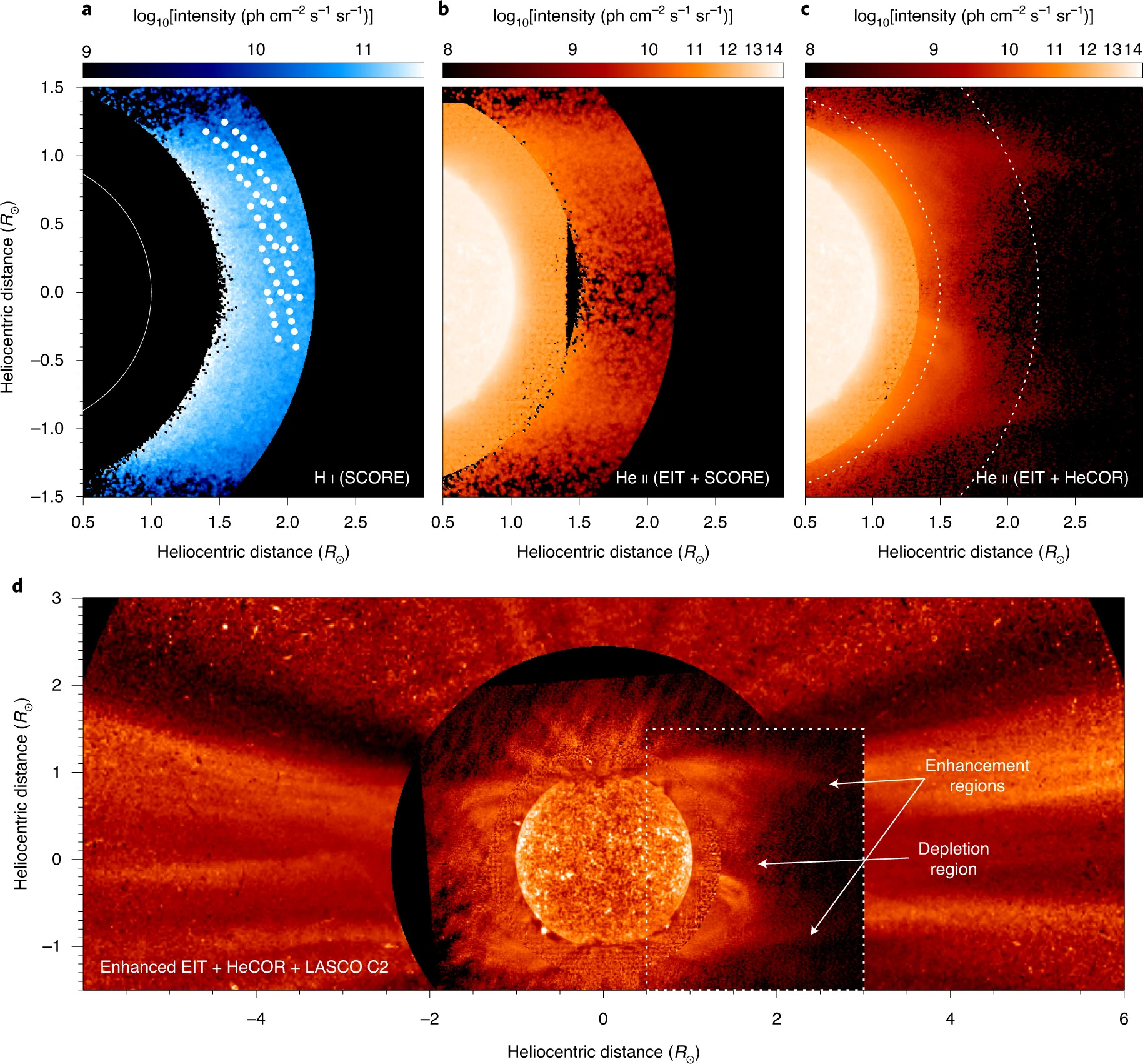}
    \caption{Global coronal helium observations from the HERSCHEL sounding-rocket experiment. Courtesy \cite{Moses2020}.}
    \label{fig:HERSCHEL}
\end{figure}

The first global imaging of coronal helium abundance was obtained by the Helium Resonance Scattering in the Corona and Heliosphere (HERSCHEL) sounding-rocket experiment during the exceptionally quiet solar minimum of September 2009. As shown in Figure~\ref{fig:HERSCHEL}, the observations combined complementary measurements of H~\textsc{i} Ly$\alpha$ and He~\textsc{ii} emission to investigate the large-scale distribution of helium in the corona. The payload consisted of three complementary instruments. The Sounding-rocket Coronagraph Experiment (SCORE) acquired simultaneous narrow-band images in H~\textsc{i} Ly$\alpha$ (121.6~nm), He~\textsc{ii} (30.4~nm), and visible light over heliocentric distances of approximately $1.5$--$2.2\,R_{\odot}$. The Helium Coronagraph (HECOR) \citep{Auchere2007} extended the He~\textsc{ii} observations to a larger field of view spanning approximately $1.3$--$3\,R_{\odot}$ \citep{Fineschi2003}. In addition, the HERSCHEL Extreme Ultraviolet Imaging Telescope (HEIT) provided full-disk He~\textsc{ii} 30.4~nm observations, which served as the reference intensity for determining the coronal helium abundance.

These coordinated observations revealed that the morphology of the helium in corona differs markedly from that of hydrogen, with helium exhibiting strong latitudinal variations that closely follow the large-scale magnetic structure of the corona. In particular, helium emission is substantially reduced in the equatorial corona, whereas enhanced emission is observed at higher latitudes and in regions associated with open magnetic field lines, such as coronal holes. The derived helium abundance decreases below approximately 3\% within $\pm15^{\circ}$ of the solar equator and reaches minimum values as low as 0.6\%, indicating substantial helium depletion within the principal source region of the slow solar wind. These observations provide direct evidence that helium abundance in the corona is strongly controlled by the underlying magnetic topology and the associated transport and fractionation processes.

\begin{figure}[h!]
    \centering
    \includegraphics[width=1\linewidth]{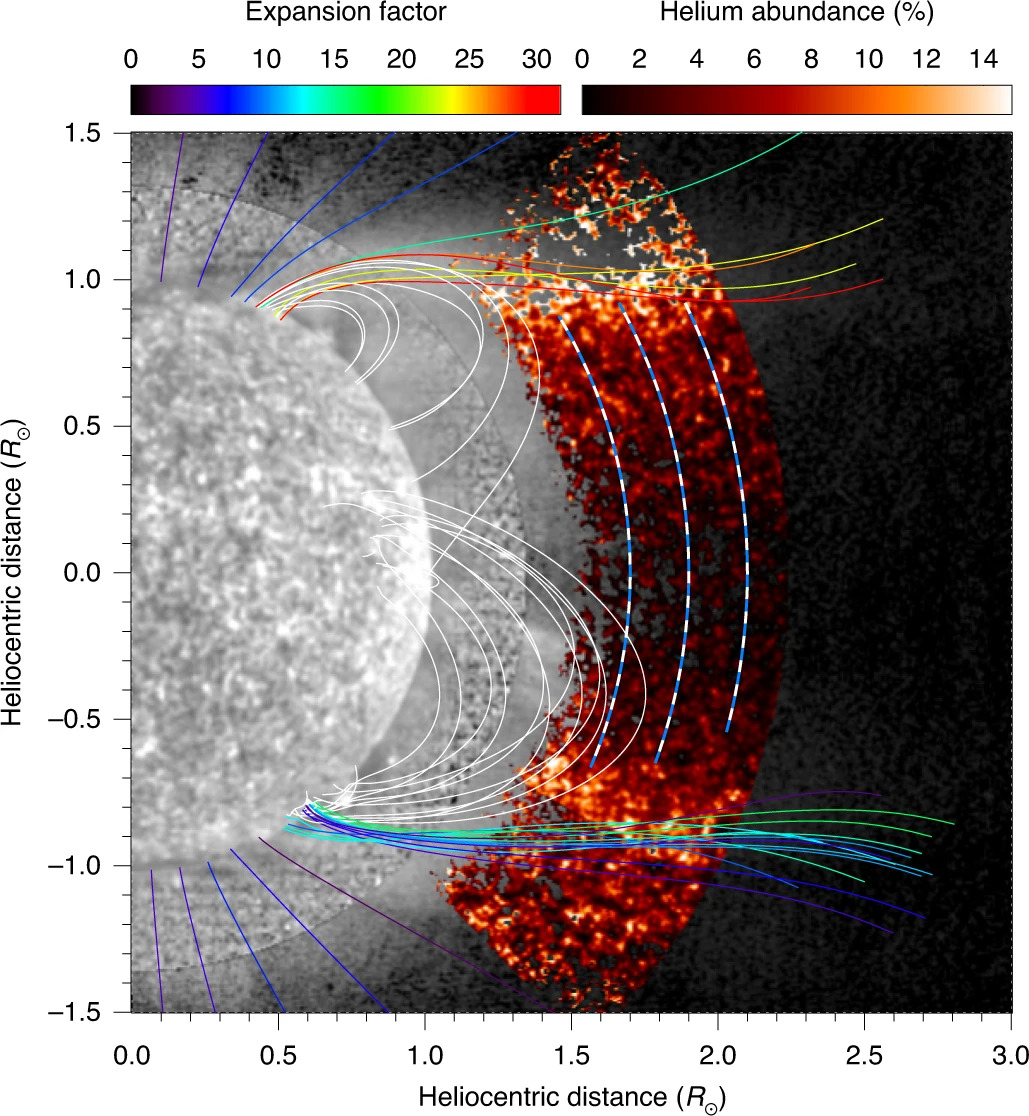}
    \caption{Coronal helium abundance mapped onto the large-scale magnetic-field topology. Courtesy \cite{Moses2020}.}
    \label{fig:mag_topology}
\end{figure}
Although the abundance increases away from the equator, it remains well below the approximately 8.5\% photospheric helium abundance, demonstrating that elemental fractionation (the so-called First Ionization Potential or FIP effect) has already occurred before the plasma escapes into interplanetary space. These observations established a direct connection between the helium-poor equatorial corona (streamer belt) and the unusually helium-depleted slow solar wind measured near Earth during the 2009 solar minimum, thereby identifying coronal helium abundance as an effective tracer of solar-wind source regions. Figure~\ref{fig:mag_topology} further illustrates this connection by superimposing extrapolated coronal magnetic-field lines on the He~\textsc{ii} emission and mapping the derived helium abundance onto the magnetic topology. The field lines are color-coded according to their magnetic expansion factor, with closed-field regions shown in white, while the helium abundance is represented by the red color scale. The spatial correspondence between low helium abundance and the large-scale magnetic structure supports the view that inefficient Coulomb drag along slowly expanding open field lines and gravitational settling within magnetically closed streamer regions contribute to helium depletion. These observations therefore suggest that the large-scale magnetic topology plays a dominant role in regulating helium fractionation and its release into the solar wind.

Independent spectroscopic observations \citep{Laming2001} using the Solar Ultraviolet Measurements of Emitted Radiation (SUMER) spectrometer aboard SOHO further confirmed that helium abundance varies systematically among different coronal structures. By analyzing the He~II Balmer multiplet at 1084.94~\AA\ together with hydrogen emission lines, SUMER measurements demonstrated that polar coronal holes, characterized by open magnetic field lines, consistently exhibit helium abundances below approximately 5\% by number relative to hydrogen. These values closely match the nearly constant helium abundance measured in the fast solar wind, supporting the view that helium ions escape efficiently along open magnetic flux tubes. In contrast, quiet-Sun regions generally exhibit lower helium abundances ($\sim$4\%).  While measurements obtained at higher altitudes are comparable to those found in coronal holes, the abundance increases progressively toward the solar limb and approaches the photospheric value of approximately 8.5\% at lower heights.These observations indicate that helium abundance is controlled not only by altitude but also by magnetic connectivity and plasma confinement, reinforcing the interpretation that open and closed magnetic structures process helium abundance differently.

\section{Historical Evolution of Helium Observations in the Solar Wind}
This section summarizes the historical development of helium observations in two broad phases: the \textit{Early Era} (1962--1976), which established the fundamental properties of solar-wind helium, and the \textit{Expansion Era}, which explored its evolution across the heliosphere.
\subsection{Early Era: Discovery of Helium in the Solar Wind (1962--1976)}

The first generation of in situ plasma missions established the fundamental observational properties of helium ions in the solar wind. Beginning with the pioneering measurements from Mariner 2 \citep{Neugebauer1966}, these missions demonstrated that alpha particles constitute a significant minor ion population, possess temperatures substantially higher than those of protons, and exhibit measurable variations in abundance and differential streaming. By the mid-1970s, observations from Vela \citep{Robbins1970}, HEOS-1\citep{Bollea1972}, Prognoz \citep{Yermolaev1997}, and IMP \citep{Asbridge1976} had established that helium abundance varies with solar activity, that alpha particles undergo preferential heating, and that differential streaming is an intrinsic property of the collisionless solar wind. These discoveries laid the observational foundation for subsequent investigations of heavy-ion dynamics throughout the heliosphere.
The first decade of in situ plasma observations fundamentally transformed our understanding of helium in the solar wind. Beginning with the pioneering measurements of Mariner 2, successive spacecraft missions progressively established helium as a dynamically important constituent of the solar wind rather than a passive minor ion species. Early observations demonstrated that alpha particles propagate with nearly the same bulk velocity as protons while maintaining temperatures several times larger than those of the proton population, providing the first evidence for preferential ion heating in the expanding solar wind \citep{Neugebauer1966, Robbins1970}. Subsequent investigations revealed that helium abundance is systematically depleted relative to its photospheric value, varies with solar activity and transient solar events, and is strongly influenced by physical processes operating in the chromosphere and corona, including gravitational settling, Coulomb drag, and elemental fractionation \citep{Robbins1970, Formisano1970}. By the mid-1970s, observations from HEOS-1, Prognoz, and IMP had further demonstrated that alpha particles constitute an independent plasma component exhibiting preferential heating, field-aligned differential streaming, and distinct responses to collisionless shocks and large-scale electromagnetic fluctuations \citep{Formisano1970, Asbridge1976, Bosqued1977}. Collectively, these pioneering missions established the observational framework for modern studies of helium abundance, heavy-ion kinetics, and multifluid solar wind dynamics. The principal milestones achieved during this formative period are summarized in Table~\ref{tab:helium}.
\\

\vspace{-2em}


\begin{table*}[htb]
\tabularfont

\caption{Major milestones in the early in situ observations of helium (alpha particles) in the solar wind. The table summarizes the principal observational results and their scientific significance from the first generation of spacecraft missions.}
\label{tab:helium}

\begin{tabular}{p{1.55cm}p{1.15cm}p{1.25cm}p{4.8cm}p{5.8cm}p{1.95cm}}

\topline

Mission &
Period &
Distance &
Principal Helium Measurements &
Major Scientific Findings &
Reference \\

\midline

Mariner 2 &
1962 &
0.7--1 AU &
First in situ detection of alpha particles; average alpha-to-proton density ratio $0.046\pm0.038$; alpha particles propagate at nearly the proton bulk speed; equal thermal velocity model implies $T_{\alpha}\approx4T_{p}$. &
Established helium as a major constituent of the solar wind. First evidence that helium abundance is lower than the photospheric value, suggesting solar-wind compositional fractionation. Proposed that helium abundance depends on solar wind speed and found no significant radial variation in abundance between 0.7 and 1 AU. &
\cite{Neugebauer1966}
\\

\midline

Vela 3A/3B &
1965--1967 &
1 AU &
Long-term average He/H ratio $\sim0.037$; nearly 90\% of measurements between 0.01 and 0.08; transient enhancements reaching $\sim0.2$. &
Provided the first statistical characterization of helium abundance. Demonstrated significant temporal variability, possible solar-cycle dependence, and transient helium enhancements associated with flares, geomagnetic storms, and Forbush decreases. Proposed gravitational settling, electric fields, radial diffusion, and coronal expansion as mechanisms governing helium fractionation. Confirmed preferential heating with $T_{\alpha}\approx4T_{p}$. &
\cite{Robbins1970}
\\

\midline

HEOS-1 &
1968--1969 &
1 AU &
Average alpha abundance $\sim5.5\%$; velocity ratio $V_{\alpha}/V_{p}=1.00\pm0.01$; alpha kinetic energy density $\sim0.24$ of proton value. &
Showed increasing helium abundance with solar activity. Identified signatures of differential heating and plasma instabilities. Demonstrated that alpha particles behave as an independent plasma component, exhibiting discontinuities absent in proton measurements. First detailed study of alpha-particle behaviour across the terrestrial bow shock, revealing delayed thermalization downstream of collisionless shocks. &
\cite{Formisano1970, Bollea1972}
\\

\midline

Prognoz &
1972 &
1 AU &
Average $V_{\alpha}/V_{p}\approx1.03$; $T_{\alpha}/T_{p}\approx3.8$ (with values ranging from 1--10); alpha temperature increases with bulk velocity. &
Provided the first comprehensive statistical investigation of alpha-particle kinetic properties. Demonstrated preferential heating, weak dependence of temperature ratio on plasma parameters, and occasional non-Maxwellian velocity distributions. Suggested hydromagnetic-wave dissipation and Coulomb collisions as mechanisms regulating alpha-particle heating. Supported contemporary multifluid solar wind models. &
\cite{Bosqued1977}
\\

\midline

IMP 6/7 &
Early 1970s &
1 AU &
Measured systematic alpha--proton differential streaming; differential speeds typically 25--30 km\,s$^{-1}$ and occasionally up to 80 km\,s$^{-1}$. &
Demonstrated that alpha--proton differential streaming increases with solar wind speed and is preferentially aligned with the interplanetary magnetic field and proton heat-flux vector. Showed that alpha particles respond differently to large-scale Alfv\'enic fluctuations, establishing differential streaming as a fundamental property of collisionless solar wind expansion. &
\cite{Asbridge1976}
\\

\hline

\end{tabular}

\end{table*}

\subsection{Expansion Era: Radial Evolution of Helium Throughout the Heliosphere}

Following the discovery of helium as a dynamically distinct component of the solar wind, the next generation of heliospheric missions extended observations over a much broader range of heliocentric distances and heliographic latitudes. Measurements from Helios \citep{Porsche1977}, Voyager \citep{Kohlhase1977}, Ulysses \citep{Wenzel1989}, and Wind \citep{Acuna1995} transformed the understanding of alpha-particle evolution by revealing how differential streaming, preferential heating, temperature anisotropy, and helium abundance evolve during solar wind expansion. These observations demonstrated that wave--particle interactions, Coulomb collisions, and large-scale magnetic topology collectively regulate the thermodynamic and kinetic evolution of helium from the near-Sun corona to the outer heliosphere. The principal milestones achieved during this period are summarized in Table~\ref{tab:helium_expansion} and Table~\ref{tab:helium_expansion_continued} .
Recent measurements by PSP have fundamentally revised the classical picture of alpha--proton differential flow by providing direct observations within the solar-wind acceleration region. Unlike earlier measurements near or beyond 1~AU, PSP observations reveal that within approximately $22\,R_{\odot}$ the differential velocity remains relatively constant, typically between 100 and 200~km\,s$^{-1}$, even when the local Alfv\'en speed exceeds 600~km\,s$^{-1}$ \citep{Mostafavi2022, Ran2024, Wang2025}. This indicates that alpha particles near the Sun are not immediately constrained by the local Alfv\'en speed or by instability thresholds that regulate differential flow farther from the Sun.

PSP observations have also revealed a distinct transition across the Alfv\'en critical surface. Within the sub-Alfv\'enic corona, proton and alpha-particle velocities remain strongly correlated with magnetic-field fluctuations, indicating strong coupling to the propagating Alfv\'enic wave field. Beyond the critical surface, alpha particles become progressively less modulated by these fluctuations than protons, suggesting increasing decoupling from the background plasma. These observations imply that the regulation of alpha--proton differential flow becomes increasingly important after the solar wind enters the super-Alfv\'enic regime.

\vspace{-2em}

\begin{table*}[htb]
\tabularfont

\caption{Major milestones in the second generation of in situ observations of helium (alpha particles) in the solar wind. These missions extended helium measurements over a wide range of heliocentric distances and revealed the radial evolution of helium abundance, differential streaming, preferential heating, and kinetic properties throughout the heliosphere.}
\label{tab:helium_expansion}

\begin{tabular}{p{1.2cm}p{1.2cm}p{1.4cm}p{4.8cm}p{5.8cm}p{1.8cm}}

\topline

Mission &
Period &
Distance &
Principal Helium Measurements &
Major Scientific Findings &
Reference \\

\midline

Helios &
1976--1981 &
0.3--1 AU &
Large alpha--proton differential streaming approaching the local Alfv\'en speed near 0.3 AU; $T_{\alpha}/T_{p}$ increases from $\sim3$ at 1 AU to $\sim4.5$ at 0.3 AU; non-Maxwellian velocity distributions; measurable alpha-particle heat flux; and evolving temperature anisotropy. &
Provided the first comprehensive investigation of the radial evolution of alpha particles in the inner heliosphere. Demonstrated continuous preferential heating, slow non-adiabatic cooling, and decreasing differential streaming with heliocentric distance. Established that Coulomb collisions dominate the slow solar wind, whereas wave--particle interactions regulate helium dynamics in the fast solar wind. &
\cite{Marsch1982, Schwenn1990}
\\

\midline

Voyager 2 &
1977--1999 &
1--60 AU &
Detected helium abundance enhancements (HAEs), with He/H exceeding 10\% and reaching $\sim35\%$; increasing $T_{\alpha}/T_{p}$ with heliocentric distance. &
Established helium abundance as a robust compositional signature of ICMEs in the outer heliosphere. Demonstrated that coronal compositional signatures survive propagation to large heliocentric distances and showed that alpha particles remain preferentially heated far beyond 1 AU, requiring continuous collisionless heating. &
\cite{Wang2001}
\\

\midline

Ulysses &
1990--2009 &
1.3--5.4 AU &
Measured the radial evolution of alpha--proton differential streaming and temperature anisotropy over high heliographic latitudes; differential speed scales with solar-wind travel time. &
Showed that differential streaming decreases approximately as travel time$^{-0.70}$ while remaining below the local Alfv\'en speed. Demonstrated conversion of differential-flow kinetic energy into alpha-particle heating, providing strong observational evidence for self-regulation through wave--particle interactions. &
\cite{Neugebauer1996, Reisenfeld2001}
\\

\hline

\end{tabular}

\tablenotes{Table continued on the next page.}

\end{table*}

\begin{table*}[htb]
\tabularfont

\caption{Major milestones in the second generation of in situ observations of helium (alpha particles) in the solar wind (continued).}
\label{tab:helium_expansion_continued}

\begin{tabular}{p{1.2cm}p{1.2cm}p{1.4cm}p{4.8cm}p{5.8cm}p{1.8cm}}

\topline

Mission &
Period &
Distance &
Principal Helium Measurements &
Major Scientific Findings &
Reference \\

\midline

Wind &
1994--present &
$\sim1$ AU (Sun--Earth L1) &
Strong dependence of helium abundance ($A_{\mathrm{He}}$) on solar-wind speed and solar activity; $A_{\mathrm{He}}$ increases with solar-wind speed and extrapolates to zero at the helium-vanishing speed of $259\pm12~\mathrm{km~s^{-1}}$; preferential alpha-particle heating, with the alpha-to-proton temperature ratio exhibiting a clear dependence on collisional age, solar-wind speed, and solar-cycle activity, highlighting the role of solar-cycle-dependent variations in solar-wind source regions in modulating mass-proportional ion heating at 1 AU; temperature anisotropy and $\alpha$--proton differential streaming; and regulation of alpha-particle distributions by kinetic instabilities. &
Established helium as a sensitive diagnostic of solar-wind source regions, acceleration, and kinetic evolution. Long-term observations revealed the solar-cycle modulation of $A_{\mathrm{He}}$ and of preferential alpha-particle heating, characterized by variations in the alpha-to-proton temperature ratio across different solar-wind regimes and solar-cycle phases, together with the helium-vanishing speed and the kinetic constraints imposed by plasma instabilities on alpha-particle temperature anisotropy and differential streaming. &
\cite{Kasper2007, Kasper2008, Maruca2012, Maruca2013, Alterman2019, Alterman2021, Yogesh2021, Gupta2026}
\\

\midline

ACE &
1997--present &
$\sim1$ AU (Sun--Earth L1) &
Long-term measurements of helium abundance, alpha-particle speed, temperature, and composition using SWEPAM and SWICS; identification of helium-rich plasma within ICMEs; measurements of $\mathrm{He}^{2+}$ abundance, thermal properties, and charge states; and detailed observations of interstellar helium pickup ions and helium isotopes. &
Established the compositional and kinetic variability of helium at 1 AU and demonstrated the importance of helium as a tracer of solar-wind source regions and transient plasma. ACE/SWICS provided high-resolution measurements of helium abundance, isotopic composition, charge states, and thermal properties, while SWEPAM enabled long-term studies of alpha-particle abundance and bulk plasma properties. ACE observations also identified enhanced helium in CME plasma and provided important measurements of interstellar helium pickup ions. &
\cite{Gloeckler1998, McComas1998, Gloeckler2004, Bochsler2007}
\\

\midline

Parker Solar Probe &
2018--Present &
0.046--1 AU &
Direct measurements within the solar-wind acceleration region; alpha particles substantially hotter than protons inside $\sim0.1$ AU; enhanced $T_{\alpha}/T_p$ and temperature excess $\epsilon=T_{\alpha}/T_p-1$; strongest preferential heating observed within $\sim30\,R_{\odot}$ and near the Alfv\'en critical surface ($1<M_A<2$). &
Provided direct evidence that preferential alpha-particle heating is strongest closer to the Sun. Demonstrated that the largest alpha-particle temperature excess occurs near the Alfv\'en surface, indicating a crucial role for wave--particle interactions, turbulent intermittency, and kinetic processes in helium energization. Established that the subsequent decrease of $T_{\alpha}/T_p$ with heliocentric distance results from the combined effects of adiabatic expansion, Coulomb relaxation, and reduced heating efficiency, thereby linking near-Sun heating processes with the thermal evolution of helium throughout the heliosphere. &
\cite{ Mostafavi2022, Jia2022AGU, Amaro2024, Mostafavi2025, Wang2025}
\\

\hline

\end{tabular}

\tablenotes{Table continued from the previous page.}

\end{table*}

\section{Helium in different Solar wind Regimes}
The systematic variations in helium abundance among fast solar wind, slow solar wind, highly Alfvénic slow solar wind, corotating interaction regions, and interplanetary coronal mass ejections demonstrate that helium is not merely a passive constituent of the solar wind but a sensitive tracer of its origin and evolutionary history. The following subsections summarize the characteristic helium abundance, alpha-particle dynamics, source regions, and physical mechanisms associated with each major solar wind regime, highlighting how compositional measurements have become an essential tool for understanding solar wind acceleration and the connection between the solar atmosphere and the heliosphere.
\subsection{Fast Solar Wind}

The fast solar wind originates predominantly from coronal holes, where open magnetic field lines allow plasma to escape directly into the heliosphere with minimal confinement. Consequently, the helium abundance ($A_{\mathrm{He}}$) in the fast solar wind exhibits remarkably little variation over the solar cycle, in sharp contrast to the pronounced solar-cycle dependence observed in the slow solar wind. Long-term observations spanning 1998--2019 demonstrate that $A_{\mathrm{He}}$ in the fast solar wind is only weakly correlated with sunspot number (correlation coefficient $\approx -0.22$), indicating that its helium content remains nearly constant despite large changes in solar activity \citep{Song2022}. Earlier analyses of Wind observations further showed that the helium abundance in high-speed solar wind streams remains nearly constant at approximately $4\%$ throughout the solar cycle, unlike the strong variability observed in slow solar wind streams \citep{Kasper2007, Richardson2008, Alterman2025c}. During solar minimum the fast solar wind is generally more helium-rich than the slow solar wind, whereas during solar maximum the increased contribution of active-region plasma can elevate the helium abundance in the slow solar wind to values exceeding those typically observed in fast streams.

The nearly constant helium abundance of the fast solar wind reflects the physical conditions within coronal holes. Spectroscopic observations obtained with the Solar Ultraviolet Measurements of Emitted Radiation (SUMER) instrument show that polar coronal holes possess relatively low but remarkably uniform helium abundances, with He/H ratios generally $\lesssim 5\%$ by number, corresponding to values between approximately 0.015 and 0.054 \citep{Laming2001, Laming2003}. These abundances closely match the characteristic helium abundance measured \emph{in situ} in the fast solar wind, providing compelling evidence that coronal holes are its primary source regions. Unlike quiet-Sun regions, where helium abundance increases toward the photospheric value at lower altitudes, the low coronal abundance in polar holes suggests that helium ions escape efficiently along open magnetic field lines before significant accumulation can occur in the corona. Consistent with this picture, \citet{Wang2008} found that helium abundance tends to be enhanced in high-speed solar wind flows, supporting a close connection between helium-rich plasma and open-field coronal-hole source regions.

The open magnetic topology of coronal holes also influences the dynamics of alpha particles. Because plasma escapes continuously along open flux tubes, helium ions are transported upward at velocities comparable to or slightly exceeding those of protons, preventing gravitational accumulation within the low corona \citep{Laming2001, Laming2003}. In contrast, plasma confined within active-region loops remains trapped for several days, allowing thermal forces to transport helium from the transition region into the corona before eventual release. Energetic flares can further enhance the helium abundance through photoionization and chromospheric evaporation, processes that are largely absent in coronal holes. Consequently, helium abundances exceeding the photospheric value ($A_{\mathrm{He}}>8.5\%$) are commonly observed in interplanetary coronal mass ejections (ICMEs) and occasionally in the slow solar wind during solar maximum, whereas such enhanced values are essentially absent in fast solar wind streams throughout the solar cycle \citep{ Fu2020, Yogesh2021, Song2022, Starkey2024_ICME}.

In addition to exhibiting a relatively stable helium abundance, the fast solar wind possesses distinct kinetic signatures associated with alpha particles. Measurements from the Helios mission showed that alpha particles in fast solar wind streams ($v_{\mathrm{sw}}>500~\mathrm{km~s^{-1}}$) can drift substantially faster than protons, with alpha--proton differential speeds reaching values as large as $\sim150~\mathrm{km~s^{-1}}$ at 0.3 AU. This differential flow decreases rapidly with heliocentric distance, falling to approximately $40~\mathrm{km~s^{-1}}$ near 1 AU, indicating significant momentum exchange during solar-wind expansion while preserving a measurable alpha--proton drift throughout the inner heliosphere \citep{Marsch1982}. Measurements from the Ulysses mission further demonstrated that high-speed streams originating from polar coronal holes are characterized by strong alpha--proton differential streaming, with alpha particles frequently drifting at a significant fraction of the local Alfv\'en speed, together with highly Alfv\'enic magnetic and velocity fluctuations \citep{Neugebauer1996, McComas2000, Bavassano2000}. The similar features were observed by Parker solar probe \citep{Mostafavi2022, Wang2025}. The combination of enhanced differential streaming, elevated alpha-particle temperatures, and strong Alfv\'enicity indicates that collisionless wave--particle interactions dominate the evolution of helium ions in the fast solar wind. These properties contrast sharply with the slow solar wind, where stronger Coulomb collisions and greater plasma variability substantially reduce alpha--proton drift and produce a much broader distribution of helium abundances.
\begin{figure}[h!]
    \centering
    \includegraphics[width=1\linewidth]{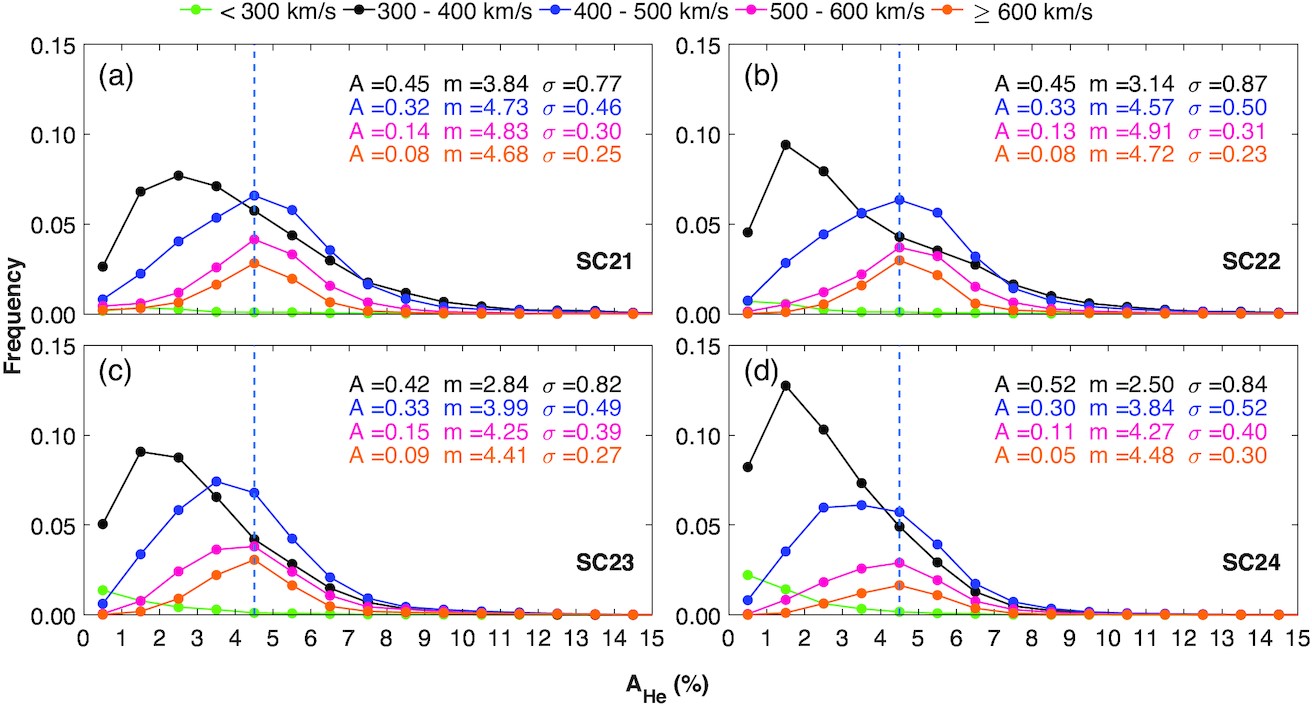}
    \caption{Helium abundance distributions for different solar-wind speed ranges during Solar Cycles 21--24. The parameters $A$, $m=\exp(\mu)$, and $\sigma$ represent the normalization factor, median helium abundance, and standard deviation of the fitted lognormal distribution, respectively. Courtesy \citet{Yogesh2021}.}
    \label{fig:helium_distributions}
\end{figure}
Figure~\ref{fig:helium_distributions} shows the distributions of helium abundance ($A_{\mathrm{He}}$) for different solar-wind speed ranges during Solar Cycles 21--24. The parameters $A$, $m$, and $\sigma$ shown in Figure 5 represent the normalization factor, the median helium abundance in linear scale ($m=\exp(\mu)$, where $\mu$ is the location parameter in logarithmic space), and the standard deviation of the fitted lognormal distribution, respectively. These parameters characterize the frequency distribution of solar-wind helium abundance ($A_{\mathrm{He}}$) events across different solar-wind speed ranges. The distributions are approximately lognormal and exhibit pronounced solar-cycle variability, particularly in the slow and intermediate-speed solar wind. A systematic decrease in the median $A_{\mathrm{He}}$ is observed from earlier to later solar cycles, with Solar Cycle 24 showing a clear shift toward lower abundances in the $300$--$500$~km\,s$^{-1}$ range. The scarcity of events with $A_{\mathrm{He}}>10\%$ further indicates that extreme helium enrichment is uncommon in the ambient solar wind \citep{Yogesh2021}.

Overall, the fast solar wind represents the least fractionated solar wind regime. Its nearly invariant helium abundance of approximately $4\%$, close correspondence with coronal-hole composition, enhanced alpha--proton differential streaming, and strong Alfv\'enic character collectively indicate that plasma released along open magnetic field lines experiences relatively little compositional modification during its escape from the Sun. These characteristics make helium abundance an important tracer of coronal-hole plasma and provide valuable constraints on models of solar wind acceleration and heavy-ion heating.

\subsection{Slow Solar Wind}

Unlike the fast solar wind, the slow solar wind exhibits a highly variable helium abundance that depends strongly on solar activity, source region, and magnetic topology. Long-term observations show that the helium abundance ($A_{\mathrm{He}}$) in the slow solar wind is closely linked to the solar cycle, increasing during solar maximum and decreasing during solar minimum \citep{Kasper2007, Richardson2008, Alterman2019, Yogesh2021,  Song2022}. Using Wind spacecraft measurements, \citet{Kasper2007} and \citet{Richardson2008} demonstrated that the highly averaged ($\sim250$-day) helium abundance in slow solar wind streams ($v < 420~\mathrm{km~s^{-1}}$) varies between approximately 1\% and 4\% and is positively correlated with sunspot number. More recently, \citet{Kasper2012, Song2022} reported a strong correlation between $A_{\mathrm{He}}$ and solar activity over Solar Cycles 23 and 24, with a Spearman correlation coefficient of about 0.90. During solar minimum, the slow solar wind is typically helium poor, whereas substantially higher helium abundances are observed during solar maximum owing to the increased contribution of plasma originating from active regions and closed magnetic structures.

The broad range of helium abundances reflects the diverse origins of the slow solar wind. $A_{\mathrm{He}}$ in low-speed solar wind ($300$--$325~\mathrm{km~s^{-1}}$) exhibit a distinct bimodal distribution, with peaks near 1\% and 3--4\% \citep{Kasper2007,Richardson2008}. The solar-cycle variation in helium abundance arises primarily from changes in the relative contribution of these two populations: the low-abundance component dominates during solar minimum, whereas the higher-abundance component becomes increasingly important during solar maximum. These observations suggest that the slow solar wind originates from at least two distinct source regions in the equatorial corona. Plasma associated with the streamer belt is believed to dominate during solar minimum, while contributions from active-region-related sources increase substantially during solar maximum \citep{Kasper2007, Richardson2008}. More generally, the slow solar wind is thought to arise from a combination of streamer tops, streamer stalks, active-region boundaries, and pseudostreamers, leading to significant compositional variability \citep{Abbo2016, Song2022}.

Spectroscopic observations indicate that this variability is already established in the low corona. Measurements obtained with the SUMER instrument show that quiet-Sun regions and equatorial streamers possess helium abundances comparable to those observed in the slow solar wind, while abundance values vary with altitude and magnetic environment \citep{Laming2001,Laming2003}. Plasma confined within closed magnetic loops can remain trapped for extended periods, allowing processes such as gravitational settling, ionization stratification, and chromospheric fractionation to modify the coronal helium content before its eventual release into the heliosphere. Consequently, slow solar wind originating from active regions generally exhibits higher helium abundances than plasma released from quiet-Sun streamer regions.

Several physical mechanisms have been proposed to explain the depletion and variability of helium in the slow solar wind. Because helium has the highest first ionization potential ($24.6~\mathrm{eV}$), it remains neutral deeper in the chromosphere than most other elements and is therefore less efficiently transported into the corona by the processes responsible for elemental fractionation. The FIP effect consequently suppresses helium relative to low-FIP species, while gravitational settling within long-lived closed magnetic structures can further reduce the coronal helium abundance \citep{Bochsler2000}. \citet{Wang2008} proposed that long-term variations in $A_{\mathrm{He}}$ are related to differences between helium and hydrogen outflow velocities at the source surface and argued that $A_{\mathrm{He}} \propto n_p v_p$. In this framework, the particularly low helium abundances observed in slow solar wind originating from polar coronal-hole boundary regions during solar minimum arise from reduced proton fluxes and weaker helium transport. However, the observed correlation between $A_{\mathrm{He}}$ and source-surface magnetic-field strength was found to be relatively weak and apparent only within the slow solar wind \citep{Wang2008}.

The kinetic properties of alpha particles in the slow solar wind also differ from those in high-speed streams. Owing to its higher density and enhanced collisionality, the slow solar wind generally exhibits weaker alpha--proton differential streaming and smaller departures from thermal equilibrium. Observations by \citet{Marsch1982} showed that the velocity difference between helium and hydrogen is very small in slow solar wind streams ($<400~\mathrm{km~s^{-1}}$) and undergoes negligible evolution between 0.3 and 1 AU, indicating that differential flow plays only a limited role in shaping the observed helium abundance variations. The increased effectiveness of Coulomb collisions promotes momentum exchange between ion species, resulting in weaker alpha--proton drift speeds and reduced temperature anisotropies compared to the fast solar wind \citep{Marsch1982,Neugebauer1996}. Nevertheless, preferential heating of alpha particles remains observable, implying that collisionless wave--particle interactions continue to operate even within the more collisional slow solar wind.

\citet{Yogesh2021} reported a distinct reduction in helium abundance during Solar Cycle~24 as shown in Figure ~\ref{fig:helium_distributions}, with slow and intermediate solar wind showing a higher occurrence of low-$A_{\mathrm{He}}$ values of $2$--$3\%$, compared with the typical $4$--$5\%$ abundance in the preceding three cycles. They also found a marked reduction in events with $A_{\mathrm{He}}>10\%$, indicating significant cycle-to-cycle changes in the helium content of the slow solar wind. 

Overall, the slow solar wind represents the most compositionally variable component of the heliosphere. Its pronounced solar-cycle dependence, bimodal helium abundance distribution, multiple coronal source regions, and relatively weak alpha--proton differential streaming distinguish it from the fast solar wind. The helium abundance measured in slow solar wind streams therefore serves as a valuable diagnostic of coronal magnetic topology, plasma confinement history, and solar-wind release processes operating in the low corona.

\subsection{Solar Flares}

Solar flares provide one of the most efficient mechanisms for producing transient helium enrichment in the solar atmosphere. During magnetic reconnection, a substantial fraction of the released magnetic energy is transported downward into the chromosphere by energetic particles and thermal conduction. The resulting rapid heating drives chromospheric evaporation, injecting hot plasma into newly reconnected coronal loops. Because helium remains partially neutral throughout much of the chromosphere owing to its exceptionally high first ionization potential, its response to flare heating differs from that of hydrogen and low-FIP elements. Intense ultraviolet and soft X-ray radiation generated during flares efficiently photoionizes helium, increasing its ionization fraction and allowing alpha particles to couple more effectively to the evaporating plasma \citep{Hirshberg1973, Bochsler2000, Laming2015}.

Repeated flare activity within active regions can further enhance the coronal helium abundance \citep{Yogesh2022}. Thermal diffusion, chromospheric evaporation, and prolonged magnetic confinement continuously transport helium from the lower atmosphere into closed coronal loops, where it accumulates prior to eruption. Observational studies indicate that flare-associated plasma may exhibit helium abundances approaching $10$--$15\%$, substantially exceeding the average coronal value of approximately $4$--$5\%$  \citep{Hirshberg1973}. The efficiency of this enrichment increases with flare intensity, explaining why plasma associated with major eruptive events frequently contains significantly larger helium abundances than the ambient solar wind. These flare-driven processes therefore establish the helium-rich seed population that is subsequently released into interplanetary space during eruptive events \citep{Yogesh2022, Song2022}.

\subsection{Interplanetary Coronal Mass Ejections (ICME)}

Interplanetary coronal mass ejections (ICMEs) represent one of the most helium-rich plasma populations observed in the heliosphere and constitute the transient solar wind structures in which helium abundance exhibits the largest departures from ambient solar wind values. Because helium abundance is largely established in the low solar atmosphere and remains nearly conserved during heliospheric propagation, it serves as one of the most reliable compositional signatures for identifying ICMEs and investigating their solar source regions. Statistical observations from ACE, Wind, and other near-Earth spacecraft consistently demonstrate that ICMEs possess significantly higher and more variable helium abundance than either the ambient slow or fast solar wind, reflecting the active-region plasma from which they originate \citep{Fenimore1980, Borrini1982, Fu2020, Yogesh2022, Song2022}. Consequently, helium abundance has become an important diagnostic for studying CME initiation, chromospheric plasma injection, magnetic reconnection, and the thermodynamic evolution of erupting magnetic structures.
\begin{figure}[h!]
    \centering
    \includegraphics[width=0.75\linewidth]{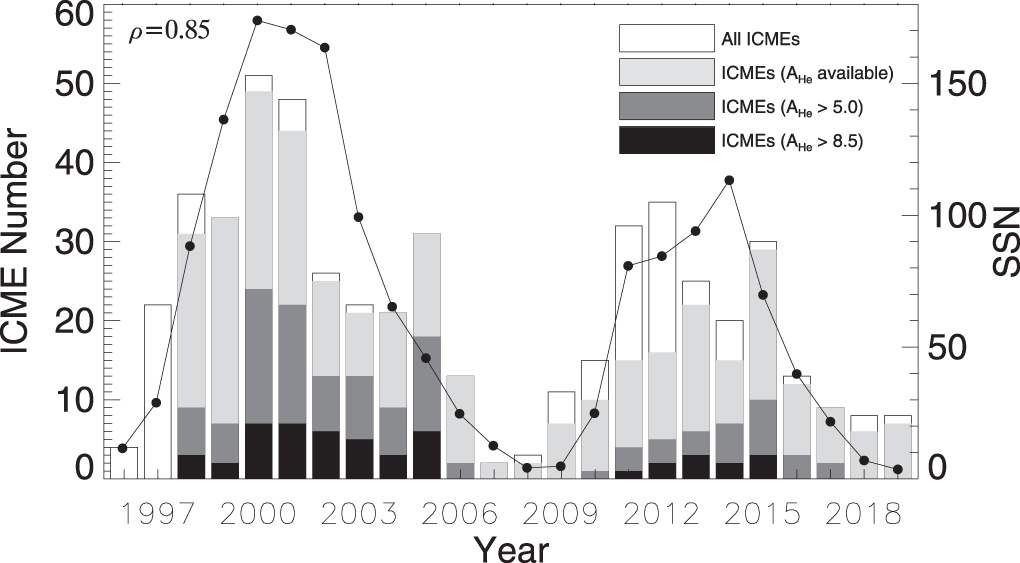}
    \caption{ICME occurrence and helium-rich ICME events during Solar Cycles 23 and 24. Reproduced by permission of the AAS. Courtesy \citet{Song2022}.}
    \label{fig:ICME_helium}
\end{figure}
Long-term statistical analysis of 420 ICMEs observed by ACE between 1998 and 2019 revealed that helium abundance ${A_{\rm He} = 100 \times {n_{\rm He^{2+}}}/{n_{\rm H^{+}}}}$ is systematically enhanced within ICMEs compared to the surrounding solar wind \citep{Yogesh2022, Song2022}. Approximately 37\% of all events exhibited an average helium abundance exceeding 5\%, while nearly 12\% contained helium abundances greater than the photospheric value of $\sim8.5\%$. In several exceptionally helium-rich events, the measured abundance substantially exceeded the photospheric composition, emphasizing that CMEs can efficiently transport helium-enriched plasma from the lower solar atmosphere into interplanetary space. These observations firmly establish enhanced helium abundance as one of the defining compositional characteristics of ICMEs.
Figure~\ref{fig:ICME_helium} shows the annual ICME occurrence at L1 during Solar Cycles 23 and 24, together with the subsets having measured helium abundance and enhanced levels of $A_{\mathrm{He}}>5$ and $A_{\mathrm{He}}>8.5$. The black curve represents the annual sunspot number, while the histograms show that both the total ICME occurrence and helium-rich ICME events increase toward solar maximum. The close correspondence between helium-rich ICME occurrence and solar activity suggests a connection between helium enrichment and active coronal source regions associated with eruptive events \citep{Song2022}.
A prominent feature of ICME helium abundance is its strong dependence on the solar cycle. Unlike the fast solar wind, whose helium abundance remains nearly constant throughout the solar cycle, ICME helium abundance closely follows solar activity. Annual mean helium abundance exhibits a strong positive correlation with sunspot number, with a Spearman correlation coefficient of approximately 0.85 \citep{Song2022}. Helium-rich ICMEs occur most frequently during solar maximum and the declining phase of the solar cycle, whereas they become relatively uncommon during solar minimum. Approximately 21\% of ICME observations exceeded the photospheric helium abundance during solar maximum, compared with only about 2.3\% during solar minimum. Furthermore, the average helium abundance decreased from 6.16 during the maximum of Solar Cycle 23 to 5.44 during the weaker Solar Cycle 24, demonstrating that the degree of helium enrichment closely follows the long-term evolution of solar magnetic activity.

The enhanced helium abundance observed within ICMEs is generally attributed to the physical conditions prevailing in magnetically active regions before eruption. Plasma confined within closed coronal loops remains trapped for several days, allowing thermal forces to transport helium from the chromosphere and transition region into the corona, thereby producing helium-rich plasma prior to eruption. In addition, strong solar flares inject helium-rich material into the corona through chromospheric evaporation, while soft X-ray photoionization preferentially ionizes helium relative to hydrogen, further increasing the coronal helium content. Gravitational settling within closed magnetic loops may also lead to helium accumulation at low coronal heights, and CME eruptions subsequently expel this accumulated material into interplanetary space. The combined action of magnetic confinement, chromospheric evaporation, photoionization, and gravitational settling naturally explains why the most helium-rich solar wind structures are generally associated with active regions during periods of elevated solar activity \citep{Yogesh2022, Song2022}.

The efficiency of flare-driven helium enrichment further depends on flare magnitude. Statistical investigations show that nearly 88\% of ICMEs associated with X-class flares exhibit enhanced helium abundance, compared with approximately 76\% for M-class flares and only about 50\% for C-class flares \citep{Yogesh2022}. Although chromospheric evaporation alone can produce helium abundances approaching the photospheric value, the exceptionally helium-rich ICMEs are frequently associated with repeated flare activity within the same active region. Successive eruptions progressively remove helium-rich plasma accumulated through gravitational settling, leading to a substantially higher probability of observing helium abundances exceeding the photospheric level. This repeated ``cleaning-out'' mechanism provides a plausible explanation for the most helium-rich ICMEs observed during solar maximum. In this context, \citet{Yogesh2022} discussed how the magnitude of the associated solar flare, together with the competing effects of chromospheric evaporation, the First Ionization Potential (FIP) effect, and gravitational settling, governs helium enrichment within ICMEs. The characteristic timescales of these processes differ substantially: chromospheric evaporation operates rapidly, typically within less than an hour, injecting helium-rich plasma into coronal magnetic structures; the FIP fractionation process acts over timescales of several days \citep{Zurbuchen2016}; and gravitational settling depletes helium from closed coronal loops on a timescale of approximately 1.5 days for helium \citep{Laming2019}. The observed helium abundance within an ICME therefore reflects the balance between these competing processes and the timing of CME eruption relative to the evolution of the source-region plasma.

Helium abundance also varies systematically across the internal substructures of an ICME. The shock and sheath region generally exhibits modest increases in helium abundance owing to compression and mixing with the upstream solar wind \citep{Fenimore1980}. However, the largest helium enhancements are consistently observed within the ejecta, particularly inside magnetic clouds, where the plasma retains the compositional characteristics of the erupting coronal flux rope. Consequently, helium abundance, together with enhanced heavy-ion charge states and elemental abundance ratios, provides an effective means of distinguishing ICME ejecta from the compressed sheath plasma.

Detailed studies of magnetic clouds further demonstrate that helium is not uniformly distributed throughout the flux rope but instead exhibits a systematic spatial variation \citep{Owen2018}. In both fast and slow magnetic clouds, the helium-to-proton density ratio generally increases from the leading edge toward the trailing edge of the structure. Fast magnetic clouds (radial speed $>420~{\rm km~s^{-1}}$) typically possess average He/H ratios of approximately 6\%, with values approaching 8\% near the trailing edge, whereas slow magnetic clouds generally maintain relatively uniform helium abundances of about 4--5\%. Although these values are considerably higher than those of the ambient solar wind (typically 2--3\%), the average helium abundance inside well-developed magnetic clouds often remains close to the commonly adopted ICME identification threshold of He/H $\approx 6\%$, indicating that helium enrichment within flux ropes is spatially structured rather than uniformly distributed.

The helium enrichment observed within magnetic clouds is closely linked to other compositional signatures of coronal origin. Elevated helium abundance is frequently accompanied by enhanced heavy-ion charge states, including increased O$^{7+}$/O$^{6+}$ ratios, together with enhanced abundances of low-first-ionization-potential (FIP) elements such as Mg, Si, and Fe \citep{Owen2018}. Examination of the elemental abundance ratio He/O further indicates that helium undergoes considerably weaker fractionation than low-FIP elements, with fast magnetic clouds exhibiting stronger He/O enhancement than slow magnetic clouds. These combined compositional signatures provide valuable constraints on magnetic reconnection, chromospheric plasma injection, coronal fractionation, and the thermal history of erupting magnetic structures.

Overall, helium abundance has emerged as one of the most powerful compositional diagnostics of ICMEs. Its strong dependence on solar activity, close association with flare intensity and active-region magnetic topology, and systematic variation across ICME substructures demonstrate that helium abundance preserves important information about CME initiation and coronal plasma processing. When interpreted together with heavy-ion charge states, elemental abundance ratios, and magnetic-cloud structure, helium abundance provides a comprehensive probe of magnetic reconnection, chromospheric evaporation, plasma confinement, and the thermodynamic evolution of CMEs from the solar corona into the heliosphere.

\subsection{ Stream (Corotating) Interaction Regions (SIR/CIR)}

The interaction between slow and fast solar wind streams produces one of the most important large-scale structures in the heliosphere, namely Stream Interaction Regions (SIRs) and their recurrent counterparts, Corotating Interaction Regions (CIRs). Since CIRs are formed by the compression of two solar wind streams with markedly different plasma properties and source regions, they provide a unique natural laboratory for investigating the evolution of helium abundance after plasma leaves the solar corona.  However, recent observations have demonstrated that the helium abundance ($A_{\mathrm{He}}$) evolves systematically within SIRs through a combination of plasma compression, differential particle transport, and magnetic mirroring, making helium an important diagnostic of kinetic processes operating within interaction regions \citep{Durovcova2019, Durovcova2020, Yogesh2023, Yogesh2026a}.

\begin{figure}[h!]
    \centering
    \includegraphics[width=1\linewidth]{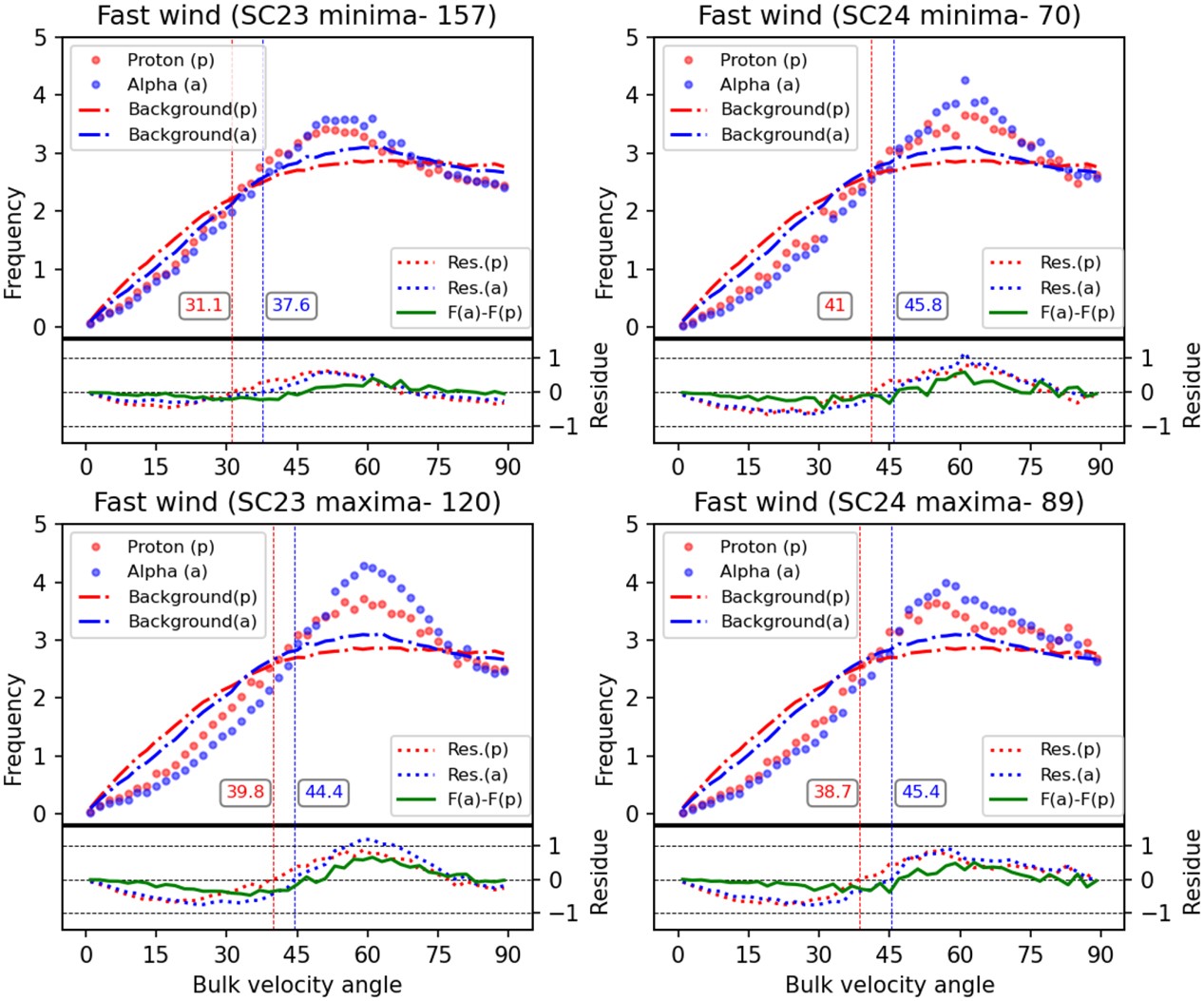}
    \caption{Proton and alpha-particle bulk velocity angle distributions in fast solar wind associated with SIRs. The bulk velocity angle (BA) is defined as the angle between the ion bulk velocity vector ($\mathbf{V}$) and the local magnetic field vector ($\mathbf{B}$), calculated as $\mathrm{BA}=\cos^{-1}\left(\frac{|\mathbf{B}\cdot\mathbf{V}|}{|\mathbf{B}||\mathbf{V}|}\right)$. Courtesy \citet{Yogesh2023}}
    \label{fig:fast_SIR}
\end{figure}

\begin{figure}[h!]
    \centering
    \includegraphics[width=1\linewidth]{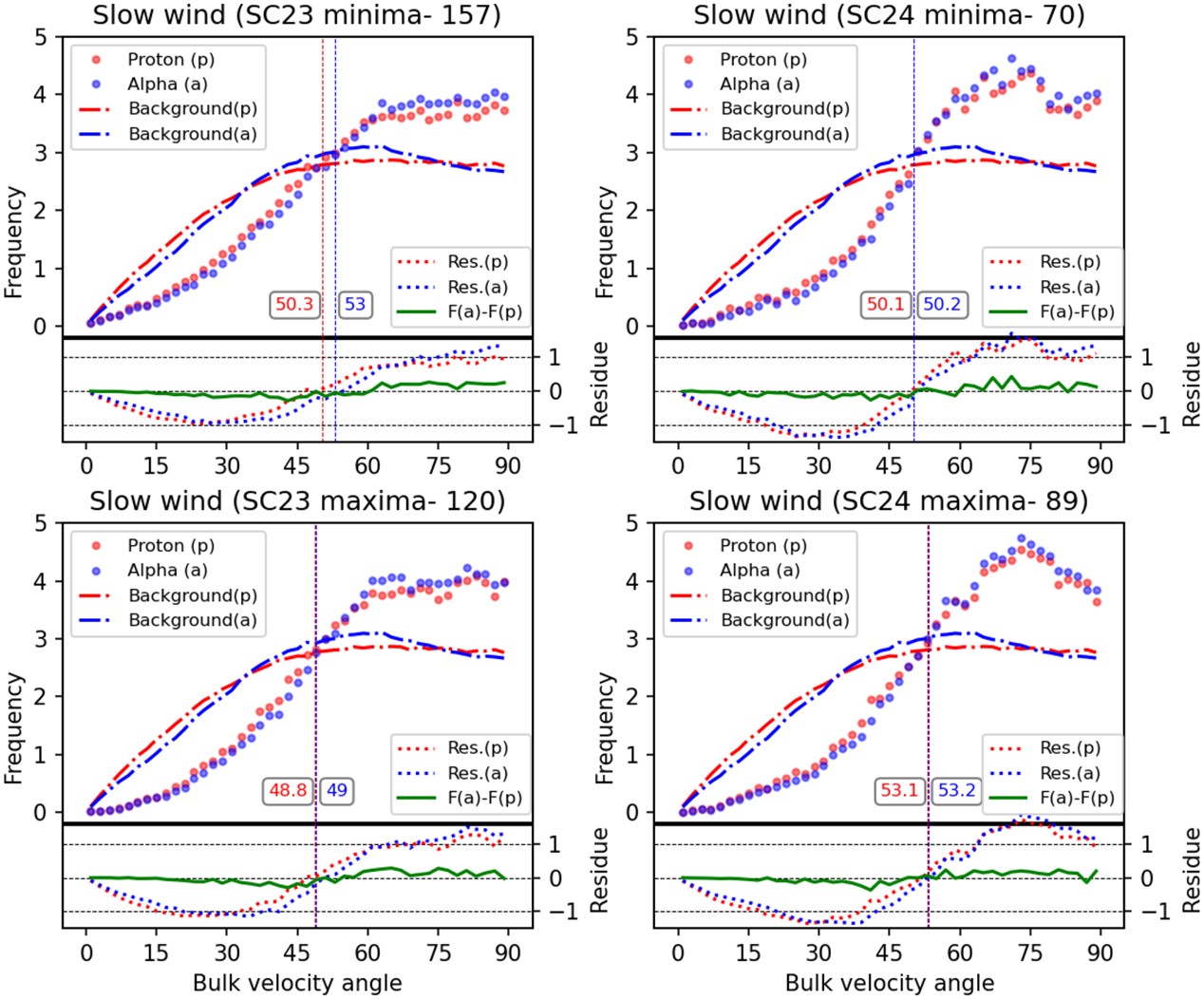}
    \caption{Proton and alpha-particle bulk velocity angle distributions in SIRs during slow solar wind. The bulk velocity angle (BA) is defined as the angle between the ion bulk velocity vector ($\mathbf{V}$) and the local magnetic field vector ($\mathbf{B}$), calculated as $\mathrm{BA}=\cos^{-1}\left(\frac{|\mathbf{B}\cdot\mathbf{V}|}{|\mathbf{B}||\mathbf{V}|}\right)$. Courtesy \citet{Yogesh2023}}
    \label{fig:slow_SIR}
\end{figure}

Figures~\ref{fig:fast_SIR} and \ref{fig:slow_SIR} compare the bulk velocity angle distributions (BADs) of protons and alpha particles in SIR-associated fast and slow solar wind, respectively, during the minima and maxima of Solar Cycles 23 and 24. In the upper panels, the measured distributions are shown together with the corresponding background solar-wind populations, while the lower panels show the residual distributions after background subtraction. The green curves represent the alpha--proton differences, and the vertical dashed lines mark the peak angles of the respective distributions. The bulk velocity angle (BA) is defined as the angle between the ion bulk velocity vector ($\mathbf{V}$) and the local magnetic field vector ($\mathbf{B}$), calculated as $\mathrm{BA}=\cos^{-1}\left(\frac{|\mathbf{B}\cdot\mathbf{V}|}{|\mathbf{B}||\mathbf{V}|}\right)$. Unlike pitch angle distributions, which describe the angles between individual particle velocities and the magnetic field, BADs characterize the orientation of the bulk plasma flow relative to the magnetic field. The absolute value of the dot product restricts the angle range to $0^\circ$--$90^\circ$, since orientations above $90^\circ$ are mapped to their supplementary angles, avoiding redundant representation of the flow--field orientation. In the fast solar wind, the alpha-particle peaks are systematically shifted toward larger bulk velocity angles relative to the proton peaks, indicating species-dependent flow dynamics and preferential transport of alpha particles. A similar proton--alpha offset is also evident in the SIR-associated slow solar wind, demonstrating that alpha particles retain distinct kinetic properties and respond differently from protons to the compression and transport processes within SIRs \citep{Yogesh2023}.

The compression region in a SIR/CIR is the sharp interface characterized by an abrupt decrease in proton density together with an increase in proton temperature, and this separates the relatively older, slow solar wind stream from the fast solar wind stream catching up from behind.

Beyond approximately 1 AU, mature CIRs frequently develop forward and reverse shocks, whereas closer to the Sun they remain dominated by compression without fully developed shocks \citep{Gosling2001, Jian2006}. Because the plasma on either side of the stream interface originates from fundamentally different coronal source regions, the interaction region exhibits pronounced gradients in helium abundance, alpha--proton differential streaming, plasma temperature, and magnetic field strength.

A comprehensive statistical investigation by  \cite{Durovcova2019} revealed that helium abundance exhibits a pronounced asymmetry across the stream interface. The compressed slow-wind region generally remains helium poor, with $A_{\mathrm{He}}$ frequently approaching values as low as $\sim1\%$, whereas the compressed fast-wind region displays significant helium enhancement relative to both the surrounding fast solar wind and the compressed slow wind. These observations demonstrate that CIRs are not simply mixing layers between two solar wind streams but instead represent dynamic plasma environments in which ion populations undergo systematic redistribution. The helium enhancement within the compressed fast-wind region provides one of the clearest observational signatures that heavy ions respond differently from protons during stream interaction.

The observed compositional asymmetry is closely linked to the evolution of alpha--proton differential streaming and the magnetic topology of the interaction region. In the ambient fast solar wind, alpha particles typically stream faster than protons by several tens of kilometers per second. As these alpha particles enter the converging magnetic field geometry of a CIR, the decreasing curvature of the interplanetary magnetic field produces a large-scale magnetic mirror that reflects a fraction of the outward-moving alpha particles. This magnetic mirroring results in a local accumulation of alpha particles within the compressed fast-wind region, increasing both the alpha-particle number density and the helium abundance. Conversely, in the compressed slow-wind region, the dominant reflected population consists primarily of protons, producing a relative increase in proton density and therefore a decrease in $A_{\mathrm{He}}$. At the same time, the magnetic mirror force progressively reduces the alpha--proton differential velocity ($V_{\alpha p}=V_{\alpha}-V_{p}$), demonstrating that the evolution of helium abundance and differential streaming are intrinsically coupled manifestations of the same transport process \citep{Durovcova2019}.

More recent observations have further strengthened this interpretation. Using an extensive statistical analysis spanning Solar Cycles 23 and 24 \citep{Yogesh2023} demonstrated that alpha particles exhibit systematically larger bulk-velocity angles relative to the local magnetic field than protons within the compressed fast-wind region. The transition between ambient solar wind and SIR populations occurs at bulk-velocity angles approximately $5^{\circ}$ larger for alpha particles than for protons, providing independent observational evidence that magnetic mirroring preferentially redistributes alpha particles within the compressed plasma. The study also revealed a pronounced solar-cycle dependence in the spatial distribution of helium abundance. During Solar Cycle 23, the stream interfaces identified using alpha particles and protons were generally well aligned. Beginning near the Cycle 23 minimum, however, the alpha-particle stream interface progressively shifted toward the compressed fast-wind region, becoming particularly pronounced during the weaker Solar Cycle 24. Simultaneously, the background helium abundance decreased from approximately 4--5\% during Solar Cycle 23 to only 2--3\% during Solar Cycle 24, indicating that long-term variations in coronal helium fractionation contribute to the observed compositional structure of CIRs in addition to the local kinetic processes operating within the interaction region.

Taken together, these observations demonstrate that helium abundance within SIRs and CIRs is governed by a complex interplay between coronal source composition and in-situ plasma transport. Differential alpha--proton streaming, preferential alpha-particle pile-up, magnetic mirroring, plasma compression, and solar-cycle-dependent variations in coronal helium abundance collectively determine the observed compositional structure.

\subsection{Pickup Ions}

\begin{figure}[h!]
    \centering
    \includegraphics[width=1\linewidth]{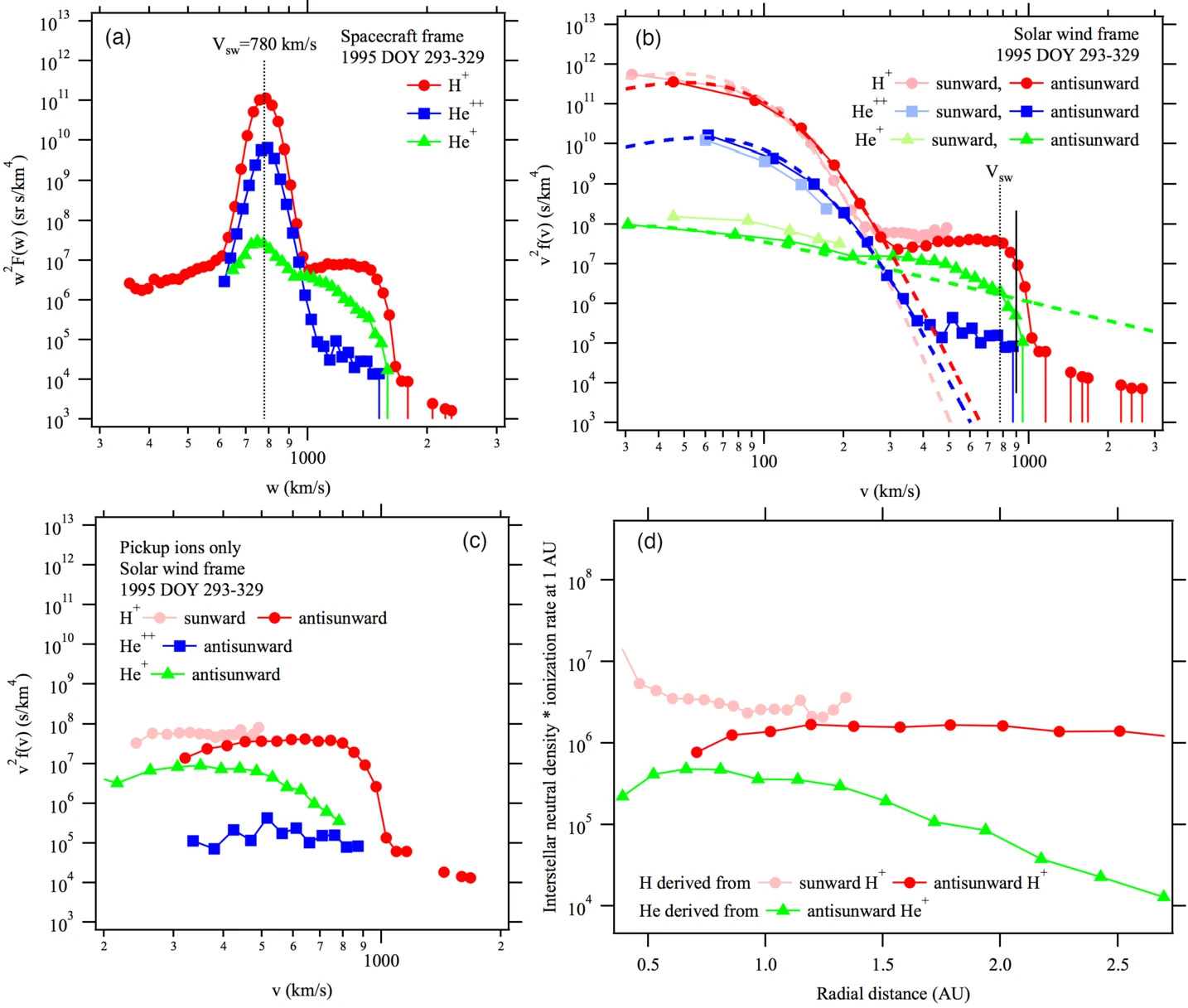}
    \caption{Solar-wind and pickup-ion (PUI) observations from Ulysses/SWICS. (a) Spectra of H$^{+}$, He$^{2+}$, and He$^{+}$ as a function of particle speed, $w$, in the spacecraft reference frame. (b) Spectra as a function of particle speed, $v$, in the solar-wind plasma reference frame. Red and green dashed curves indicate kappa-distribution fits to the solar-wind H$^{+}$ and He$^{2+}$ populations, respectively. (c) Interstellar PUI spectra in the plasma reference frame, obtained after subtracting the solar-wind and inner-source contributions, showing their anisotropy. (d) Radial dependence of interstellar neutral hydrogen and helium densities derived from PUI measurements; the helium density may be underestimated due to PUI anisotropy. Courtesy \citet{Zirnstein2022}.}
    \label{fig:pickup_ions}
\end{figure}

In addition to the dominant doubly ionized helium population ($\mathrm{He}^{2+}$) originating from the solar corona, the heliosphere also contains a distinct population of singly ionized helium ($\mathrm{He}^{+}$) known as helium pickup ions (PUIs). Early observations revealed that $\mathrm{He}^{+}$ can occur in unusually cold solar-wind plasma, such as that occasionally observed within coronal mass ejections (CMEs) \citep{Gosling1980, Schwenn1980}. However, the primary source of interplanetary $\mathrm{He}^{+}$ is the ionization of interstellar neutral helium atoms that penetrate deep into the heliosphere before becoming ionized through photoionization, electron-impact ionization, or charge exchange processes \citep{Moebius1985}. Once ionized, these particles are ``picked up'' by the interplanetary magnetic field and accelerated to velocities comparable to the solar wind speed. Owing to solar gravitational focusing, the flux of helium pickup ions exhibits a pronounced enhancement in the downstream direction of the interstellar neutral flow, producing the well-known helium focusing cone \citep{Rucinski2003, Gloeckler2004}. Observations of solar-wind and pickup-ion populations, including the distinct $\mathrm{He}^{+}$ component, are shown in Figure~\ref{fig:pickup_ions}. Particle speeds are initially presented in the spacecraft frame ($w$), representing the raw instrumental measurements integrated over the detector field of view. Transforming the distributions into the solar-wind plasma frame ($v$) removes the bulk convective contribution and accounts for the relative motion between the spacecraft and the solar wind. This transformation allows the distributions to be analyzed in the co-moving plasma frame, where processes such as pitch-angle scattering, nonadiabatic heating, and adiabatic expansion occur. It also facilitates the modeling and subtraction of the background solar-wind core-ion and inner-source pickup-ion populations, thereby isolating the pristine interstellar pickup-ion velocity distribution.
The production of $\mathrm{He}^{+}$ can also occur in situ through charge-exchange interactions between solar-wind alpha particles and neutral gases. This process is particularly important in cometary environments, where charge exchange between $\mathrm{He}^{2+}$ and neutral volatiles in the coma generates enhanced $\mathrm{He}^{+}$ populations. Measurements of the $\mathrm{He}^{+}/\mathrm{He}^{2+}$ ratio have been used to reconstruct cometary neutral density profiles and to investigate solar-wind interaction processes at comets \citep{Fuselier1991, Shelley1987, Burch2015, Wedlund2016}.

Because helium possesses one of the lowest ionization probabilities among the major neutral species entering the heliosphere, neutral helium can survive to relatively small heliocentric distances before ionization. As a result, $\mathrm{He}^{+}$ becomes the most abundant interstellar pickup-ion species near 1~AU \citep{Rucinski1996,Rucinski1998}. The velocity distribution functions (VDFs) of helium PUIs are highly variable and respond strongly to changes in the interplanetary magnetic field, solar-wind density, compression and rarefaction regions, and ionization rates. An anti-correlation between the $\mathrm{He}^{+}/\mathrm{He}^{2+}$ ratio and solar-wind speed has also been reported, indicating a close connection between pickup-ion production and large-scale solar-wind structure \citep{Rucinski2003}.

Helium pickup ions are of particular importance because they constitute an efficient seed population for particle acceleration at interplanetary shocks and CIRs. Significant enhancements of $\mathrm{He}^{+}$ relative to solar-wind alpha particles have been observed near interplanetary shocks \citep{Chotoo2000}. Similarly, \citep{Kucharek2003} reported enhanced energetic $\mathrm{He}^{+}/\mathrm{He}^{2+}$ ratios in nearly all CIRs observed near 1~AU, suggesting that pickup ions are preferentially accelerated to suprathermal energies. Since freshly injected pickup ions can attain velocities up to approximately twice the solar-wind speed \citep{Moebius1985}, they provide a readily available source of particles for further acceleration by shocks and compressions.

Recent measurements from \citet{Starkey2020} using the Hot Plasma Composition Analyzer (HPCA) \citep{Young2016} have provided unprecedented observations of helium pickup-ion velocity distributions across interplanetary shocks. These studies demonstrate that both quasi-perpendicular and quasi-parallel shocks can accelerate, heat, and scatter $\mathrm{He}^{+}$ pickup ions, although the acceleration mechanisms differ substantially between the two geometries. In quasi-perpendicular shocks, reflected pickup-ion populations have been observed upstream of the shock, with velocities reaching several times the solar-wind speed, while downstream distributions often develop power-law tails indicative of efficient shock acceleration and wave--particle interactions \citep{Starkey2024}. These observations highlight the important role of helium pickup ions in heliospheric particle acceleration and kinetic plasma processes.

\section{Helium in Magnetic Switchbacks}

The PSP mission has revealed the ubiquitous presence of large-amplitude, S-shaped magnetic structures in the inner heliosphere, commonly referred to as magnetic switchbacks \citep{Bale2019, Kasper2019, Horbury2020}, which are characterized by intermittent reversals or large deflections of the magnetic field. 

\citet{McManus2022} investigated the alpha-particle density and abundance variations inside and outside magnetic switchbacks and found no consistent difference in the alpha-to-proton abundance ratio, $n_{\alpha}/n_{\mathrm{p}}$, between the two regions. They also found no systematic compositional signature when switchbacks were separated according to the ratio $V_{\alpha p}/V_{\mathrm{pw}}$, where $V_{\alpha p}$ is the alpha--proton differential speed and $V_{\mathrm{pw}}$ is the wave phase speed of the switchback. Their analysis of the spherical polarization of alpha-particle velocities showed that alpha particles tend to move in phase within switchbacks. Consequently, the measured alpha-particle velocity can either increase, remain approximately unchanged, or decrease depending on the relative magnitudes of $V_{\alpha p}$ and $V_{\mathrm{pw}}$. In particular, for $V_{\alpha p}<V_{\mathrm{pw}}$, the alpha particles move in phase on a sphere of smaller radius, leading to a reduction in their observed velocity.

\begin{figure}[h!]
    \centering
    \includegraphics[width=1\linewidth]{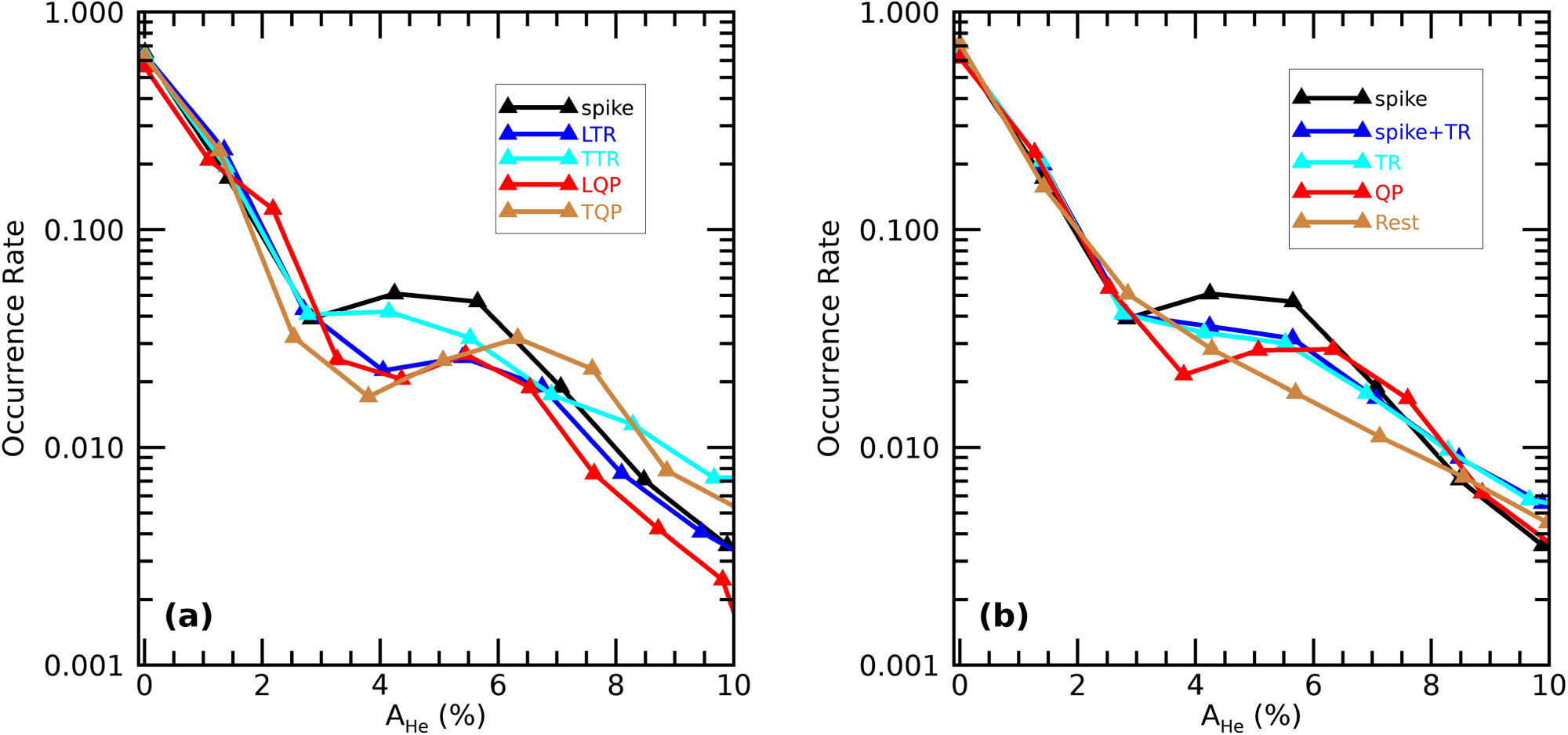}
    \caption{The occurrence rates of the alpha-to-proton abundance ratio ($A_{\mathrm{He}}$) inside and outside switchbacks. Panel (a) shows the variation of $A_{\mathrm{He}}$ across different regions of switchbacks, while panel (b) compares the $A_{\mathrm{He}}$ distributions between the combined switchback and non-switchback regions. Reproduced by permission of the AAS. Courtesy \citet{Huang2023}.
}
    \label{fig:h_switchback}
\end{figure}

Using PSP observations, \citet{Huang2023} reported the presence of both helium-rich and helium-poor populations inside and outside switchbacks, suggesting that these structures can contain solar-wind plasma originating from both open and closed magnetic-field regions on the Sun. Importantly, they found that the helium-poor population dominates within switchbacks, implying a substantial contribution from plasma originating in closed-field regions. The simultaneous presence of small-scale current sheets and characteristic helium-abundance signatures supports a scenario in which at least some switchbacks may originate in the solar atmosphere through interchange-reconnection processes. The occurrence-rate distributions of the alpha-to-proton abundance ratio ($A_{\mathrm{He}}$) inside and outside switchbacks are shown in Figure~\ref{fig:h_switchback}. In panel~(a), the spike, leading transition region (LTR), trailing transition region (TTR), leading quiet period (LQP), and trailing quiet period (TQP) are represented by black, blue, cyan, red, and brown curves, respectively. Panel~(b) compares the distributions for the spike, the combined spike and transition regions (spike+TR), the combined leading and trailing transition regions (TR), the combined leading and trailing quiet periods (QP), and the rest of the solar wind, represented by black, blue, cyan, red, and brown curves, respectively.

Further evidence for the kinetic interaction between switchbacks and heavy ions was provided by \citet{Perrone2024}, who investigated switchbacks observed by Solar Orbiter while the spacecraft was embedded in slow Alfv\'enic solar wind at $\sim0.64$~AU. They found that magnetic deflections associated with switchbacks were correlated with alpha-particle temperature, suggesting that switchbacks may contribute to the preferential heating of heavy ions. The switchbacks were also associated with strong deformations of the ion velocity distribution functions (VDFs), indicating that their influence extends beyond large-scale magnetic-field deflections to the kinetic properties of the plasma.

Together, these observations demonstrate that helium provides a valuable diagnostic of the origin and kinetic evolution of switchbacks.

\section{Solar Cycle Dependence of Helium Abundance}

\begin{figure}[h!]
    \centering
    \includegraphics[width=\linewidth]{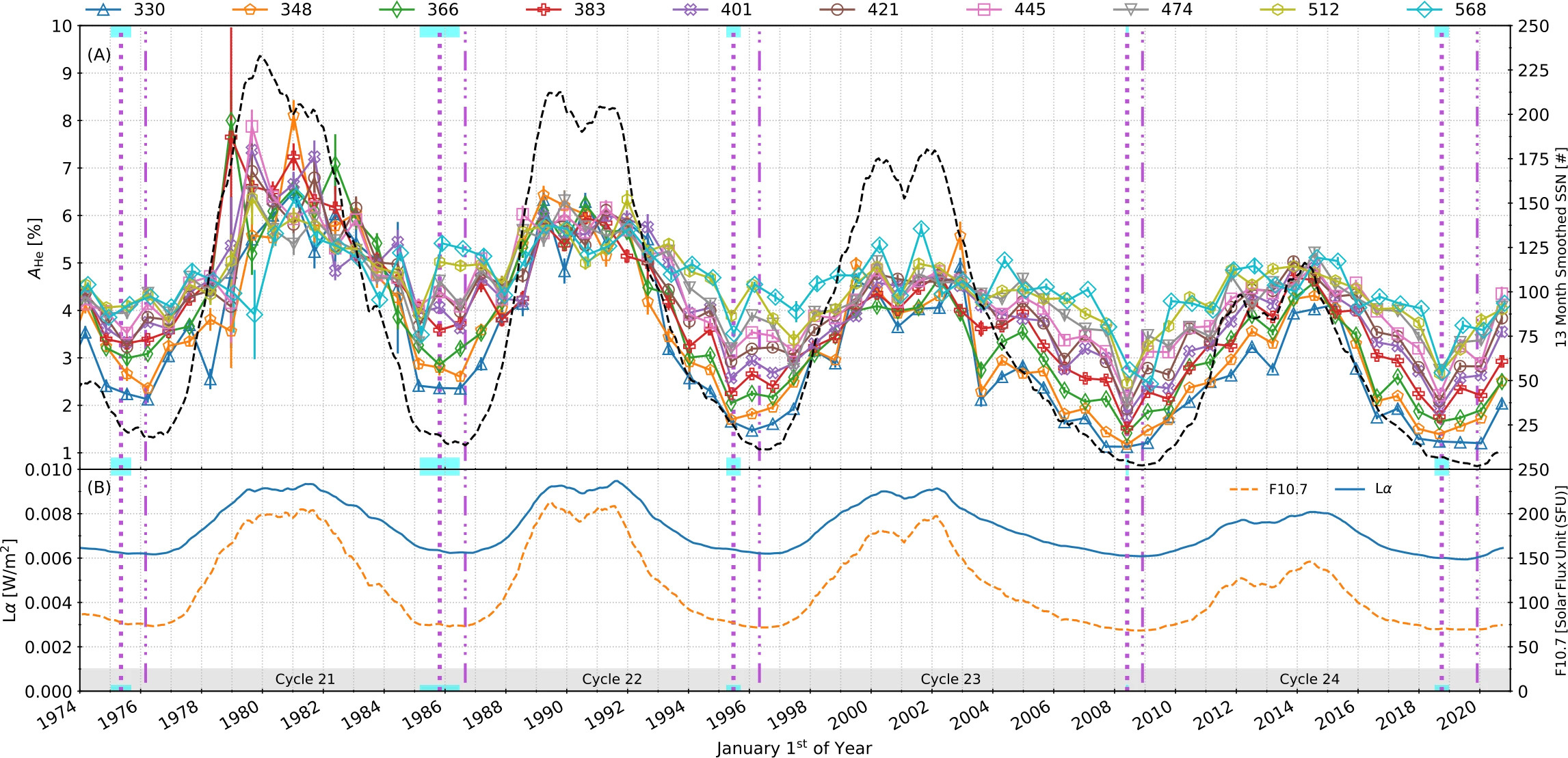}
    \caption{Solar-cycle variation of helium abundance ($A_{\mathrm{He}}$) in the solar wind from nearly five decades of OMNI observations, shown for different solar-wind speed ranges along with sunspot number, Lyman-$\alpha$ irradiance, and F10.7 cm radio flux. The pronounced modulation and early rise of $A_{\mathrm{He}}$ relative to conventional solar-activity proxies highlight its potential as a precursor of solar-cycle transitions. Courtesy \citet{Alterman2021}.}
    \label{fig:solarcycle}
\end{figure}

Helium abundance exhibits one of the strongest long-term compositional responses to the 11-year solar activity cycle. Long-term observations obtained by Wind, ACE, and earlier spacecraft demonstrate that the annual mean helium abundance closely follows the sunspot cycle, particularly within the slow solar wind, where the amplitude of variation exceeds a factor of three between solar minimum and solar maximum \citep{Aellig2001, Kasper2007, Alterman2021, Yogesh2021}. The long-term solar-cycle modulation of helium abundance, together with its relationship to different solar-activity proxies, is illustrated in Figure~\ref{fig:solarcycle}. During the maximum of Solar Cycle 23, helium abundance in slow solar wind commonly reached values between 4 and 5\%, whereas during the unusually deep minimum separating Solar Cycles 23 and 24 it frequently decreased to nearly 1\%, representing the lowest helium abundances measured during the space age.

An intriguing feature of this solar-cycle dependence is that the response of helium abundance is not simultaneous across all solar-wind speeds. Instead, the phase lag between helium abundance and sunspot number increases systematically with increasing solar-wind speed \citep{Alterman2019}. This behavior suggests that slow solar wind originates from magnetic structures whose plasma composition responds rapidly to changes in solar activity, whereas fast solar wind emerging from long-lived coronal holes reflects conditions established higher in the corona and therefore evolves more gradually.

A particularly remarkable discovery by \citet{Alterman2021} is the occurrence of the so-called ``helium shutoff'' a rapid depletion followed by recovery of helium abundance immediately preceding the onset of a new solar cycle. Unlike the general solar-cycle modulation as shown in \cite{Kasper2007} and \cite{Yogesh2021}, which depends on wind speed, the helium shutoff occurs nearly simultaneously across all solar-wind streams faster than approximately 350~km\,s$^{-1}$. This behavior indicates that the phenomenon is driven by a global process rather than by local acceleration physics. Statistical analysis demonstrated that the shutoff precedes sunspot minimum by approximately 229--300 days and is closely associated with the equatorial cancellation of toroidal magnetic flux during the overlap of successive solar cycles. These observations from \citet{Alterman2021} suggest that helium abundance responds to large-scale magnetic-field reorganization before conventional indicators of solar activity become apparent, making helium a potential precursor of impending solar cycle transitions.

\citet{Alterman2021} and \citet{Yogesh2021} showed that the solar-cycle variation of helium abundance exhibits a systematic time lag relative to conventional solar-activity proxies, with the lag depending on solar-wind speed. This speed-dependent lag indicates that helium abundance retains information about the evolving magnetic and coronal source regions of the solar wind.

\section{Latitudinal and Longitudinal Variations}

\citet{Kasper2007} have found during solar minimum, when the large-scale magnetic field is relatively well ordered, spacecraft near the ecliptic observe a pronounced six-month periodicity in helium abundance. This modulation arises from the 7.25$^\circ$ inclination between the solar equator and the ecliptic plane, causing Earth-orbiting spacecraft to sample different heliographic latitudes throughout the year .

\begin{figure}[h!]
    \centering
    \includegraphics[width=0.75\linewidth]{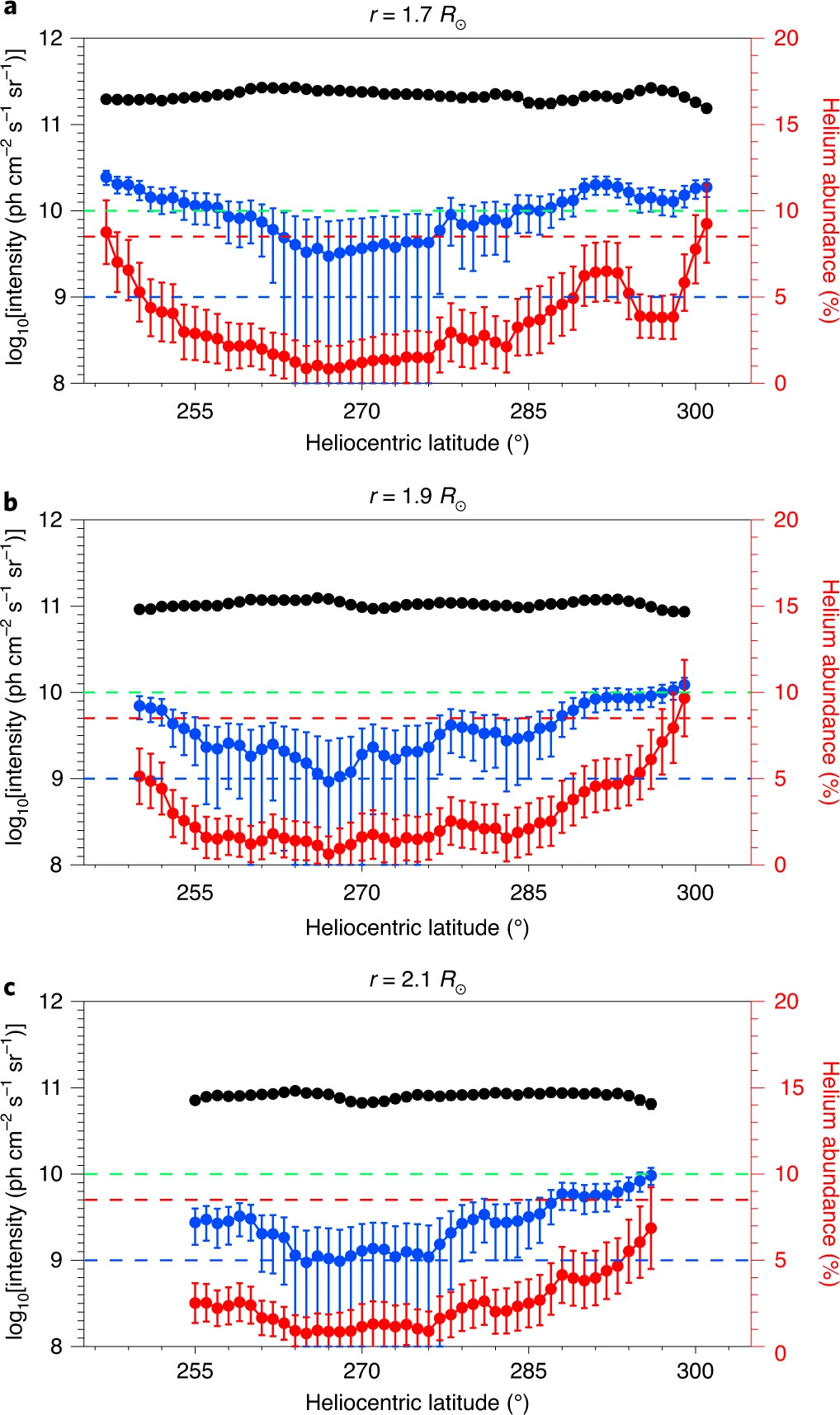}
    \caption{Latitudinal variation of coronal helium abundance and H\,\textsc{i} and He\,\textsc{ii} emission intensities at heliocentric distances of (a) $1.7\,R_{\odot}$, (b) $1.9\, R_{\odot}$, and (c) $2.1\,R_{\odot}$ above the solar surface. The red, black, and blue curves represent the helium abundance, H\,\textsc{i} emission intensity, and He\,\textsc{ii} emission intensity, respectively. Error bars indicate the $1\sigma$ uncertainties. The horizontal dashed lines represent previous estimates of the helium abundance at the edges of quiescent equatorial streamers during solar cycle 22 minimum (green), in the central regions of equatorial streamers (blue), and in the convection zone (red). Courtesy \citet{Moses2020}}
    \label{fig:latitudinal_helium}
\end{figure}

Coronal observations provide direct evidence for substantial latitudinal variations in helium abundance. As shown in Figure~\ref{fig:latitudinal_helium}, measurements at heliocentric distances of 1.7, 1.9, and 2.1~$R_{\odot}$ reveal significant variations in helium abundance across different coronal structures, with enhanced values generally associated with streamer regions. The observed H~\textsc{i} and He~\textsc{ii} emission intensities, together with comparisons with previously reported streamer-core, streamer-edge, and photospheric abundances, demonstrate that helium undergoes significant fractionation and transport in the extended corona \citep{Moses2020}.

Helium abundance is consistently lowest near the heliographic equator and increases systematically toward higher latitudes. Measurements indicate that the abundance rises by approximately 1\% per degree of heliographic latitude, while the lowest values, typically close to 1.5\%, are observed near crossings of the heliospheric current sheet (HCS) \citep{Kasper2007}. These observations suggest that the super-radial expansion of magnetic field lines within the streamer belt weakens Coulomb drag and suppresses the efficient transport of helium into the accelerating solar wind. In contrast, polar coronal holes exhibit relatively uniform helium abundances consistent with the weak fractionation characteristic of fast solar wind. \citet{Yogesh2024} also reported exceptionally low helium abundance events ($A_{\rm He}<1\%$) both near the Sun and at 1~AU. These low-$A_{\rm He}$ streams are preferentially observed near the HCS and were traced back to the boundaries of coronal holes, particularly large quiescent helmet streamers. The streamer-core region provides favorable conditions for gravitational settling of helium, leading to substantial helium depletion. Subsequent magnetic reconnection near the streamer cusp can release this helium-poor plasma into the solar wind, producing the observed very low-$A_{\rm He}$ events \citep{Yogesh2024}.

Longitudinal variations are likewise closely connected with the distribution of coronal holes, active regions, streamer belts, and pseudostreamers across the solar surface. As the Sun rotates, different magnetic source regions successively contribute plasma to the heliosphere, producing recurrent variations in helium abundance over individual Carrington rotations. Such longitudinal variability is particularly evident during periods of persistent coronal-hole activity and provides an important observational link between heliospheric plasma composition and the evolving magnetic topology of the solar corona.
\section{Heavy-Ion Composition}

Comparison of helium with heavier ions provides valuable insight into the fractionation processes operating in the solar atmosphere. Although helium is a high-first-ionization-potential element, its long-term variability exhibits similarities to that of heavy elements such as Fe, Si, Mg, Ne, O, C, and N. Statistical analyses have shown that, within the slow solar wind, the correlation between elemental abundance and solar activity generally increases with atomic mass, with iron displaying a solar-cycle dependence comparable to that of helium \citep{Kasper2012, Alterman2025c}.

This mass ordering is widely interpreted as evidence for gravitational settling within long-lived closed coronal loops. During solar minimum, plasma remains confined within magnetic loops for extended periods, allowing heavier ions to settle gradually toward lower coronal heights before being released through interchange reconnection or eruptive events. Consequently, both helium and heavy ions become increasingly depleted in the slow solar wind during periods of low solar activity. Simultaneous reductions as investigated by \citet{Kasper2012} in heavy-ion charge states during the Cycle 23/24 minimum further indicate that the associated plasma originated from cooler coronal source regions, where reduced proton flux weakened Coulomb drag and enhanced gravitational fractionation. These observations demonstrate that helium abundance cannot be interpreted independently but instead forms part of a broader pattern of elemental fractionation that reflects the thermal structure, magnetic confinement, and dynamic evolution of the solar corona.

\section{Kinetic Evolution of Alpha Particles}
The solar wind represents a weakly collisional plasma environment in which Coulomb collisions are generally insufficient to maintain local thermodynamic equilibrium during the expansion of plasma from the solar corona into interplanetary space. As a consequence, ion populations preserve signatures of their acceleration and heating histories through non-Maxwellian velocity distributions, temperature anisotropies, differential streaming, and suprathermal features. Among the different solar wind ion populations, alpha particles ($\mathrm{He}^{2+}$) are particularly important because of their distinct charge-to-mass ratio, preferential energization, and ability to store significant free energy in their velocity distributions. Although alpha particles represent only $\sim5\%$ of the solar wind ion number density, they contribute nearly $20\%$ of the total ion mass density and strongly influence the kinetic evolution, wave generation, and stability of the heliospheric plasma \citep{Gary1993, Maruca2012, Verscharen2019}. Therefore, alpha particles cannot be considered merely passive tracers of solar wind expansion but instead represent an active component of the energy and momentum exchange processes operating throughout the heliosphere.

\subsubsection{Alpha--Proton Differential Flow}

Alpha--proton differential flow, defined as the relative velocity difference between alpha particles and the proton core ($V_{\alpha p}=V_{\alpha}-V_p$), is one of the most important non-thermal characteristics of the solar wind. The existence of differential streaming demonstrates that the solar wind cannot be described as a single-fluid plasma, but instead consists of multiple ion populations that undergo distinct acceleration, heating, and transport processes. Among these populations, alpha particles exhibit particularly remarkable behavior because they frequently stream faster than the proton core despite being four times more massive. The origin and evolution of this preferential acceleration remain longstanding problems in heliophysics and provide fundamental constraints on models of coronal heating, solar-wind acceleration, and wave--particle interactions.
\begin{figure}[h!]
    \centering
    \includegraphics[width=0.75\linewidth]{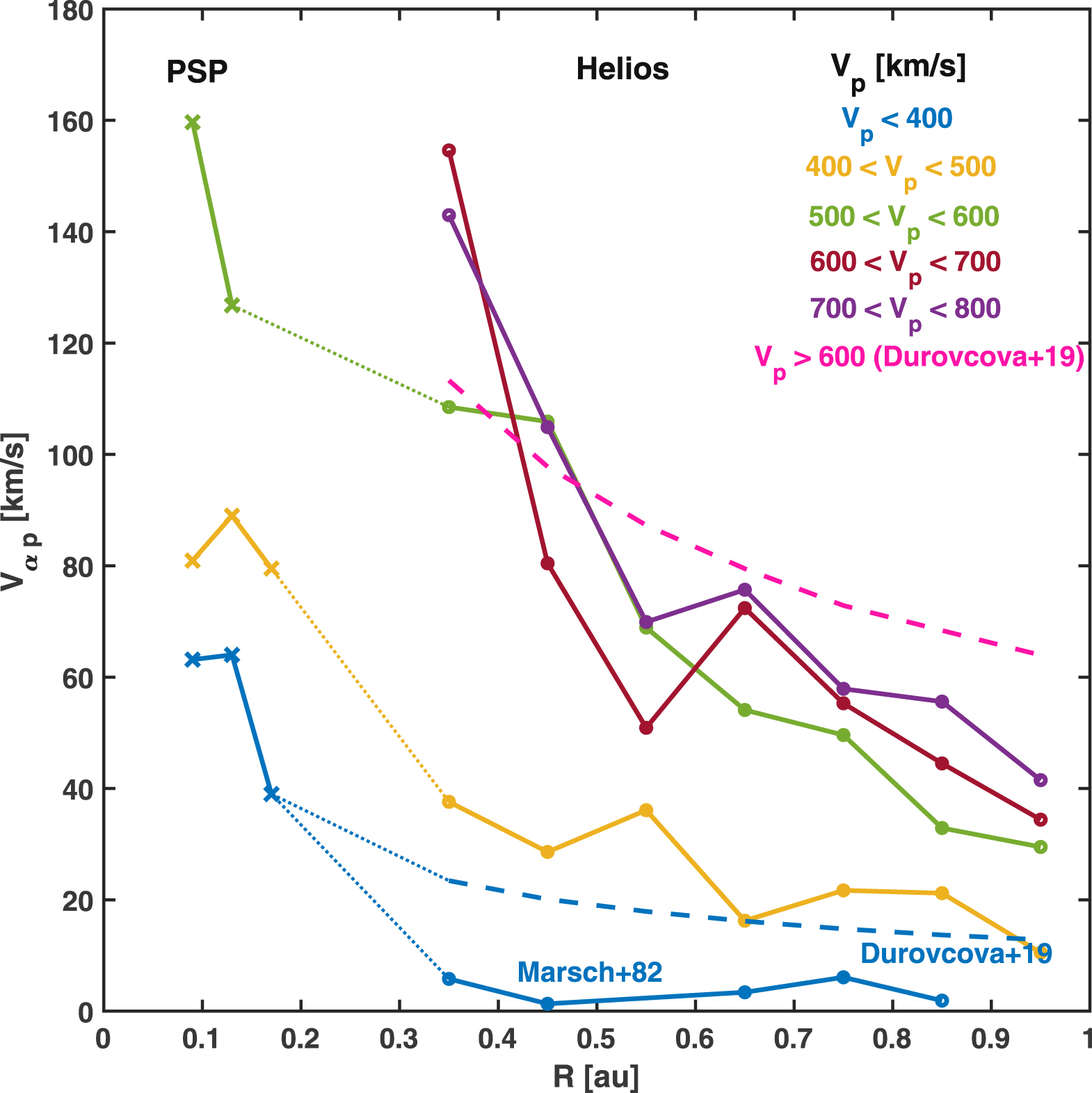}
    \caption{Radial evolution of the alpha--proton differential speed ($V_{\alpha p}=V_{\alpha}-V_{p}$) for different solar-wind speed regimes. PSP and Helios observations are shown by crosses and circles, respectively. Reproduced by permission of the AAS. Courtesy \citet{Mostafavi2022}.}
    \label{fig:differentialflow}
\end{figure}

Recent measurements by \citet{Mostafavi2022} using the PSP have provided direct observations of the solar-wind acceleration region, offering new insights into the evolution of alpha--proton differential flow. As shown in Figure~\ref{fig:differentialflow}, the alpha--proton differential speed decreases with increasing heliocentric distance, with the largest values observed in the fast solar wind closer to the Sun.

The first evidence for alpha-particle differential streaming emerged from early in situ measurements during the 1970s, which revealed that helium ions commonly possess larger bulk velocities than protons \citep{Robbins1970, Asbridge1976}. A comprehensive characterization of this phenomenon was subsequently provided by the Helios mission, whose observations between 0.3 and 1 AU established several of the fundamental properties of differential flow \citep {Marsch1982}. Alpha particles were found to stream systematically faster than protons, with the largest differential velocities occurring in high-speed solar wind originating from coronal holes. Moreover, the differential speed was observed to scale with the local Alfv\'en speed, often approaching $V_A$, suggesting that Alfv\'enic processes play a central role in both the acceleration and regulation of heavy ions. These observations provided the first evidence that alpha particles retain signatures of preferential acceleration occurring within the low corona before gradually evolving during solar-wind expansion.

The large-scale radial evolution of differential flow was later investigated by \citet{Neugebauer1996} using Ulysses, which sampled the solar wind over heliocentric distances extending from approximately 1.3 to 5.4 AU and across a wide range of heliographic latitudes. These observations demonstrated that the differential velocity decreases progressively as the solar wind propagates outward and that this evolution is governed primarily by solar-wind travel time rather than independently by heliocentric distance, latitude, or bulk wind speed \citep{Neugebauer1996}. The differential speed follows an approximate power-law dependence on travel time, indicating that cumulative interactions experienced during expansion dominate the long-term evolution of alpha-particle streaming. It also suggests that large-scale magnetic geometry plays a comparatively minor role in regulating differential flow. Similar evolutionary trends are also observed within transient structures such as interplanetary coronal mass ejections, implying that common physical mechanisms govern the evolution of alpha-particle streaming across diverse solar-wind environments.

Further insight into the physical regulation of differential flow was provided by observations from Wind. \citet{Alterman2018} demonstrated that the alpha--proton differential speed exhibits a strong dependence on collisional age and decreases approximately exponentially as Coulomb collisions accumulate during solar-wind expansion. Their analysis identified collisional relaxation as the dominant source of the observed spread in differential-flow measurements and showed that collisionally young solar wind preserves a characteristic Alfv\'enic signature inherited from the corona. Extrapolation toward the collisionless limit indicated that alpha particles asymptotically approach differential velocities of approximately $0.67\,V_A$, implying that much of the differential streaming observed near 1 AU remains a remnant of the initial coronal acceleration rather than being generated locally within interplanetary space.

Collectively, observations from \citet{Isenberg2009, Chandran2010, Bourouaine2011, Bourouaine2013} support a coherent picture of alpha--proton differential streaming. The differential flow is established in the low corona through preferential acceleration of alpha particles, most likely driven by ion-cyclotron resonance, stochastic heating, and Alfv\'en-wave turbulence. As the solar wind expands, this initial differential motion is progressively regulated through Coulomb collisions, wave--particle interactions, and kinetic instabilities, which act together to reduce the drift velocity while preserving a measurable remnant of its coronal origin. Because the available free energy associated with the differential drift can drive a variety of kinetic instabilities and contribute directly to preferential ion heating, alpha--proton differential flow occupies a central role in the kinetic evolution of the heliosphere and naturally leads to the development of the temperature anisotropies discussed in the following section.

\subsubsection{Temperature Anisotropy}

The kinetic state of alpha particles is commonly described using the temperatures perpendicular and parallel to the background magnetic field, which are represented by $T_{\perp\alpha}$ and $T_{\parallel\alpha}$, respectively. The ratio between these two quantities,
\begin{equation}
A_{\alpha}=\frac{T_{\perp\alpha}}{T_{\parallel\alpha}},
\end{equation}
defines the alpha-particle temperature anisotropy and provides a direct measure of the departure of the velocity distribution from isotropy. This anisotropy is a fundamental kinetic parameter because it determines the amount of free energy available for exciting electromagnetic fluctuations. Unlike an isotropic Maxwellian distribution, an anisotropic alpha population can destabilize plasma waves through resonant wave--particle interactions, leading to pitch-angle scattering and redistribution of energy in velocity space \citep{Gary1993, Marsch2006, Yogesh2025}. Consequently, temperature anisotropy plays a central role in regulating alpha-particle differential streaming, thermal evolution, and the onset of kinetic microinstabilities.
\begin{figure}[h!]
    \centering
    \includegraphics[width=0.75\linewidth]{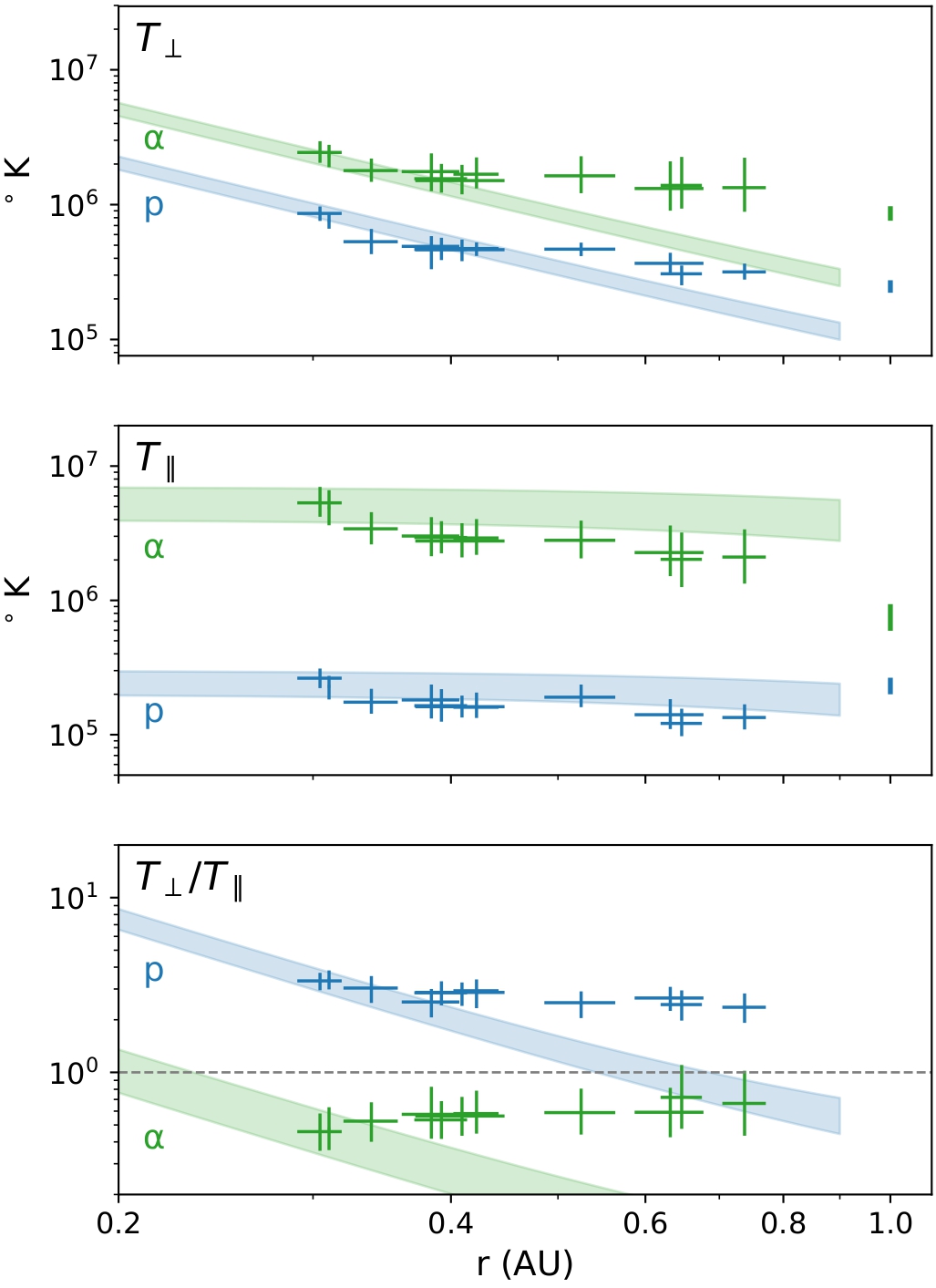}
    \caption{Radial evolution of proton and alpha-particle temperatures in fast solar wind streams compared with double-adiabatic CGL predictions. Courtesy \citet{Stansby2019}.}
    \label{fig:temperature_evolution}
\end{figure}

In addition to temperature anisotropy, the alpha-to-proton temperature ratio, ${T_{\alpha}/T_p}$
provides a complementary measure of helium ion evolution in the solar wind. While $T_{\perp\alpha}/T_{\parallel\alpha}$ describes the instantaneous structure of the alpha velocity distribution and determines the susceptibility of the plasma to instability excitation, $T_{\alpha}/T_p$ represents the cumulative outcome of preferential alpha heating, turbulent dissipation, adiabatic expansion, and collisional relaxation. Together, these two quantities provide a comprehensive description of alpha-particle thermodynamics, linking the microscopic kinetic processes occurring near the Sun with the large-scale evolution of the solar wind.

The radial evolution of proton and alpha-particle temperatures provides further evidence for non-adiabatic heating in the solar wind. As shown in Figure~\ref{fig:temperature_evolution}, measurements from continuous fast solar wind streams, spanning the inner heliosphere to 1~AU, show that both proton and alpha-particle temperatures decline more slowly with heliocentric distance than predicted by the double-adiabatic CGL model. The Chew--Goldberger--Low (CGL) theory provides a double-adiabatic fluid description of the evolution of plasma temperatures during the radial expansion of the solar wind. However, observations show that solar-wind ions, including alpha particles, often exhibit significant departures from the CGL predictions, particularly through enhanced perpendicular heating and the development of temperature anisotropies \citep{Verscharen2019}. The observations consist of measurements within individual high-speed streams, with the crosses representing the median temperature and their vertical extent indicating the interquartile range, while their horizontal extent represents the sampled radial range. The 1~AU measurements are obtained from the Wind data set. The CGL predictions shown by the shaded regions assume an ideal Parker-spiral magnetic field and solar-wind speeds of 600--800~km\,s$^{-1}$. Notably, alpha particles remain substantially hotter than protons throughout the observed radial range, demonstrating continued preferential heating and energy deposition into the solar wind during its expansion \citep{Stansby2019}.

\citet{Gupta2026} demonstrated a clear solar-cycle modulation of the alpha-to-proton temperature ratio ($T_{\alpha}/T_{p}$), with the strongest mass-proportional heating occurring in fast solar wind streams where $T_{\alpha}/T_{p}$ frequently exceeds 4. Their analysis further showed that the observed variation in $T_{\alpha}/T_{p}$ is controlled not only by Coulomb collisional effects but also by solar-cycle-dependent changes in solar wind source regions.

Observations throughout the heliosphere from \citet {Gary1993, Matteini2015, Verscharen2015} show that the alpha-proton drift velocity generally remains comparable to the local Alfv\'en speed, suggesting that kinetic processes regulate the differential streaming as the solar wind expands. As the plasma propagates away from the Sun, the magnetic field decreases more rapidly than the density, causing the Alfv\'en speed to decline. Consequently, the normalized differential velocity,
${V_{\alpha p}/V_A}$, increases with heliocentric distance. Once this quantity approaches or exceeds instability thresholds, electromagnetic fluctuations are generated and interact resonantly with alpha particles, reducing the drift and preventing unrestricted growth of differential streaming .

In situ observations from multiple heliospheric missions, PSP, Helios, and Wind, provide important evidence of how alpha-particle temperature anisotropy and heating vary with heliocentric distance and vary systematically with bulk solar wind speed, radial distance, and Coulomb collisional age ($A_c$) \citep{Marsch1982, Kasper2008, Maruca2012, Mostafavi2025}.

Close to the Sun ($R < 0.1~\mathrm{AU}$), \citet{Mostafavi2025} showed that ion temperature anisotropies, preferential heating, and acceleration of alpha particles are strongly organized by the local Alfv\'en Mach number. In the sub-Alfv\'enic regime, alpha particles exhibit enhanced perpendicular temperatures, with $T_{\alpha\perp} > T_{\alpha\parallel}$, which gradually diminish across the Alfv\'enic surface. This has been attributed to resonant absorption of Alfvén-cyclotron wave fluctuations preferentially heats alpha particles perpendicular to the magnetic field, generating strong perpendicular anisotropy \citep{Mostafavi2025}.  The alpha-to-proton temperature ratio, $T_{\alpha}/T_p$, can reach values of approximately $4\text{--}8$ near the sub-Alfv\'enic surface \citep{Mostafavi2022, Mostafavi2025, Xiong2026}. The simultaneous increase in both $T_{\alpha\perp}$ and $T_{\alpha\parallel}$ across the Alfv\'enic transition suggests the operation of multiple heating mechanisms. In addition to ion-cyclotron resonance, stochastic heating, Landau damping of compressive modes, and nonlinear pitch-angle scattering may contribute to the observed alpha-particle heating and redistribution of energy in velocity space.

Measurements at intermediate and larger heliocentric distances provide further information about alpha-particle velocity distributions. At approximately $0.3~\mathrm{AU}$, reduced three-dimensional alpha-particle velocity distribution functions (VDFs) measured by Helios 2 show pronounced elongation perpendicular to the magnetic field, consistent with $T_{\perp\alpha} > T_{\parallel\alpha}$. The distributions also exhibit field-aligned double-humped or beam-like structures, indicating that alpha particles can stream faster than protons \citep{Marsch1982, Perrone2024}. At $1~\mathrm{AU}$, Wind observations show that alpha-particle anisotropy occupies a bounded region in the $(\beta_{\parallel\alpha}, A_{\alpha})$ parameter space, approximately satisfying `$0.1 < A_{\alpha} < 10,\qquad 10^{-3} < \beta_{\parallel\alpha} < 1$` where $\beta_{\parallel\alpha}$ is the ratio of alpha-particle parallel thermal pressure to magnetic pressure. The resulting distribution has a characteristic distorted, rhomboid-like shape \citep{Li2023, Perrone2024}.

The occurrence and properties of alpha-particle temperature anisotropy also depend strongly on solar wind speed. Statistical analysis of more than 3.1 million Wind spectra shows that anisotropy events occur more frequently in the slow solar wind, defined here as $v_{\mathrm{sw}} < 500~\mathrm{km\,s^{-1}}$ \citep{Li2023}. Slow streams are generally collisionally old, with high Coulomb number $N$ or collision age $A_c \gg 0.1$ \citep{Maruca2012}. They exhibit weak alpha--proton differential streaming, with normalized differential velocity  $V_{\alpha p}/V_A \approx 0$. The parallel temperatures of alpha particles and protons are approximately equal, such that $T_{\parallel\alpha}/T_{\parallel p} \sim 1$. These streams also have relatively low alpha parallel plasma beta, $\beta_{\parallel\alpha} \approx 0.07$, and a strong one-to-one correlation between alpha-particle and proton anisotropies as
$T_{\perp\alpha}/T_{\parallel\alpha} \approx T_{\perp p}/T_{\parallel p}$. Moreover, in slow solar wind streams, the evolution of $T_{\alpha}/T_p$ and $T_{\perp\alpha}/T_{\parallel\alpha}$ appears to be closely coupled, suggesting that localized wave--particle interactions play an important role in controlling alpha energization.

In contrast, fast solar wind streams ($v_{\mathrm{sw}} > 500~\mathrm{km\,s^{-1}}$) are generally collisionally young, with $A_c \leq 0.1$, across the examined radial distances \citep{Maruca2011, Maruca2012, Li2023}. They exhibit lower relative alpha anisotropy, higher parallel beta ($\beta_{\parallel\alpha} \approx 0.15$), and no clear direct correlation between proton and alpha-particle anisotropies, implying that different heating mechanisms and instability constraints operate under different solar wind conditions. Their normalized differential drift is typically $0.4 < V_{\alpha p}/V_A < 0.6$, while the parallel alpha-particle temperature is substantially higher than the proton temperature, with $T_{\parallel\alpha} \approx 3\text{--}6\,T_{\parallel p}$ and peaking at values near $4\,T_{\parallel p}$ commonly reported \citep{Marsch1982}.

As the solar wind expands from approximately $0.05~\mathrm{AU}$ to $1~\mathrm{AU}$, the temperature ratio generally decreases towards unity, indicating a reduction in the difference between alpha-particle and proton temperatures. Cumulative Coulomb collisions contribute to this trend. In contrast, the relative anisotropy, defined as $A_{\alpha}/A_p$, increases with heliocentric distance in the reported observations. These trends reveal an inverse correlation between relative heating and relative anisotropy, with a correlation coefficient of $r \approx -0.71$ \citep{Xiong2026}.

Simulation and modeling studies by \citet{ Maruca2012, Perrone2014, Li2023} provide important insights into the physical processes governing alpha-particle temperature anisotropy and heating in the solar wind. Linear Vlasov theory provides a framework for examining the kinetic behavior of alpha particles in a magnetized, collisionless plasma consisting of protons, electrons, and a minor population of fully ionized helium nuclei ($\mathrm{He}^{2+}$). The charge-to-mass ratio of alpha particles differs from that of protons, with $Z/A=1/2$, allowing them to interact resonantly with plasma waves at different frequencies and wavenumbers. An isotropic temperature distribution corresponds to $A_{\alpha}=1$ for alpha particles. Linear Vlasov analyses also incorporate an anisotropy coupling parameter, $\Lambda$, to describe the relationship between the two species' temperature anisotropies. A value of $\Lambda=0.25$ has been reported to reproduce the observed positive correlation between proton and alpha-particle anisotropies, indicating that the kinetic properties of alpha particles are linked to those of the background proton population.

The modeling results further indicate that alpha-particle heating mechanisms depend strongly on the differential streaming between alpha particles and protons. In the slow solar wind, where the normalized differential velocity is generally small, alpha-particle cyclotron-resonant damping can contribute to preferential perpendicular heating. Through resonant wave--particle interactions, this process increases the perpendicular alpha-particle temperature, while the parallel temperatures of protons and alpha particles can remain comparable. In the fast solar wind, where $V_{\alpha p}/V_A$ typically ranges from $0.4$ to $0.6$, the dominant heating processes may change with increasing differential velocity. In the model results, alpha-particle cyclotron resonance becomes less effective when the normalized differential drift exceeds approximately $0.5$, whereas Landau damping becomes more important. This process preferentially energizes particles along the magnetic field and can produce substantial parallel alpha-particle superheating, with $T_{\parallel\alpha}$ approaching $4T_{\parallel p}$. These results offer a possible explanation for the contrasting alpha-particle temperature properties observed in slow and fast solar wind streams.

The modeling studies also highlight the close relationship between temperature anisotropy, differential streaming, and kinetic instabilities. Preferential heating can produce anisotropic velocity distributions, while the free energy associated with these distributions and differential streaming can excite kinetic instabilities. The resulting wave--particle interactions may scatter particles and regulate the anisotropy. Thus, alpha-particle temperature anisotropy is not merely an indicator of preferential heating.Therefore, temperature anisotropy should not be interpreted simply as a signature of heating but as a dynamic parameter that controls the subsequent evolution of the alpha population.

\subsubsection{Alpha-Particle Kinetic Instabilities}

For alpha particles, the instability conditions are determined by the combined effects of temperature anisotropy, alpha-proton differential streaming, and the thermal state of the background proton population. Because alpha particles possess a different charge-to-mass ratio compared with protons, they resonate with electromagnetic fluctuations at different characteristic frequencies and spatial scales. Consequently, alpha particles can independently excite kinetic waves rather than simply responding to proton-driven turbulence \citep{Gary1993, Maruca2012}. 

To investigate the kinetic origin of these departures, \citet{Hellinger2003} employed hybrid expanding box (HEB) simulations, in which the macroscopic expansion of the solar wind naturally drives kinetic instabilities that regulate the temperature anisotropies and alpha--proton differential flow. These results were subsequently extended by \citet{Hellinger2013}, who demonstrated that the nonlinear evolution of expansion-driven kinetic instabilities can produce substantial perpendicular heating and parallel cooling of both protons and alpha particles, leading to significant departures from the double-adiabatic CGL evolution. The resulting instability-driven fluctuations act as a regulating mechanism that limits the growth of temperature anisotropy and differential streaming, preventing alpha particles from developing distributions that are far from kinetic equilibrium.

The nature of the unstable mode depends primarily on the direction of the alpha-particle temperature anisotropy. When perpendicular heating dominates and the distribution satisfies ${T_{\perp\alpha} > T_{\parallel\alpha}}$, the excess perpendicular energy can excite Alfv\'en/ion-cyclotron (A/IC) and mirror instabilities. The A/IC instability is driven by the resonant interaction between alpha particles and left-hand polarized electromagnetic waves propagating parallel to the background magnetic field. Through cyclotron resonance, these waves scatter alpha particles from perpendicular to parallel velocities, thereby reducing the temperature anisotropy. The mirror instability, in contrast, is a non-propagating compressive mode that develops due to perpendicular pressure excess and produces magnetic fluctuations capable of redistributing particles across pitch angles.

When the opposite anisotropy condition exists, ${T_{\parallel\alpha} > T_{\perp\alpha}}$, the excess parallel energy drives firehose-type instabilities. The parallel firehose instability and oblique firehose instability are generated when the magnetic tension is insufficient to balance the enhanced parallel particle pressure. These instabilities produce fluctuations that scatter particles toward larger pitch angles, increasing the perpendicular temperature and reducing the anisotropy. Thus, the four major instability branches---A/IC, mirror, parallel firehose, and oblique firehose---define the primary stability boundaries within which alpha-particle velocity distributions evolve \citep{Gary1993, Hellinger2006}.

The role of these instabilities is particularly important because alpha-particle distributions are continuously driven away from equilibrium by solar wind expansion. In an expanding plasma, conservation of the first adiabatic invariant naturally produces perpendicular cooling at a different rate compared with parallel cooling, leading to the development of temperature anisotropy. Similarly, preferential heating processes near the Sun generate enhanced perpendicular or parallel temperatures depending on the dominant wave-particle interaction. Without an efficient regulation mechanism, these processes would generate extremely large anisotropies. Instead, instability-driven scattering limits the accessible range of $T_{\perp\alpha}/T_{\parallel\alpha}$, resulting in the observed distributions remaining close to marginal stability.

\begin{figure}[h!]
    \centering
    \includegraphics[width=1\linewidth]{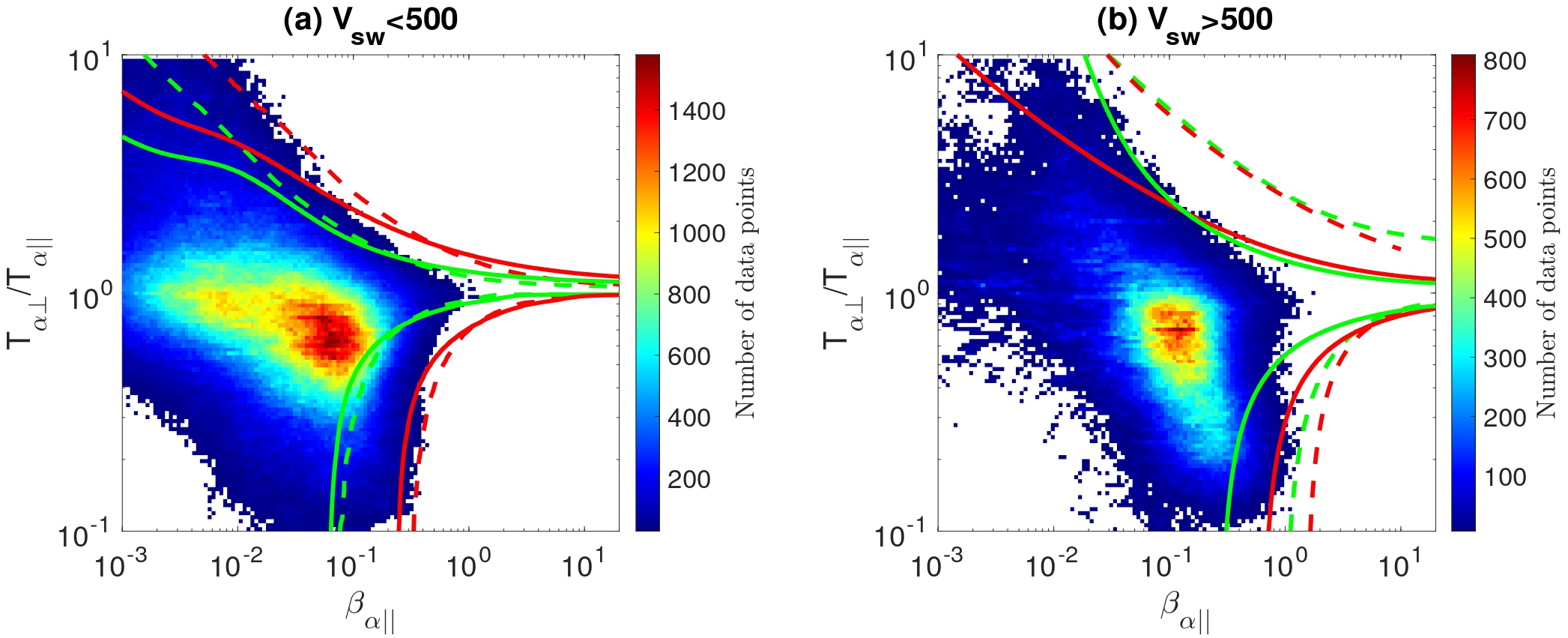}
    \caption{Alpha-particle temperature anisotropy versus parallel plasma beta for slow and fast solar wind, with theoretical thresholds of the A/IC, PF, mirror, and OF instabilities. Reproduced by permission of the AAS. Courtesy \citet{Li2023}.}
    \label{fig:alpha_instabilities}
\end{figure}

The first comprehensive observational evidence for this self-regulating behavior was obtained by \citet{Maruca2012} through an analysis of more than $1.8$ million alpha-particle velocity distribution functions measured by the Wind spacecraft. \citet{Hellinger2009, Hellinger2013, Verscharen2013} statistical study demonstrated that alpha-particle temperature anisotropies occupy a restricted region of the $(\beta_{\parallel\alpha},T_{\perp\alpha}/T_{\parallel\alpha})$ parameter space and are bounded by instability thresholds predicted from linear Vlasov theory. The observed anisotropy range became progressively narrower with increasing parallel plasma beta,

\begin{equation}
\beta_{\parallel\alpha}=
\frac{8\pi n_{\alpha} k_B T_{\parallel\alpha}}{B^2},
\end{equation}

indicating that high-beta plasmas are subjected to stronger kinetic constraints. These results provided direct evidence that kinetic instabilities actively regulate alpha-particle distributions throughout the heliosphere.
Figure~\ref{fig:alpha_instabilities} illustrates the observed distributions for slow and fast solar wind together with the theoretical thresholds of the Alfv\'en/ion-cyclotron (A/IC), parallel-firehose (PF), mirror, and oblique-firehose (OF) instabilities. The clustering of observations below these instability boundaries demonstrates that kinetic instabilities constrain the accessible alpha-particle temperature anisotropy in both slow and fast solar wind streams.
An important finding of the Wind observations was that alpha-particle distributions were more closely constrained by the mirror and oblique firehose instability thresholds than by the corresponding A/IC and parallel firehose limits \citep{Maruca2012}. This result was initially unexpected because one-dimensional A/IC and parallel firehose instabilities often possess lower theoretical thresholds in linear instability calculations. However, the difference arises from the distinct resonance properties of these instability modes. Mirror and oblique firehose instabilities are nearly non-propagating fluctuations and can interact directly with the thermal core of the alpha distribution, where the majority of particles reside. In contrast, A/IC and parallel firehose modes propagate with finite phase speeds and primarily resonate with particles located in the less populated suprathermal regions of the distribution. Therefore, although the latter modes may become unstable at lower theoretical thresholds, they are less efficient at regulating the bulk alpha population \citep{Gary1993, Maruca2012}.
In the study conducted by \citet{Maruca2012},the stability of alpha particles is also strongly coupled to the proton population. The solar wind is a multi-component plasma, and the presence of alpha particles modifies the collective response of the system. Wind observations revealed a positive correlation between proton and alpha temperature anisotropies, suggesting that both ion populations experience similar large-scale processes associated with solar wind acceleration and turbulent heating. However, linear kinetic calculations show that alpha-particle instability thresholds are strongly influenced by proton temperature anisotropy, whereas proton thresholds are only weakly affected by alpha particles because of their smaller number density.

The regulation of alpha-particle temperature anisotropy by kinetic instabilities also has broader implications for understanding ion heating throughout the heliosphere. Heavy ions such as carbon, oxygen, and iron exhibit large temperature enhancements in the solar corona, and similar kinetic constraints may determine the maximum anisotropies achievable by these species. Therefore, instability thresholds derived from alpha particles provide an important framework for interpreting remote observations of coronal ions, constraining theories of preferential ion heating, and developing kinetic models of solar wind acceleration \citep{Matteini2012, Verscharen2019}.

In summary, alpha-particle temperature anisotropy, differential streaming, and kinetic instabilities form a coupled regulatory system. Preferential heating and solar wind expansion generate anisotropic and drifting alpha distributions, while instability-driven wave-particle interactions limit these departures from equilibrium. The resulting balance between free-energy generation and kinetic regulation determines the observed alpha-particle distributions throughout the heliosphere and provides the foundation for understanding the thermal evolution of helium ions from the near-Sun environment to interplanetary space.

\section{Summary}

Over more than six decades of heliospheric exploration, helium has evolved from being regarded as a minor constituent of the solar wind to becoming one of the most powerful diagnostics of solar-wind origin, acceleration, and kinetic evolution. Despite significant advances in both observations and theory, several key questions regarding helium in the solar wind remain unresolved. Some of these questions are as follows:

\begin{enumerate}
\item Does helium control solar wind speed? If yes, how?

\item Why does helium abundance signal global changes in the Sun before the onset of a solar cycle?

\item How does helium abundance help in understanding the source processes in the Sun?

\item How does helium abundance help in understanding the processes closer to the Sun and farther away from it?

\item How does helium behaviour in the solar wind help in understanding the kinetic processes in the solar wind, particularly in the presence of transients such as interplanetary coronal mass ejections (ICMEs), stream/corotating interaction regions (SIRs/CIRs), and related structures?

\item What are the relative roles of the physical processes that determine helium abundance in the solar wind and interplanetary coronal mass ejections?

\item How efficiently can helium abundance be used to forecast the arrival of various transient dynamical events at 1~AU?

\end{enumerate}

Addressing the above questions requires coordinated observations over a wide range of heliocentric distances, together with advances in physics-based and artificial intelligence/machine learning (AI/ML)-based modelling. With a number of missions already in operation and several more planned for the near future, the coming decade is, therefore, expected to transform our understanding of helium physics through coordinated multi-spacecraft observations supported by advanced modelling.

\section*{Acknowledgments}

This work is supported by the Department of Space, Government of India. Y. acknowledge the support by the College of Liberal Arts and Sciences at the University of Iowa. Before reproducing the figures in this review, we contacted the respective authors to obtain permission for their reuse. We also followed the copyright and figure-reproduction guidelines provided by the respective publishers and journals. In particular, for figures published by the American Astronomical Society (AAS), we followed the guidelines available at \url{https://journals.aas.org/article-charges-and-copyright/\#AAS\_material}. For figures published in the \textit{Monthly Notices of the Royal Astronomical Society} (MNRAS), we followed the relevant permissions and copyright guidelines available at \url{https://academic.oup.com/mnras/pages/rights\_and\_new\_business\_development}. For figures published by Springer Nature, we followed the guidelines for the use of open-access figures and tables, which state that original figures from open-access articles may be reproduced free of charge without formal written permission, provided that the original publisher is identified and appropriate authorship and citation details are provided. The relevant guidelines are available at \url{https://support.springernature.com/en/support/solutions/articles/6000217050-use-of-an-open-access-figure-or-table}. 

\bibliography{rbibliography}

@article{Antiochos2011,
  author  = {Antiochos, S. K. and Miki{\'c}, Z. and Titov, V. S. and Lionello, R. and Linker, J. A.},
  title   = {A Model for the Sources of the Slow Solar Wind},
  journal = {ApJ},
  year    = {2011},
  volume  = {731},
  number  = {2},
  pages   = {112},
  doi     = {10.1088/0004-637X/731/2/112},
  eprint  = {1102.3704},
  archivePrefix = {arXiv},
  primaryClass  = {astro-ph.SR}
}

@article{Fisk2003,
  author  = {Fisk, L. A.},
  title   = {Acceleration of the Solar Wind as a Result of the Reconnection of Open Magnetic Flux with Coronal Loops},
  journal = {JGR: Space Physics},
  year    = {2003},
  volume  = {108},
  number  = {A4},
  pages   = {1157},
  doi     = {10.1029/2002JA009284}
}

@article{Kaiser2008,
  author  = {Kaiser, M. L. and Kucera, T. A. and Davila, J. M. and St. Cyr, O. C. and Guhathakurta, M. and Christian, E.},
  title   = {The STEREO Mission: An Introduction},
  journal = {Space Sci. Rev.},
  year    = {2008},
  volume  = {136},
  number  = {1--4},
  pages   = {5--16},
  doi     = {10.1007/s11214-007-9277-0}
}

@article{Bochsler2007,
  author  = {Bochsler, Peter},
  title   = {Minor ions in the solar wind},
  journal = {A\&ARv},
  year    = {2007},
  volume  = {14},
  number  = {1},
  pages   = {1--40},
  doi     = {10.1007/s00159-006-0002-x},
  url     = {https://doi.org/10.1007/s00159-006-0002-x}
}

@article{Kohlhase1977,
  author  = {Kohlhase, C. E. and Penzo, P. A.},
  title   = {Voyager mission description},
  journal = {Space Sci. Rev.},
  year    = {1977},
  volume  = {21},
  number  = {2},
  pages   = {77--101},
  doi     = {10.1007/BF00200846}
}

@article{Wenzel1989,
  author  = {Wenzel, K.-P. and Marsden, R. G. and Page, D. E. and Smith, E. J.},
  title   = {Ulysses: The First High-Latitude Heliospheric Mission},
  journal = {ASR},
  year    = {1989},
  volume  = {9},
  number  = {4},
  pages   = {25--29},
  doi     = {10.1016/0273-1177(89)90089-6},
  url      = {https://doi.org/10.1016/0273-1177(89)90089-6}
}

@article{Stone1998,
  author  = {Stone, E. C. and Frandsen, A. M. and Mewaldt, R. A. and Christian, E. R. and Margolies, D. and Ormes, J. F. and Snow, F.},
  title   = {The Advanced Composition Explorer},
  journal = {Space Sci. Rev.},
  year    = {1998},
  volume  = {86},
  number  = {1--4},
  pages   = {1--22},
  doi     = {10.1023/A:1005082526237},
  url     = {https://doi.org/10.1023/A:1005082526237}
}

@article{Ogilvie1997,
title = {The WIND spacecraft and its early scientific results},
journal = {ASR},
volume = {20},
number = {4},
pages = {559-568},
year = {1997},
issn = {0273-1177},
doi = {https://doi.org/10.1016/S0273-1177(97)00439-0},
url = {https://www.sciencedirect.com/science/article/pii/S0273117797004390},
author = {K.W. Ogilvie and M.D. Desch},

}

@article{Ogilvie1977,
  author  = {Ogilvie, K. W. and von Rosenvinge, T. and Durney, A. C.},
  title   = {International Sun-Earth Explorer: A Three-Spacecraft Program},
  journal = {Science},
  year    = {1977},
  volume  = {198},
  number  = {4313},
  pages   = {131--138},
  doi     = {10.1126/science.198.4313.131},
  url     = {https://www.science.org/doi/10.1126/science.198.4313.131}
}

@article{McComas2025,
  author  = {McComas, D. J. et al.},
  title   = {Interstellar Mapping and Acceleration Probe: The NASA IMAP Mission},
  journal = {Space Sci. Rev.},
  year    = {2025},
  volume  = {221},
  pages   = {100},
  doi     = {10.1007/s11214-025-01224-z}
}

@article{GOYAL2018,
title = {Aditya Solarwind Particle EXperiment (ASPEX) onboard the Aditya-L1 mission},
journal = {P\&SS},
volume = {163},
pages = {42-55},
year = {2018},
issn = {0032-0633},
doi = {https://doi.org/10.1016/j.pss.2018.04.008},
url = {https://www.sciencedirect.com/science/article/pii/S0032063317304786},
author = {S.K. Goyal and P. Kumar and P. Janardhan and S.V. Vadawale and A. Sarkar and M. Shanmugam and K.P. Subramanian and B. Bapat and D. Chakrabarty and P.R. Adhyaru and A.R. Patel and S.B. Banerjee and Manan S. Shah and Neeraj K. Tiwari and H.L. Adalja and T. Ladiya and M.B. Dadhania and A. Sarda and A.K. Hait and M. Chauhan and R.R. Bhavsar},

}

@article{Janardhan2017,
  title={Probing the heliosphere using in situ payloads on-board Aditya-L1},
  author={Janardhan, P and Vadawale, Santosh and Bapat, Bhas and Subramanian, KP and Chakrabarty, D and Kumar, Prashant and Sarkar, Aveek and Srivastava, Nandita and Thampi, R Satheesh and Yadav, Vipin K and others},
  journal={Curr. Sci.},
  pages={620--624},
  year={2017},
  publisher={JSTOR}
}

@article{Seetha2017,
  title={Aditya-L1 mission},
  author={Seetha, S and Megala, S},
  journal={Curr. Sci.},
  pages={610--612},
  year={2017},
  publisher={JSTOR}
}

@article{Tripathi2022,
  title={The Aditya-L1 mission of ISRO},
  author={Tripathi, Durgesh and Chakrabarty, Dibyendu and Nandi, A and Prasad, B Raghvendra and Ramaprakash, AN and Shaji, Nigar and Sankarasubramanian, K and Thampi, R Satheesh and Yadav, VK},
  journal={Proceedings of the International Astronomical Union},
  volume={18},
  number={S372},
  pages={17--27},
  year={2022},
  publisher={Cambridge University Press}
}

@article{Parate2025,
  title={Aditya-L1-An Observatory Class Mission: Spacecraft, Mission, and Operations},
  author={Parate, Nashiket Premlal and Shaji, Nigar and Srikanth, Motamarri and Sankarasubramanian, K and Patnaik, Narashimha Murthy and Narendra, S and Adoni, Abhijit Avinash and Negi, Kuldeep and Pattanaik, Pragyan and GV P, Bharat Kumar and others},
  journal={Sol. Phys.},
  volume={300},
  number={9},
  pages={128},
  year={2025},
  publisher={Springer}
}

@article{kumar2026,
  title={One year of ASPEX-SWIS operation: characteristic features, observations and science potential: A. Kumar et al.},
  author={Kumar, Abhishek and Parashar, Shivam and Kumar, Prashant and Chakrabarty, Dibyendu and Bapat, Bhas and Sarkar, Aveek and Shah, Manan S and Adalja, Hiteshkumar L and Patel, Arpit R and Adhyaru, Pranav R and others},
  journal={JAA},
  volume={47},
  number={2},
  pages={46},
  year={2026},
  publisher={Springer}
}

@article{Sebastian2025,
  title={Comparison of Solar Wind flux and bulk parameters obtained from Aditya L1-ASPEX with Wind-3DP PESA-L and ACE-EPAM-LEMS120},
   author={Sebastian, Jacob and Kumar, Abhishek and Chakrabarty, Dibyendu and Kumar, Prashant and Goyal, Shiv Kumar and Vadawale, Santosh and Shanmugam, M. and Hasan, M. and Sarkar, Aveek and Dalal, Bijoy and Gupta, Aakash and Parashar, Shivam and Bapat, Bhas and Shah, Manan S. and Adhyaru, Pranav R. and Patel, Arpit R. and Adalja, Hitesh Kumar and Tiwari, Neeraj Kumar and Sarda, Aaditya and Sharma, Piyush and Ladiya, Tinkal and Kumar, Sushil and Singh, Nishant and Painkra, Deepak Kumar and Verma, Abhishek J. and Banerjee, Swaroop and Subramanian, K. P. and Dadhania, M. B. and Janardhan, P. and Bhardwaj, Anil},
  journal      = {GSICS Quarterly},
  volume       = {18},
  number       = {4},
  year         = {2025},
  publisher    = {Global Space-Based Inter-Calibration System Coordination Center and Center for Satellite Applications and Research (U.S.)},
  doi          = {10.25923/gmzc-9a28}
}

@article{Sebastian2026,
  title={One Year of ASPEX-STEPS Operation: Characteristic Features, Observations and Science Potential},
  author={Sebastian, Jacob and Dalal, Bijoy and Gupta, Aakash and Goyal, Shiv Kumar and Chakrabarty, Dibyendu and Vadawale, Santosh V and Shanmugam, M and Tiwari, Neeraj Kumar and Patel, Arpit R and Sarkar, Aveek and others},
  journal={JAA},
  volume={47},
  number={1},
  pages={21},
  year={2026},
  doi = {10.1007/s12036-026-10134-7},
  publisher={Springer}
}

@article{Laming2017,
doi = {10.3847/1538-4357/aa7cf1},
url = {https://doi.org/10.3847/1538-4357/aa7cf1},
year = {2017},
month = {aug},
publisher = {The American Astronomical Society},
volume = {844},
number = {2},
pages = {153},
author = {Laming, J. Martin},
title = {The First Ionization Potential Effect from the Ponderomotive Force: On the Polarization and Coronal Origin of Alfvén Waves},
journal = {ApJ},

}

@article{McComas2000,
  author  = {McComas, D. J. and Barraclough, B. L. and Funsten, H. O. and Gosling, J. T. and Santiago-Mu{\~n}oz, E. and Skoug, R. M. and Goldstein, B. E. and Neugebauer, M. and Riley, P. and Balogh, A.},
  title   = {Solar Wind Observations over Ulysses' First Full Polar Orbit},
  journal = {JGR: Space Physics},
  year    = {2000},
  volume  = {105},
  number  = {A5},
  pages   = {10419--10433},
  doi     = {10.1029/1999JA000383},
  url     = {https://doi.org/10.1029/1999JA000383}
}

@article{Bavassano2000,
  author  = {Bavassano, B. and Pietropaolo, E. and Bruno, R.},
  title   = {On the Evolution of Outward and Inward Alfv{\'e}nic Fluctuations in the Polar Wind},
  journal = {JGR: Space Physics},
  year    = {2000},
  volume  = {105},
  number  = {A7},
  pages   = {15959--15964},
  doi     = {10.1029/1999JA000276},
  url     = {https://doi.org/10.1029/1999JA000276}
}

@article{Laming2009,
doi = {10.1088/0004-637X/695/2/954},
url = {https://doi.org/10.1088/0004-637X/695/2/954},
year = {2009},
month = {apr},
publisher = {The American Astronomical Society},
volume = {695},
number = {2},
pages = {954},
author = {Laming, J. Martin},
title = {NON-WKB MODELS OF THE FIRST IONIZATION POTENTIAL EFFECT: IMPLICATIONS FOR SOLAR CORONAL HEATING AND THE CORONAL HELIUM AND NEON ABUNDANCES},
journal = {ApJ},

}

@article{Abbo2016,
  author  = {Abbo, L. and Ofman, L. and Antiochos, S. K. and Hansteen, V. H. and Harra, L. and Ko, Y.-K. and Lapenta, G. and Li, B. and Riley, P. and Strachan, L. and von Steiger, R. and Wang, Y.-M.},
  title   = {Slow Solar Wind: Observations and Modeling},
  journal = {Space Sci. Rev.},
  year    = {2016},
  volume  = {201},
  number  = {1--4},
  pages   = {55--108},
  doi     = {10.1007/s11214-016-0264-1},
  url     = {https://doi.org/10.1007/s11214-016-0264-1}
}

@article{Ofman2024,
author = {Ofman, Leon and Yogesh and Giordano, Silvano},
title = {Understanding the Variability of Helium Abundance in the Solar Corona Using Three-fluid Modeling and Ultraviolet Observations},
journal = {ApJL},
volume = {970},
number = {1},
pages = {L16},
doi = {https://doi.org/10.3847/2041-8213/ad5e7e},
url = {https://doi.org/10.3847/2041-8213/ad5e7e},
year = {2024}
}

@article{Zurbuchen2016,
author = {Zurbuchen, Thomas H. and Weberg, Micah and von Steiger, Rudolf and Mewaldt, Richard A. and Lepri, Susan T. and Antiochos, Spiro K.},
title = {Composition of Coronal Mass Ejections},
journal = {ApJ},
volume = {826},
number = {1},
pages = {10},
doi = {https://doi.org/10.3847/0004-637X/826/1/10},
url = {https://doi.org/10.3847/0004-637X/826/1/10},
year = {2016}
}

@article{Fenimore1980,
author = {Fenimore, Edward E.},
title = {Solar Wind Flows Associated with Hot Heavy Ions},
journal = {ApJ},
volume = {235},
pages = {245--257},
doi = {https://doi.org/10.1086/157628},
url = {https://doi.org/10.1086/157628},
year = {1980}
}

@article{Fu2020,
author = {Fu, Hui and Harrison, Richard A. and Davies, Jackie A. and Xia, Lidong and Zhu, Xin and Li, Bo and Huang, Zhenghua and Barnes, David},
title = {The High Helium Abundance and Charge States of the Interplanetary CME and Its Material Source on the Sun},
journal = {ApJL},
volume = {900},
number = {2},
pages = {L18},
doi = {https://doi.org/10.3847/2041-8213/abb083},
url = {https://doi.org/10.3847/2041-8213/abb083},
year = {2020}
}

@article{Song2022,
author = {Song, Hongqiang and Cheng, Xin and Li, Lei and Zhang, Jie and Chen, Yao},
title = {Comparison of Helium Abundance between ICMEs and Solar Wind near 1 AU},
journal = {ApJ},
volume = {925},
number = {2},
pages = {137},
doi = {https://doi.org/10.3847/1538-4357/ac3bbf},
url = {https://doi.org/10.3847/1538-4357/ac3bbf},
year = {2022}
}

@article{Yogesh2026a,
title = {Statistical insights on the decorrelation lengths of solar wind parameters at L1 point under varying conditions},
journal = {ASR},
volume = {78},
number = {8},
pages = {8530-8541},
year = {2026},
issn = {0273-1177},
doi = {https://doi.org/10.1016/j.asr.2026.08.007},
url = {https://www.sciencedirect.com/science/article/pii/S0273117726011270},
author = { Yogesh and Aparupa Apsara Baruah and Dibyendu Chakrabarty and Kalyan Bhuyan and Aakash Gupta and Gregory G. Howes},
}

@article{Yogesh2022,
author = {Yogesh and Chakrabarty, Dibyendu and Srivastava, Nandita},
title = {A Holistic Approach to Understand Helium Enrichment in Interplanetary Coronal Mass Ejections: New Insights},
journal = {MNRASL},
volume = {513},
number = {1},
pages = {L106--L111},
doi = {https://doi.org/10.1093/mnrasl/slac044},
url = {https://doi.org/10.1093/mnrasl/slac044},
year = {2022},
}

@article{Yogesh2024,
author = {Yogesh and Gopalswamy, Nat and Chakrabarty, Dibyendu and Mostafavi, Parsa and Yashiro, Seiji and Srivastava, Nandita and Ofman, Leon},
title = {Origins of Very Low Helium Abundance Streams Detected in the Solar Wind Plasma},
journal = {ApJ},
volume = {977},
number = {1},
pages = {89},
doi = {https://doi.org/10.3847/1538-4357/ad84d6},
url = {https://doi.org/10.3847/1538-4357/ad84d6},
year = {2024}
}

@article{Yogesh2021,
author = {Yogesh and Chakrabarty, Dibyendu and Srivastava, Nandita},
title = {Evidence for Distinctive Changes in the Solar Wind Helium Abundance in Solar Cycle 24},
journal = {MNRASL},
volume = {503},
number = {1},
pages = {L17--L22},
doi = {https://doi.org/10.1093/mnrasl/slab016},
url = {https://doi.org/10.1093/mnrasl/slab016},
year = {2021}
}

@article{Acuna1995,
  title={The global geospace science program and its investigations},
  author={Acu{\~n}a, MH and Ogilvie, KW and Baker, DN and Curtis, SA and Fairfield, DH and Mish, WH},
  journal={Space Sci. Rev.},
  volume={71},
  number={1},
  pages={5--21},
  year={1995},
  doi = {10.1007/BF00751323},
  publisher={Springer}
}

@article{Kasper2008,
       author = {{Kasper}, J.~C. and {Lazarus}, A.~J. and {Gary}, S.~P.},
        title = "{Hot Solar-Wind Helium: Direct Evidence for Local Heating by Alfv{\'e}n-Cyclotron Dissipation}",
      journal = {Phys. Rev. Lett.},
         year = 2008,
        month = dec,
       volume = {101},
       number = {26},
          eid = {261103},
        pages = {261103},
          doi = {10.1103/PhysRevLett.101.261103},
       adsurl = {https://ui.adsabs.harvard.edu/abs/2008PhRvL.101z1103K}
}

@article{Kasper2013,
       author = {{Kasper}, Justin C. and {Maruca}, Bennett A. and {Stevens}, Michael L. and {Zaslavsky}, Arnaud},
        title = "{Sensitive Test for Ion-Cyclotron Resonant Heating in the Solar Wind}",
      journal = {Phys. Rev. Lett.},
         year = 2013,
        month = mar,
       volume = {110},
       number = {9},
          eid = {091102},
        pages = {091102},
          doi = {10.1103/PhysRevLett.110.091102},
       adsurl = {https://ui.adsabs.harvard.edu/abs/2013PhRvL.110i1102K}
}

@article{Gosling2001,
  author  = {Gosling, J. T. and McComas, D. J. and Skoug, R. M. and Forsyth, R. J.},
  title   = {Stream Interaction Regions at High Heliographic Latitudes During Ulysses' Second Polar Orbit},
  journal = {Space Sci. Rev.},
  year    = {2001},
  volume  = {97},
  number  = {1--4},
  pages   = {189--192},
  doi     = {10.1023/A:1011871421324},
  url     = {https://doi.org/10.1023/A:1011871421324}
}

@article{Jian2006,
  author  = {Jian, L. and Russell, C. T. and Luhmann, J. G. and Skoug, R. M.},
  title   = {Properties of Stream Interactions at One AU During 1995--2004},
  journal = {Sol. Phys.},
  year    = {2006},
  volume  = {239},
  number  = {1--2},
  pages   = {337--392},
  doi     = {10.1007/s11207-006-0132-3},
  url     = {https://doi.org/10.1007/s11207-006-0132-3}
}

@inproceedings{Durovcova2020,
author = {Ďurovcová, Tereza},
title = {Comparison of Properties of the Solar Wind Helium Component Close to the Sun and at 1 AU},
booktitle = {Proceedings/Conference Contribution},
year = {2020}
}

@article{Wedlund2016,
  author  = {Simon Wedlund, C. and Kallio, E. and Alho, M. and Nilsson, H. and Stenberg Wieser, G. and Gunell, H. and Behar, E. and Pusa, J. and Gronoff, G.},
  title   = {The Atmosphere of Comet 67P/Churyumov-Gerasimenko Diagnosed by Charge-Exchanged Solar Wind Alpha Particles},
  journal = {A\&A},
  year    = {2016},
  volume  = {587},
  pages   = {A154},
  doi     = {10.1051/0004-6361/201527532},
  url     = {https://doi.org/10.1051/0004-6361/201527532}
}

@article{Shelley1987,
  author  = {Shelley, E. G. and Fuselier, S. A. and Balsiger, H. and Drake, J. F. and Geiss, J. and Goldstein, B. E. and Goldstein, R. and Ip, W. H. and Lazarus, A. J. and Neugebauer, M.},
  title   = {Charge Exchange of Solar Wind Ions in the Coma of Comet P/Halley},
  journal = {A\&A},
  year    = {1987},
  month   = nov,
  volume  = {187},
  pages   = {304},
  adsurl  = {https://ui.adsabs.harvard.edu/abs/1987A&A...187..304S}
}

@article{Schwenn1980,
  author  = {Schwenn, R. and Rosenbauer, H. and Muehlhaeuser, K.-H.},
  title   = {Singly-ionized helium in the driver gas of an interplanetary shock wave},
  journal = {GRL},
  year    = {1980},
  month   = mar,
  volume  = {7},
  number  = {3},
  pages   = {201--204},
  doi     = {10.1029/GL007i003p00201},
  adsurl  = {https://ui.adsabs.harvard.edu/abs/1980GeoRL...7..201S}
}

@article{Moebius1985,
  author  = {M{\"o}bius, E. and Hovestadt, D. and Klecker, B. and Scholer, M. and Gloeckler, G. and Ipavich, F. M.},
  title   = {Direct observation of He$^{+}$ pick-up ions of interstellar origin in the solar wind},
  journal = {Nature},
  year    = {1985},
  month   = dec,
  volume  = {318},
  number  = {6045},
  pages   = {426--429},
  doi     = {10.1038/318426a0},
  adsurl  = {https://ui.adsabs.harvard.edu/abs/1985Natur.318..426M}
}

@article{Fuselier1991,
  author  = {Fuselier, S. A. and Shelley, E. G. and Goldstein, B. E. and Goldstein, R. and Neugebauer, M. and Ip, W.-H. and Balsiger, H. and Reme, H.},
  title   = {Observations of Solar Wind Ion Charge Exchange in the Comet Halley Coma},
  journal = {ApJ},
  year    = {1991},
  month   = oct,
  volume  = {379},
  pages   = {734},
  doi     = {10.1086/170549},
  adsurl  = {https://ui.adsabs.harvard.edu/abs/1991ApJ...379..734F}
}

@article{Gosling1980,
  author  = {Gosling, J. T. and Asbridge, J. R. and Bame, S. J. and Feldman, W. C. and Zwickl, R. D.},
  title   = {Observations of large fluxes of He$^{+}$ in the solar wind following an interplanetary shock},
  journal = {JGR},
  year    = {1980},
  month   = jul,
  volume  = {85},
  number  = {A7},
  pages   = {3431--3434},
  doi     = {10.1029/JA085iA07p03431},
  adsurl  = {https://ui.adsabs.harvard.edu/abs/1980JGR....85.3431G}
}

@article{Burch2015,
  author  = {Burch, J. L. and Cravens, T. E. and Llera, K. and Goldstein, R. and Mokashi, P. and Tzou, C.-Y. and Broiles, T.},
  title   = {Charge exchange in cometary coma: Discovery of H$^{-}$ ions in the solar wind close to comet 67P/Churyumov-Gerasimenko},
  journal = {GRL},
  year    = {2015},
  month   = jul,
  volume  = {42},
  number  = {13},
  pages   = {5125--5131},
  doi     = {10.1002/2015GL064504},
  adsurl  = {https://ui.adsabs.harvard.edu/abs/2015GeoRL..42.5125B}
}

@article{Gloeckler2004,
  author  = {Gloeckler, G. and M{\"o}bius, E. and Geiss, J. and Bzowski, M. and Chalov, S. and Fahr, H. and McMullin, D. R. and Noda, H. and Oka, M. and Ruci{\'n}ski, D. and Skoug, R. and Terasawa, T. and von Steiger, R. and Yamazaki, A. and Zurbuchen, T.},
  title   = {Observations of the helium focusing cone with pickup ions},
  journal = {A\&A},
  year    = {2004},
  month   = nov,
  volume  = {426},
  pages   = {845--854},
  doi     = {10.1051/0004-6361:20035768},
  adsurl  = {https://ui.adsabs.harvard.edu/abs/2004A&A...426..845G}
}

@article{Chotoo2000,
  author  = {Chotoo, K. and Schwadron, N. A. and Mason, G. M. and Zurbuchen, T. H. and Gloeckler, G. and Posner, A. and Fisk, L. A. and Galvin, A. B. and Hamilton, D. C. and Collier, M. R.},
  title   = {The suprathermal seed population for corotating interaction region ions at 1 AU deduced from composition and spectra of H$^{+}$, He$^{++}$, and He$^{+}$ observed on Wind},
  journal = {JGR: Space Physics},
  year    = {2000},
  volume  = {105},
  number  = {A10},
  pages   = {23107--23122},
  doi     = {10.1029/1998JA000015},
  url     = {https://agupubs.onlinelibrary.wiley.com/doi/abs/10.1029/1998JA000015},
  adsurl  = {https://ui.adsabs.harvard.edu/abs/2000JGR...10523107C}
}

@article{Starkey2024,
doi = {10.3847/1538-4357/ad1cea},
url = {https://doi.org/10.3847/1538-4357/ad1cea},
year = {2024},
month = {feb},
publisher = {The American Astronomical Society},
volume = {962},
number = {2},
pages = {160},
author = {Starkey, M. J. and Dayeh, M. A. and Desai, M. I. and Bučík, R. and Hart, S. T. and Elliott, H. A.},
title = {Multispacecraft Energetic Particle Enhancements Associated with a Single Corotating Interaction Region},
journal = {ApJ},

}

@article{Hellinger2009,
  author  = {Hellinger, P. and Kuznetsov, E. A. and Passot, T. and Sulem, P. L. and Tr{\'a}vn{\'\i}{\v{c}}ek, P. M.},
  title   = {Mirror instability: From quasi-linear diffusion to coherent structures},
  journal = {GRL},
  year    = {2009},
  month   = mar,
  volume  = {36},
  number  = {6},
  pages   = {L06103},
  doi     = {10.1029/2008GL036805},
  adsurl  = {https://ui.adsabs.harvard.edu/abs/2009GeoRL..36.6103H}
}

@article{Hellinger2006,
  author  = {Hellinger, Petr and Tr{\'a}vn{\'\i}{\v{c}}ek, Pavel and Kasper, Justin C. and Lazarus, Alan J.},
  title   = {Solar wind proton temperature anisotropy: Linear theory and WIND/SWE observations},
  journal = {GRL},
  year    = {2006},
  month   = may,
  volume  = {33},
  number  = {9},
  pages   = {L09101},
  doi     = {10.1029/2006GL025925},
  adsurl  = {https://ui.adsabs.harvard.edu/abs/2006GeoRL..33.9101H}
}

@article{Maruca2012,
  author  = {Maruca, Bennett A. and Kasper, Justin C. and Gary, S. Peter},
  title   = {Instability-driven Limits on Helium Temperature Anisotropy in the Solar Wind: Observations and Linear Vlasov Analysis},
  journal = {ApJ},
  year    = {2012},
  month   = apr,
  volume  = {748},
  number  = {2},
  pages   = {137},
  doi     = {10.1088/0004-637X/748/2/137},
  adsurl  = {https://ui.adsabs.harvard.edu/abs/2012ApJ...748..137M}
}

@book{Gary1993,
  title     = {Theory of Space Plasma Microinstabilities},
  author    = {Gary, S. Peter},
  number    = {7},
  year      = {1993},
  publisher = {Cambridge University Press}
}

@article{Kucharek2003,
  author  = {Kucharek, H. and M{\"o}bius, E. and Li, W. and Farrugia, C. J. and Popecki, M. A. and Galvin, A. B. and Klecker, B. and Hilchenbach, M. and Bochsler, P. A.},
  title   = {On the source and acceleration of energetic He$^{+}$: A long-term observation with ACE/SEPICA},
  journal = {JGR: Space Physics},
  year    = {2003},
  volume  = {108},
  number  = {A10},
  doi     = {10.1029/2003JA009938},
  url     ={https://agupubs.onlinelibrary.wiley.com/doi/abs/10.1029/2003JA009938},
}

@article{Verscharen2013,
doi = {10.1088/0004-637X/773/2/163},
url = {https://doi.org/10.1088/0004-637X/773/2/163},
year = {2013},
month = {aug},
publisher = {The American Astronomical Society},
volume = {773},
number = {2},
pages = {163},
author = {Verscharen, Daniel and Bourouaine, Sofiane and Chandran, Benjamin D. G.},
title = {INSTABILITIES DRIVEN BY THE DRIFT AND TEMPERATURE ANISOTROPY OF ALPHA PARTICLES IN THE SOLAR WIND},
journal = {ApJ},

}

@article{Matteini2012,
  author  = {Matteini, Lorenzo and Hellinger, Petr and Landi, Simone and Tr{\'a}vn{\'\i}{\v{c}}ek, Pavel M. and Velli, Marco},
  title   = {Ion Kinetics in the Solar Wind: Coupling Global Expansion to Local Microphysics},
  journal = {Space Sci. Rev.},
  year    = {2012},
  month   = nov,
  volume  = {172},
  number  = {1--4},
  pages   = {373--396},
  doi     = {10.1007/s11214-011-9774-z},
  adsurl  = {https://ui.adsabs.harvard.edu/abs/2012SSRv..172..373M}
}

@article{Matteini2015,
doi = {10.1088/0004-637X/812/1/13},
url = {https://doi.org/10.1088/0004-637X/812/1/13},
year = {2015},
month = {oct},
publisher = {The American Astronomical Society},
volume = {812},
number = {1},
pages = {13},
author = {Matteini, L. and Hellinger, P. and Schwartz, S. J. and Landi, S.},
title = {FIRE HOSE INSTABILITY DRIVEN BY ALPHA PARTICLE TEMPERATURE ANISOTROPY},
journal = {ApJ},

}

@article{Rucinski1996,
  author  = {Ruci{\'n}ski, D. and Cummings, A. C. and Gloeckler, G. and Lazarus, A. J. and M{\"o}bius, E. and Witte, M.},
  title   = {Ionization processes in the heliosphere --- Rates and methods of their determination},
  journal = {Space Sci. Rev.},
  year    = {1996},
  month   = oct,
  volume  = {78},
  number  = {1--2},
  pages   = {73--84},
  doi     = {10.1007/BF00170794},
  adsurl  = {https://ui.adsabs.harvard.edu/abs/1996SSRv...78...73R}
}

@article{Rucinski2003,
  author  = {Rucinski, D. and Bzowski, M. and Fahr, H. J.},
  title   = {Imprints from the solar cycle on the helium atom and helium pickup ion distributions},
  journal = {Ann. Geophys.},
  year    = {2003},
  month   = jun,
  volume  = {21},
  number  = {6},
  pages   = {1315--1330},
  doi     = {10.5194/angeo-21-1315-2003},
  adsurl  = {https://ui.adsabs.harvard.edu/abs/2003AnGeo..21.1315R}
}

@article{Rucinski1998,
  author  = {Rucinski, Daniel and Bzowski, Maciej and Fahr, Hans-Joerg},
  title   = {Minor helium components co-moving with the solar wind},
  journal = {A\&A},
  year    = {1998},
  month   = jun,
  volume  = {334},
  pages   = {337--354},
  adsurl  = {https://ui.adsabs.harvard.edu/abs/1998A&A...334..337R}
}

@inproceedings{Auchere2007,
author = {Auch\`ere, Frédéric and Ravet-Krill, Marie-France and Moses, J. D. and others},
title = {HECOR: a HElium CORonagraphy aboard the Herschel Sounding Rocket},
booktitle = {Solar Physics and Space Weather Instrumentation II},
series = {Proceedings of SPIE},
volume = {6689},
pages = {66890A},
doi = {https://doi.org/10.1117/12.751447},
url = {https://doi.org/10.1117/12.751447},
year = {2007}
}

@inproceedings{Fineschi2003,
author = {Fineschi, Silvano and Antonucci, Ester and Romoli, Marco and others},
title = {Ultraviolet and Visible-light Coronagraphic Imager (UVCI)},
booktitle = {Innovative Telescopes and Instrumentation for Solar Astrophysics},
series = {Proceedings of SPIE},
volume = {4853},
pages = {162--171},
doi = {https://doi.org/10.1117/12.460431},
url = {https://doi.org/10.1117/12.460431},
year = {2003}
}

@article{Moses2020,
author = {Moses, J. D. and Antonucci, E. and Newmark, J. and Romoli, M. and Spadaro, D. and Andretta, V. and Fineschi, S. and Naletto, G. and Nicolini, G. and Patel, R. and others},
title = {Global Helium Abundance Measurements in the Solar Corona},
journal = {Nat. Astron.},
volume = {4},
pages = {1134--1139},
doi = {https://doi.org/10.1038/s41550-020-1156-6},
url = {https://doi.org/10.1038/s41550-020-1156-6},
year = {2020}
}

@article{Owen2018,
  author  = {Owens, M. J.},
  title   = {Solar Wind and Heavy Ion Properties of Interplanetary Coronal Mass Ejections},
  journal = {Sol. Phys.},
  year    = {2018},
  volume  = {293},
  number  = {8},
  pages   = {122},
  doi     = {10.1007/s11207-018-1343-0},
  url     = {https://doi.org/10.1007/s11207-018-1343-0}
}

@article{Chapman1958,
author = {Chapman, Sydney},
title = {Thermal Diffusion in Ionized Gases},
journal = {Proc. Phys. Soc.},
volume = {72},
number = {3},
pages = {353--363},
doi = {https://doi.org/10.1088/0370-1328/72/3/305},
url = {https://doi.org/10.1088/0370-1328/72/3/305},
year = {1958}
}

@article{Aellig2001,
author = {Aellig, M. R. and Lazarus, Alan J. and Steinberg, Jack T.},
title = {The Solar Wind Helium Abundance: Variation with Wind Speed and the Solar Cycle},
journal = {GRL},
volume = {28},
number = {14},
pages = {2767--2770},
doi = {https://doi.org/10.1029/2000GL012771},
url = {https://doi.org/10.1029/2000GL012771},
year = {2001}
}

@article{Borrini1982,
author = {Borrini, G. and Gosling, J. T. and Bame, S. J. and Feldman, W. C.},
title = {Helium Abundance Enhancements in the Solar Wind},
journal = {JGR},
volume = {87},
number = {A9},
pages = {7370--7378},
doi = {https://doi.org/10.1029/JA087iA09p07370},
url = {https://doi.org/10.1029/JA087iA09p07370},
year = {1982}
}

@article{Mostafavi2022,
author = {Mostafavi, Parsa and Allen, Ryan C. and McManus, Michael D. and Ho, George C. and Raouafi, Nour E. and Larson, Davin E. and Kasper, Justin C. and Bale, Stuart D.},
title = {Alpha--Proton Differential Flow of the Young Solar Wind: Parker Solar Probe Observations},
journal = {ApJL},
volume = {926},
number = {2},
pages = {L38},
doi = {https://doi.org/10.3847/2041-8213/ac51e1},
url = {https://doi.org/10.3847/2041-8213/ac51e1},
year = {2022}
}

@article{Geiss1970,
author = {Geiss, Johannes and Hirt, Paul and Leutwyler, Heinrich},
title = {On Acceleration and Motion of Ions in Corona and Solar Wind},
journal = {Sol. Phys.},
volume = {12},
pages = {458--483},
doi = {https://doi.org/10.1007/BF00148028},
url = {https://doi.org/10.1007/BF00148028},
year = {1970}
}

@article{Gloeckler1998,
author = {Gloeckler, George and Cain, James and Ipavich, Frank M. and others},
title = {Investigation of the Composition of Solar and Interstellar Matter Using Solar Wind and Pickup Ion Measurements with SWICS and SWIMS on the ACE Spacecraft},
journal = {Space Sci. Rev.},
volume = {86},
pages = {497--539},
doi = {https://doi.org/10.1023/A:1005036131689},
url = {https://doi.org/10.1023/A:1005036131689},
year = {1998}
}

@article{Hellinger2003,
  author  = {Hellinger, Petr and Tr{\'a}vn{\'i}{\v c}ek, Pavel and Mangeney, Andr{\'e} and Grappin, Roland},
  title   = {Hybrid simulations of the expanding solar wind: Temperatures and drift velocities},
  journal = {GRL},
  volume  = {30},
  number  = {5},
  pages   = {1211},
  year    = {2003},
  doi     = {10.1029/2002GL016409}
}

@article{Perrone2024,
doi = {10.3847/1538-4357/ad65db},
url = {https://doi.org/10.3847/1538-4357/ad65db},
year = {2024},
month = {sep},
publisher = {The American Astronomical Society},
volume = {973},
number = {2},
pages = {171},
author = {Perrone, Denise and Settino, Adriana and Perri, Silvia and D’Amicis, Raffaella and De Marco, Rossana and Nicolaou, Georgios and Telloni, Daniele and Bruno, Roberto and Owen, Christopher J.},
title = {Solar Orbiter Observations of Proton and Alpha Particle Kinetic Signatures Related to the Presence of Switchbacks in the Inner Heliosphere: A Case Study},
journal = {ApJ},

}

@article{Perrone2014,
author = {Perrone, D. and Bourouaine, S. and Valentini, F. and Marsch, E. and Veltri, P.},
title = {Generation of Temperature Anisotropy for Alpha Particle Velocity Distributions in Solar Wind at 0.3 AU: Vlasov Simulations and Helios Observations},
journal = {JGR: Space Physics},
volume = {119},
number = {4},
pages = {2400--2410},
doi = {https://doi.org/10.1002/2013JA019564},
url = {https://doi.org/10.1002/2013JA019564},
year = {2014}
}

@article{McManus2022,
doi = {10.3847/1538-4357/ac6ba3},
url = {https://doi.org/10.3847/1538-4357/ac6ba3},
year = {2022},
month = {jul},
publisher = {The American Astronomical Society},
volume = {933},
number = {1},
pages = {43},
author = {McManus, Michael D. and Verniero, Jaye and Bale, Stuart D. and Bowen, Trevor A. and Larson, Davin E. and Kasper, Justin C. and Livi, Roberto and Matteini, Lorenzo and Rahmati, Ali and Romeo, Orlando and Whittlesey, Phyllis and Woolley, Thomas},
title = {Density and Velocity Fluctuations of Alpha Particles in Magnetic Switchbacks},
journal = {ApJ},
}

@article{Huang2023,
doi = {10.3847/1538-4357/acd17e},
url = {https://doi.org/10.3847/1538-4357/acd17e},
year = {2023},
month = {jul},
publisher = {The American Astronomical Society},
volume = {952},
number = {1},
pages = {33},
author = {Huang, Jia and Kasper, J. C. and Fisk, L. A. and Larson, Davin E. and McManus, Michael D. and Chen, C. H. K. and Martinović, Mihailo M. and Klein, K. G. and Thomas, Luke and Liu, Mingzhe and Maruca, Bennett A. and Zhao, Lingling and Chen, Yu and Hu, Qiang and Jian, Lan K. and Verniero, J. L. and Velli, Marco and Livi, Roberto and Whittlesey, P. and Rahmati, Ali and Romeo, Orlando and Niembro, Tatiana and Paulson, Kristoff and Stevens, M. and Case, A. W. and Pulupa, Marc and Bale, Stuart D. and Halekas, J. S.},
title = {The Structure and Origin of Switchbacks: Parker Solar Probe Observations},
journal = {ApJ},

}

@article{Maruca2011,
  title = {What Are the Relative Roles of Heating and Cooling in Generating Solar Wind Temperature Anisotropies?},
  author = {Maruca, B. A. and Kasper, J. C. and Bale, S. D.},
  journal = {Phys. Rev. Lett.},
  volume = {107},
  issue = {20},
  pages = {201101},
  numpages = {4},
  year = {2011},
  month = {Nov},
  publisher = {American Physical Society},
  doi = {10.1103/PhysRevLett.107.201101},
  url = {https://link.aps.org/doi/10.1103/PhysRevLett.107.201101}
}

@article{Xiong2026,
doi = {10.3847/1538-4357/ae8028},
url = {https://doi.org/10.3847/1538-4357/ae8028},
year = {2026},
month = {jul},
publisher = {The American Astronomical Society},
volume = {1006},
number = {1},
pages = {100},
author = {Xiong, Q. Y. and Huang, S. Y. and Yuan, Z. G. and Li, G. and He, J. S. and Bian, N. and Verscharen, D. and Parashar, T. N. and Zhang, J. and Wu, H. H. and Jiang, K. and Zhan, H. W.},
title = {Alpha-particle Heating and Anisotropy in Solar Wind Turbulence: Insights from Parker Solar Probe Observations and Particle-in-cell Simulations},
journal = {ApJ},

}

@article{Bale2019,
  title={Highly structured slow solar wind emerging from an equatorial coronal hole},
  author={Bale, SD and Badman, ST and Bonnell, JW and Bowen, TA and Burgess, D and Case, AW and Cattell, CA and Chandran, BDG and Chaston, CC and Chen, CHK and others},
  journal={Nature},
  volume={576},
  number={7786},
  pages={237--242},
  year={2019},
  publisher={Nature Publishing Group UK London}
}

@article{Horbury2020,
doi = {10.3847/1538-4365/ab5b15},
url = {https://doi.org/10.3847/1538-4365/ab5b15},
year = {2020},
month = {feb},
publisher = {The American Astronomical Society},
volume = {246},
number = {2},
pages = {45},
author = {Horbury, Timothy S. and Woolley, Thomas and Laker, Ronan and Matteini, Lorenzo and Eastwood, Jonathan and Bale, Stuart D. and Velli, Marco and Chandran, Benjamin D. G. and Phan, Tai and Raouafi, Nour E. and Goetz, Keith and Harvey, Peter R. and Pulupa, Marc and Klein, K. G. and Dudok de Wit, Thierry and Kasper, Justin C. and Korreck, Kelly E. and Case, A. W. and Stevens, Michael L. and Whittlesey, Phyllis and Larson, Davin and MacDowall, Robert J. and Malaspina, David M. and Livi, Roberto},
title = {Sharp Alfvénic Impulses in the Near-Sun Solar Wind},
journal = {ApJS},
}

@article{Kasper2019,
  author  = {Kasper, J. C. and Bale, S. D. and Belcher, J. W. and Berthomier, M. and Case, A. W. and Chandran, B. D. G. and Curtis, D. W. and Gallagher, D. and Gary, S. P. and Golub, L. and Halekas, J. S. and Ho, G. C. and Horbury, T. S. and Hu, Q. and Huang, J. and Klein, K. G. and Korreck, K. E. and Larson, D. E. and Livi, R. and Maruca, B. and Lavraud, B. and Louarn, P. and Maksimovic, M. and Martinovic, M. and McGinnis, D. and Pogorelov, N. V. and Richardson, J. D. and Skoug, R. M. and Steinberg, J. T. and Stevens, M. L. and Szabo, A. and Velli, M. and Whittlesey, P. L. and Wright, K. H. and Zank, G. P. and MacDowall, R. J. and McComas, D. J. and McNutt, R. L. and Pulupa, M. and Raouafi, N. E. and Schwadron, N. A.},
  title   = {Alfv{\'e}nic velocity spikes and rotational flows in the near-Sun solar wind},
  journal = {Nature},
  volume  = {576},
  number  = {7786},
  pages   = {228--231},
  year    = {2019},
  month   = dec,
  doi     = {10.1038/s41586-019-1813-z},
  url     = {https://doi.org/10.1038/s41586-019-1813-z}
}

@article{Young2016,
  author  = {Young, D. T. and Burch, J. L. and Gomez, R. G. and De Los Santos, A. and Miller, G. P. and Wilson, P. and Paschalidis, N. and Fuselier, S. A. and Pickens, K. and Hertzberg, E. and Pollock, C. J. and Scherrer, J. and Wood, P. B. and Donald, E. T. and Aaron, D. and Furman, J. and George, D. and Gurnee, R. S. and Hourani, R. S. and Jacques, A. and Johnson, T. and Orr, T. and Pan, K. S. and Persyn, S. and Pope, S. and Roberts, J. and Stokes, M. R. and Trattner, K. J. and Webster, J. M.},
  title   = {Hot Plasma Composition Analyzer for the Magnetospheric Multiscale Mission},
  journal = {Space Sci. Rev.},
  volume  = {199},
  number  = {1},
  pages   = {407--470},
  year    = {2016},
  month   = mar,
  doi     = {10.1007/s11214-014-0119-6},
  url     = {https://doi.org/10.1007/s11214-014-0119-6}
}

@article{Starkey2020,
doi = {10.3847/1538-4357/ab960c},
url = {https://doi.org/10.3847/1538-4357/ab960c},
year = {2020},
month = {jun},
publisher = {The American Astronomical Society},
volume = {897},
number = {1},
pages = {6},
author = {Starkey, Michael and Fuselier, Stephen A. and Desai, Mihir I. and Schwartz, Steven J. and Gomez, Roman G. and Mukherjee, Joey and Cohen, Ian J. and Russell, Chris T.},
title = {MMS Observations of Accelerated Interstellar Pickup He+ Ions at an Interplanetary Shock},
journal = {ApJ},
}

@misc{NASA_SWFO_L1,
  author       = {{NASA}},
  title        = {SWFO-L1: Space Weather Follow-On -- Lagrange 1},
  howpublished = {\url{https://science.nasa.gov/mission/swfo-l1/}},
  year         = {2026},
  note         = {NASA Science, accessed August 18, 2026}
}

@article{Kohl1995,
  author  = {Kohl, J. L. and Esser, R. and Gardner, L. D. and Habbal, S. and Daigneau, P. S. and Dennis, E. F. and Nystrom, G. U. and Panasyuk, A. and Raymond, J. C. and Smith, P. L. and Strachan, L. and Van Ballegooijen, A. A. and Noci, G. and Fineschi, S. and Romoli, M. and Ciaravella, A. and Modigliani, A. and Huber, M. C. E. and Antonucci, E. and Benna, C. and Giordano, S. and Tondello, G. and Nicolosi, P. and Naletto, G. and Pernechele, C. and Spadaro, D. and Poletto, G. and Livi, S. and Von Der L{\"u}he, O. and Geiss, J. and Timothy, J. G. and Gloeckler, G. and Allegra, A. and Basile, G. and Brusa, R. and Wood, B. and Siegmund, O. H. W. and Fowler, W. and Fisher, R. and Jhabvala, M.},
  title   = {The Ultraviolet Coronagraph Spectrometer for the Solar and Heliospheric Observatory},
  journal = {Sol. Phys.},
  volume  = {162},
  number  = {1},
  pages   = {313--356},
  year    = {1995},
  month   = dec,
  doi     = {10.1007/BF00733433},
  url     = {https://doi.org/10.1007/BF00733433}
}

@article{Burgi1992,
author = {Bürgi, Alfred},
title = {Proton and alpha particle fluxes in the solar wind: Results of a three-fluid model},
journal = {JGR: Space Physics},
volume = {97},
number = {A3},
pages = {3137-3150},
doi = {https://doi.org/10.1029/91JA02833},
url = {https://agupubs.onlinelibrary.wiley.com/doi/abs/10.1029/91JA02833},
eprint = {https://agupubs.onlinelibrary.wiley.com/doi/pdf/10.1029/91JA02833},
year = {1992},
}

@article{Ran2024,
doi = {10.3847/1538-4357/ad2069},
url = {https://doi.org/10.3847/1538-4357/ad2069},
year = {2024},
month = {mar},
publisher = {The American Astronomical Society},
volume = {963},
number = {2},
pages = {82},
author = {Ran, Hao and Liu, Ying D. and Chen, Chong and Mostafavi, Parisa},
title = {The Alpha-proton Differential Flow in the Alfvénic Young Solar Wind: from Sub-Alfvénic to Super-Alfvénic},
journal = {ApJ},

}

@article{Stansby2019,
	author = {{Stansby, D.} and {Perrone, D.} and {Matteini, L.} and {Horbury, T. S.} and {Salem, C. S.}},
	title = {Alpha particle thermodynamics in the inner heliosphere fast solar wind},
	DOI= "10.1051/0004-6361/201834900",
	url= "https://doi.org/10.1051/0004-6361/201834900",
	journal = {A\&A},
	year = 2019,
	volume = 623,
	pages = "L2",
}

@article{Zirnstein2022,
  author       = {Zirnstein, E. J. and M{\"o}bius, E. and Zhang, M. and Bower, J. and Elliott, H. A. and McComas, D. J. and Pogorelov, N. V. and Swaczyna, P.},
  title        = {In Situ Observations of Interstellar Pickup Ions from 1 au to the Outer Heliosphere},
  journal      = {Space Sci. Rev.},
  year         = {2022},
  volume       = {218},
  number       = {4},
  pages        = {28},
  doi          = {10.1007/s11214-022-00895-2},
  url          = {https://doi.org/10.1007/s11214-022-00895-2},
  issn         = {1572-9672},}

@article{Hahn2020,
  author       = {Hahn, Michael},
  title        = {Tracing the Origins of the Solar Wind with Helium},
  journal      = {Nat. Astron.},
  year         = {2020},
  volume       = {4},
  number       = {12},
  pages        = {1128--1129},
  doi          = {10.1038/s41550-020-1166-4},
  url          = {https://doi.org/10.1038/s41550-020-1166-4},
  issn         = {2397-3366},
}

@article{Bourouaine2013,
doi = {10.1088/2041-8205/777/1/L3},
url = {https://doi.org/10.1088/2041-8205/777/1/L3},
year = {2013},
month = {oct},
publisher = {The American Astronomical Society},
volume = {777},
number = {1},
pages = {L3},
author = {Bourouaine, Sofiane and Verscharen, Daniel and Chandran, Benjamin D. G. and Maruca, Bennett A. and Kasper, Justin C.},
title = {LIMITS ON ALPHA PARTICLE TEMPERATURE ANISOTROPY AND DIFFERENTIAL FLOW FROM KINETIC INSTABILITIES: SOLAR WIND OBSERVATIONS},
journal = {ApJL},

}

@article{Bourouaine2011,
doi = {10.1088/2041-8205/728/1/L3},
url = {https://doi.org/10.1088/2041-8205/728/1/L3},
year = {2011},
month = {jan},
publisher = {The American Astronomical Society},
volume = {728},
number = {1},
pages = {L3},
author = {Bourouaine, Sofiane and Marsch, Eckart and Neubauer, Fritz M.},
title = {ON THE RELATIVE SPEED AND TEMPERATURE RATIO OF SOLAR WIND ALPHA PARTICLES AND PROTONS: COLLISIONS VERSUS WAVE EFFECTS},
journal = {ApJL},

}

@article{Isenberg2009,
  author    = {Isenberg, Philip A. and Vasquez, Bernard J.},
  title     = {Preferential Acceleration and Perpendicular Heating of Minor Ions in a Collisionless Coronal Hole},
  journal   = {ApJ},
  year      = {2009},
  month     = apr,
  volume    = {696},
  number    = {1},
  pages     = {591--599},
  doi       = {10.1088/0004-637X/696/1/591},
  url       = {https://doi.org/10.1088/0004-637X/696/1/591},
  publisher = {The American Astronomical Society}
}

@article{Li2023,
author = {Li, Q. H. and Xiang, L. and Wu, D. J. and Chen, L. and Zhao, G. Q. and Zhao, A. K. and Zhao, Y. and Feng, H. Q.},
title = {Distribution of Alpha Temperature Anisotropy in the Slow and Fast Solar Wind: WIND Observations and Vlasov Theory},
journal = {A\&A},
volume = {676},
pages = {A137},
doi = {https://doi.org/10.1051/0004-6361/202346815},
url = {https://doi.org/10.1051/0004-6361/202346815},
year = {2023}
}

@article{Hellinger2013,
author = {Hellinger, Petr and Tr\'avn\'i\v{c}ek, Pavel M.},
title = {Protons and Alpha Particles in the Expanding Solar Wind: Hybrid Simulations},
journal = {JGR: Space Physics},
volume = {118},
number = {9},
pages = {5421--5430},
doi = {https://doi.org/10.1002/jgra.50540},
url = {https://doi.org/10.1002/jgra.50540},
year = {2013}
}

@article{Wang2025,
author = {Wang, J. H. and Horbury, T. S. and Matteini, L. and Trotta, D.},
title = {Alpha--Proton Relative Drift: Implications for the Origins and Dynamics of the Solar Wind},
journal = {ApJL},
volume = {978},
number = {2},
pages = {L17},
doi = {https://doi.org/10.3847/2041-8213/ad9ddd},
url = {https://doi.org/10.3847/2041-8213/ad9ddd},
year = {2025}
}

@article{Bosqued1977,
author = {Bosqued, J. M. and Duston, C. and Zertzalov, A. A. and Vaisberg, O. L.},
title = {Study of Alpha Component Dynamics in the Solar Wind Using the Prognoz Satellite},
journal = {Sol. Phys.},
volume = {51},
number = {1},
pages = {231--242},
doi = {https://doi.org/10.1007/BF00240460},
url = {https://doi.org/10.1007/BF00240460},
year = {1977}
}

@article{Amaro2024,
author = {Amaro, M. B. and Vaivads, A.},
title = {Alpha-to-Proton Temperature Ratio Distributions Using Parker Solar Probe Measurements},
journal = {ApJL},
volume = {964},
number = {1},
pages = {L2},
doi = {https://doi.org/10.3847/2041-8213/ad2ded},
url = {https://doi.org/10.3847/2041-8213/ad2ded},
year = {2024}
}

@article{Formisano1970,
author = {Formisano, Vincenzo and Palmiotto, Francesco and Moreno, Giuseppe},
title = {$\alpha$-particle Observations in the Solar Wind},
journal = {Sol. Phys.},
volume = {15},
number = {2},
pages = {479--498},
doi = {https://doi.org/10.1007/BF00151853},
url = {https://doi.org/10.1007/BF00151853},
year = {1970}
}

@article{Verscharen2015,
author = {Verscharen, Daniel and Chandran, Benjamin D. G. and Bourouaine, Sofiane and Hollweg, Joseph V.},
title = {Deceleration of Alpha Particles in the Solar Wind by Instabilities and the Rotational Force: Implications for Heating, Azimuthal Flow, and the Parker Spiral Magnetic Field},
journal = {ApJ},
volume = {806},
number = {2},
pages = {157},
doi = {https://doi.org/10.1088/0004-637X/806/2/157},
url = {https://doi.org/10.1088/0004-637X/806/2/157},
year = {2015}
}

@inproceedings{Bollea1972,
  title={HEOS 1 helium observations in the solar wind},
  booktitle={HEOS 1 helium observations in the solar wind},
  author={D. Bollea and Vittorio Formisano and Peter C. Hedgecock and G. Moreno and Florianna Palmiotto},
  year={1972},
  url={https://api.semanticscholar.org/CorpusID:117037207}
}

@article{Neugebauer1966,
author = {Neugebauer, Marcia and Snyder, Conway W.},
title = {Mariner 2 Observations of the Solar Wind: I. Average Properties},
journal = {JGR},
volume = {71},
number = {19},
pages = {4469--4484},
doi = {https://doi.org/10.1029/JZ071i019p04469},
url = {https://doi.org/10.1029/JZ071i019p04469},
year = {1966}
}

@article{Asplund2009,
author = {Asplund, Martin and Grevesse, Nicolas and Sauval, A. Jacques and Scott, Pat},
title = {The Chemical Composition of the Sun},
journal = {Annual Review of A\&A},
volume = {47},
pages = {481--522},
doi = {https://doi.org/10.1146/annurev.astro.46.060407.145222},
url = {https://doi.org/10.1146/annurev.astro.46.060407.145222},
year = {2009}
}

@article{Basu2004,
author = {Basu, Sarbani and Antia, H. M.},
title = {Constraining Solar Abundances Using Helioseismology},
journal = {ApJL},
volume = {606},
number = {1},
pages = {L85--L88},
doi = {https://doi.org/10.1086/421110},
url = {https://doi.org/10.1086/421110},
year = {2004}
}

@inproceedings{Asplund2005,
author = {Asplund, Martin and Grevesse, Nicolas and Sauval, A. Jacques},
title = {The Solar Chemical Composition},
booktitle = {Cosmic Abundances as Records of Stellar Evolution and Nucleosynthesis},
editor = {Barnes, Thomas G., III and Bash, Frank N.},
series = {Astronomical Society of the Pacific Conference Series},
volume = {336},
pages = {25--38},
year = {2005}
}

@misc{APS2014,
author = {{American Physical Society}},
title = {Physics History},
journal = {APS News},
month = sep,
year = {2014},
url = {https://www.aps.org/archives/publications/apsnews/201409/physicshistory.cfm}
}

@article{Laming2001,
author = {Laming, J. Martin and Feldman, Uri},
title = {The Solar Helium Abundance in the Outer Corona Determined from Observations with SUMER/SOHO},
journal = {ApJ},
volume = {546},
number = {1},
pages = {552--563},
doi = {https://doi.org/10.1086/318238},
url = {https://doi.org/10.1086/318238},
year = {2001}
}

@article{Laming2003,
author = {Laming, J. Martin and Feldman, Uri},
title = {The Variability of the Solar Coronal Helium Abundance: Polar Coronal Holes Compared to the Quiet Sun},
journal = {ApJ},
volume = {591},
number = {2},
pages = {1257--1263},
doi = {https://doi.org/10.1086/375395},
url = {https://doi.org/10.1086/375395},
year = {2003}
}

@article{Laming2015,
author = {Laming, J. Martin},
title = {The FIP and Inverse FIP Effects in Solar and Stellar Coronae},
journal = {Living Rev. Sol. Phys.},
volume = {12},
pages = {2},
doi = {https://doi.org/10.1007/lrsp-2015-2},
url = {https://doi.org/10.1007/lrsp-2015-2},
year = {2015}
}

@article{Laming2019,
author = {Laming, J. Martin and Vourlidas, Angelos and Korendyke, Clarence and Chua, David and Cranmer, Steven R. and Ko, Yih-Kim and Kuroda, Nariaki and Provornikova, Elena and Raymond, John C. and Raouafi, Nour E. and Strachan, Leonard and Tun-Beltran, Samuel and Weberg, Micah and Wood, Brian E.},
title = {Element Abundances: A New Diagnostic for the Solar Wind},
journal = {ApJ},
volume = {879},
number = {2},
pages = {124},
doi = {https://doi.org/10.3847/1538-4357/ab23f1},
url = {https://doi.org/10.3847/1538-4357/ab23f1},
year = {2019}
}

@article{Hirshberg1973,
author = {Hirshberg, J.},
title = {Helium in the Solar Wind},
journal = {Rev. Geophys. and Space Physics},
volume = {11},
number = {1},
pages = {115--131},
doi = {https://doi.org/10.1029/RG011i001p00115},
url = {https://doi.org/10.1029/RG011i001p00115},
year = {1973}
}

@article{Grevesse1998,
author = {Grevesse, Nicolas and Sauval, A. Jacques},
title = {Standard Solar Composition},
journal = {Space Sci. Rev.},
volume = {85},
number = {1--2},
pages = {161--174},
doi = {https://doi.org/10.1023/A:1005161325181},
url = {https://doi.org/10.1023/A:1005161325181},
year = {1998}
}

@article{Hansteen1993,
author = {Hansteen, Viggo H. and Holzer, Thomas E. and Leer, Egil},
title = {Diffusion Effects on the Helium Abundance of the Solar Transition Region and Corona},
journal = {ApJ},
volume = {402},
pages = {334--343},
doi = {https://doi.org/10.1086/172137},
url = {https://doi.org/10.1086/172137},
year = {1993}
}

@article{Hansteen1994,
author = {Hansteen, Viggo H. and Leer, Egil and Holzer, Thomas E.},
title = {Coupling of the Coronal Helium Abundance to the Solar Wind},
journal = {ApJ},
volume = {428},
pages = {843--852},
doi = {https://doi.org/10.1086/174293},
url = {https://doi.org/10.1086/174293},
year = {1994}
}

@article{Hansteen1997,
doi = {10.1086/304111},
url = {https://doi.org/10.1086/304111},
year = {1997},
month = {jun},
volume = {482},
number = {1},
pages = {498},
author = {Hansteen, Viggo H. and Leer, Egil and Holzer, Thomas E.},
title = {The Role of Helium in the Outer Solar Atmosphere},
journal = {ApJ}
}

@article{Bochsler2000,
author = {Bochsler, Peter},
title = {Abundances and Charge States of Particles in the Solar Wind},
journal = {Rev. Geophys.},
volume = {38},
number = {2},
pages = {247--266},
doi = {https://doi.org/10.1029/1999RG000063},
url = {https://doi.org/10.1029/1999RG000063},
year = {2000}
}

@article{Reisenfeld2001,
  author = {Reisenfeld, Daniel B. and Gary, S. P. and Gosling, J. T. and Steinberg, J. T. and McComas, D. J. and Goldstein, B. E. and Neugebauer, M.},
  title = {Helium energetics in the high-latitude solar wind: Ulysses observations},
  journal = {JGR: Space Physics},
  volume = {106},
  number = {A4},
  pages = {5693--5704},
  year = {2001},
  doi = {10.1029/2000JA000317}
}

@article{Wang2001,
  author = {Wang, C. and Richardson, J. D.},
  title = {Voyager 2 observations of helium abundance enhancements from 1–60 AU},
  journal = {JGR: Space Physics},
  volume = {106},
  number = {A4},
  pages = {5683--5692},
  year = {2001},
  doi = {10.1029/2000JA000134}
}

@book{Schwenn1990,
  editor    = {Rainer Schwenn and Eckart Marsch},
  title     = {Physics of the Inner Heliosphere I: Large-Scale Phenomena},
  year      = {1990},
  series    = {Physics and Chemistry in Space},
  volume    = {20},
  isbn      = {978-3-642-75363-3},
  doi       = {10.1007/978-3-642-75361-9}
}

@article{Neugebauer1996,
author = {Neugebauer, Marcia and Goldstein, Bruce E. and Smith, Edward J. and Feldman, William C.},
title = {Ulysses Observations of Differential Alpha--Proton Streaming in the Solar Wind},
journal = {JGR: Space Physics},
volume = {101},
number = {A8},
pages = {17047--17056},
doi = {https://doi.org/10.1029/96JA01406},
url = {https://doi.org/10.1029/96JA01406},
year = {1996}
}

@article{Kasper2012,
author = {Kasper, Justin C. and Stevens, Michael L. and Korreck, Kelly E. and Maruca, Bennett A. and Kiefer, K. K. and Schwadron, Nathan A. and Lepri, Susan T.},
title = {Evolution of the Relationships between Helium Abundance, Minor Ion Charge State, and Solar Wind Speed over the Solar Cycle},
journal = {ApJ},
volume = {745},
number = {2},
pages = {162},
doi = {https://doi.org/10.1088/0004-637X/745/2/162},
url = {https://doi.org/10.1088/0004-637X/745/2/162},
year = {2012}
}

@article{Gupta2026,
doi = {10.3847/2041-8213/ae984e},
url = {https://doi.org/10.3847/2041-8213/ae984e},
year = {2026},
month = {aug},
publisher = {The American Astronomical Society},
volume = {1008},
number = {1},
pages = {L1},
author = {Gupta, Aakash and Yogesh, Yogesh and Chakrabarty, Dibyendu and Ofman, Leon and Howes, Gregory G.},
title = {Evidence for Solar Cycle Modulation of the Alpha-to-Proton Temperature Ratio in Solar Wind},
journal = {ApJL},
}

@article{Yermolaev1997,
author = {Yermolaev, Y. I. and Stupin, V. V.},
title = {Helium Abundance and Dynamics in Different Types of Solar Wind Streams: The Prognoz 7 Observations},
journal = {JGR: Space Physics},
volume = {102},
number = {A2},
pages = {2125--2136},
doi = {https://doi.org/10.1029/96JA01635},
url = {https://agupubs.onlinelibrary.wiley.com/doi/abs/10.1029/96JA01635},
eprint = {https://agupubs.onlinelibrary.wiley.com/doi/pdf/10.1029/96JA01635},
year = {1997}
}

@article{Wang2008,
doi = {10.1086/589766},
url = {https://doi.org/10.1086/589766},
year = {2008},
month = {aug},
publisher = {},
volume = {683},
number = {1},
pages = {499},
author = {Wang, Y.-M.},
title = {Relating the Solar Wind Helium Abundance to the Coronal Magnetic Field},
journal = {ApJ},

}

@article{Richardson2008,
author = {Richardson, J. D. and Kasper, J. C.},
title = {Solar Cycle Variations of Solar Wind Dynamics and Structures},
journal = {JASTP},
volume = {70},
number = {2},
pages = {219--225},
year = {2008},
issn = {1364-6826},
doi = {https://doi.org/10.1016/j.jastp.2007.08.039},
url = {https://www.sciencedirect.com/science/article/pii/S1364682607002738}
}

@article{Marsch1982,
author = {Marsch, E. and Rosenbauer, H. and Schwenn, R. and Muehlhaeuser, K.-H. and Neubauer, F. M.},
title = {Solar Wind Helium Ions: Observations of the Helios Solar Probes Between 0.3 and 1 AU},
journal = {JGR: Space Physics},
volume = {87},
number = {A1},
pages = {35--51},
year = {1982},
doi = {https://doi.org/10.1029/JA087iA01p00035},
url = {https://ui.adsabs.harvard.edu/abs/1982JGR....87...35M}
}

@article{Asbridge1976,
author = {Asbridge, J. R. and Bame, S. J. and Feldman, W. C. and Montgomery, M. D.},
title = {Helium and Hydrogen Velocity Differences in the Solar Wind},
journal = {JGR},
volume = {81},
number = {16},
pages = {2719--2727},
year = {1976},
doi = {https://doi.org/10.1029/JA081i016p02719},
url = {https://ui.adsabs.harvard.edu/abs/1976JGR....81.2719A}
}

@article{Robbins1970,
author = {Robbins, D. E. and Hundhausen, A. J. and Bame, S. J.},
title = {Helium in the Solar Wind},
journal = {JGR},
volume = {75},
number = {7},
pages = {1178--1187},
year = {1970},
doi = {https://doi.org/10.1029/JA075i007p01178},
url = {https://ui.adsabs.harvard.edu/abs/1970JGR....75.1178R}
}

@article{Kasper2007,
doi = {10.1086/510842},
url = {https://doi.org/10.1086/510842},
year = {2007},
month = {may},
publisher = {},
volume = {660},
number = {1},
pages = {901},
author = {Kasper, Justin C. and Stevens, Michael L. and Lazarus, Alan J. and Steinberg, John T. and Ogilvie, Keith. W.},
title = {Solar Wind Helium Abundance as a Function of Speed and Heliographic Latitude: Variation through a Solar Cycle},
journal = {ApJ},

}

@article{Marsch2006,
author = {Marsch, Eckart},
title = {Kinetic Physics of the Solar Corona and Solar Wind},
journal = {Living Rev. Sol. Phys.},
volume = {3},
number = {1},
pages = {1},
year = {2006},
issn = {1614-4961},
doi = {https://doi.org/10.12942/lrsp-2006-1},
url = {https://doi.org/10.12942/lrsp-2006-1},
}

@incollection{Marsch1991,
author = {Marsch, Eckart},
title = {Kinetic Physics of the Solar Wind Plasma},
booktitle = {Physics of the Inner Heliosphere II: Particles, Waves and Turbulence},
pages = {45--133},
year = {1991},
publisher = {Springer},
doi = {10.1007/978-3-642-75361-9_2}
}

@article{Kasper2017,
doi = {10.3847/1538-4357/aa84b1},
url = {https://doi.org/10.3847/1538-4357/aa84b1},
year = {2017},
month = {nov},
publisher = {The American Astronomical Society},
volume = {849},
number = {2},
pages = {126},
author = {Kasper, J. C. and Klein, K. G. and Weber, T. and Maksimovic, M. and Zaslavsky, A. and Bale, S. D. and Maruca, B. A. and Stevens, M. L. and Case, A. W.},
title = {A Zone of Preferential Ion Heating Extends Tens of Solar Radii from the Sun},
journal = {ApJ},

}

@article{Kohl1998,
doi = {10.1086/311434},
url = {https://doi.org/10.1086/311434},
year = {1998},
month = {jun},
publisher = {},
volume = {501},
number = {1},
pages = {L127},
author = {Kohl, J. L. and Noci, G. and Antonucci, E. and Tondello, G. and Huber, M. C. E. and Cranmer, S. R. and Strachan, L. and Panasyuk, A. V and Gardner, L. D. and Romoli, M. and Fineschi, S. and Dobrzycka, D. and Raymond, J. C. and Nicolosi, P. and Siegmund, O. H. W. and Spadaro, D. and Benna, C. and Ciaravella, A. and Giordano, S. and Habbal, S. R. and Karovska, M. and Li, X. and Martin, R. and Michels, J. G. and Modigliani, A. and Naletto, G. and O'Neal, R. H. and Pernechele, C. and Poletto, G. and Smith, P. L. and Suleiman, R. M.},
title = {UVCS/SOHO Empirical Determinations of Anisotropic Velocity Distributions in the Solar Corona},
journal = {ApJ},

}

@article{Kohl1997,
title = {Measurements of H I and O VI velocity distributions in the extended solar corona with UVCS/SOHO and UVCS/Spartan 201},
journal = {ASR},
volume = {20},
number = {1},
pages = {3-14},
year = {1997},
issn = {0273-1177},
doi = {https://doi.org/10.1016/S0273-1177(97)00472-9},
url = {https://www.sciencedirect.com/science/article/pii/S0273117797004729},
author = {J.H Kohl and G Noci and E Antonucci and G Tondello and M.C.E Huber and L.D Gardner and P Nicolosi and S Fineschi and J.C Raymond and M Romoli and D Spadaro and O.H.W Siegmund and C Benna and A Ciaravella and S.R Cranmer and S Giordano and M Karovska and R Martin and J Michels and A Modigliani and G Naletto and A Panasyuk and C Pernechele and G Poletto and P.L Smith and L Strachan},

}

@article{Verscharen2019,
author = {Verscharen, Daniel and Klein, Kristopher G. and Maruca, Bennett A.},
title = {The Multi-scale Nature of the Solar Wind},
journal = {Living Rev. Sol. Phys.},
volume = {16},
number = {1},
pages = {5},
year = {2019},
issn = {1614-4961},
doi = {https://doi.org/10.1007/s41116-019-0021-0},
url = {https://doi.org/10.1007/s41116-019-0021-0}
}

@article{Alterman2019,
doi = {10.3847/2041-8213/ab2391},
url = {https://doi.org/10.3847/2041-8213/ab2391},
year = {2019},
month = {jun},
publisher = {The American Astronomical Society},
volume = {879},
number = {1},
pages = {L6},
author = {Alterman, B. L. and Kasper, Justin C.},
title = {Helium Variation across Two Solar Cycles Reveals a Speed-dependent Phase Lag},
journal = {ApJL},

}

@article{Alterman2021,
author = {Alterman, Benjamin L. and Kasper, Justin C. and Leamon, Robert J. and McIntosh, Scott W.},
title = {Solar Wind Helium Abundance Heralds Solar Cycle Onset},
journal = {Sol. Phys.},
volume = {296},
number = {4},
pages = {67},
year = {2021},
issn = {1573-093X},
doi = {https://doi.org/10.1007/s11207-021-01801-9},
url = {https://doi.org/10.1007/s11207-021-01801-9},
}

@article{Alterman2025b,
  author    = {Alterman, B. L. and D'Amicis, Raffaella},
  title     = {On the Regulation of the Solar Wind Helium Abundance by the Hydrogen Compressibility},
  journal   = {ApJL},
  year      = {2025},
  month     = dec,
  volume    = {996},
  number    = {1},
  pages     = {L12},
  publisher = {The American Astronomical Society},
  doi       = {10.3847/2041-8213/ae002f},
  url       = {https://doi.org/10.3847/2041-8213/ae002f}
}

@article{Muller2013,
author = {M{\"u}ller, Daniel and Marsden, Richard G. and St. Cyr, O. C. and Gilbert, Holly R. and Solar Orbiter Team},
title = {Solar Orbiter: Exploring the Sun-Heliosphere Connection},
journal = {Sol. Phys.},
volume = {285},
number = {1--2},
pages = {25--70},
year = {2013},
doi = {https://doi.org/10.1007/s11207-012-0085-7},
url = {https://ui.adsabs.harvard.edu/abs/2013SoPh..285...25M},
eprint = {1207.4579},
archivePrefix = {arXiv},
primaryClass = {astro-ph.SR}
}

@article{Porsche1977,
author = {Porsche, H.},
title = {General Aspects of the Mission Helios 1 and 2: Introduction to a Special Issue on Initial Scientific Results of the Helios Mission},
journal = {J. Geophys.},
volume = {42},
pages = {551--559},
year = {1977}
}

@article{Fox2016,
author = {Fox, Nicola J. and Velli, Marco C. and Bale, Stuart D. and Decker, Robert and Driesman, Amy and Howard, Russell A. and Kasper, Justin C. and Kinnison, John and Kusterer, Michael and Lario, David and Lockwood, Michael K. and McComas, David J. and Raouafi, Nour E. and Szabo, Adam},
title = {The Solar Probe Plus Mission: Humanity's First Visit to Our Star},
journal = {Space Sci. Rev.},
volume = {204},
number = {1--4},
pages = {7--48},
year = {2016},
doi = {https://doi.org/10.1007/s11214-015-0211-6},
url = {https://ui.adsabs.harvard.edu/abs/2016SSRv..204....7F}
}

@article{Feldman2005,
author = {Feldman, U. and Landi, E. and Schwadron, N. A.},
title = {On the Sources of Fast and Slow Solar Wind},
journal = {JGR: Space Physics},
volume = {110},
number = {A7},
pages = {A07109},
year = {2005},
doi = {https://doi.org/10.1029/2004JA010918},
url = {https://agupubs.onlinelibrary.wiley.com/doi/abs/10.1029/2004JA010918}
}

@article{Burgi1986,
author = {B{\"u}rgi, A. and Geiss, J.},
title = {Helium and Minor Ions in the Corona and Solar Wind: Dynamics and Charge States},
journal = {Sol. Phys.},
volume = {103},
number = {2},
pages = {347--383},
year = {1986},
doi = {https://doi.org/10.1007/BF00147835},
url = {https://ui.adsabs.harvard.edu/abs/1986SoPh..103..347B}
}

@article{Nakada1970,
author = {Nakada, M. P.},
title = {A Study of the Composition of the Solar Corona and Solar Wind},
journal = {Sol. Phys.},
volume = {14},
number = {2},
pages = {457--479},
year = {1970},
doi = {https://doi.org/10.1007/BF00221331},
url = {https://ui.adsabs.harvard.edu/abs/1970SoPh...14..457N}
}

@article{Rosseland1924,
author = {Rosseland, S.},
title = {Electrical State of a Star},
journal = {MNRAS},
volume = {84},
pages = {720--728},
year = {1924},
doi = {https://doi.org/10.1093/mnras/84.9.720},
url = {https://ui.adsabs.harvard.edu/abs/1924MNRAS..84..720R}
}

@article{Pannekoek1922,
author = {Pannekoek, A.},
title = {Ionization in Stellar Atmospheres},
journal = {Bulletin of the Astronomical Institutes of the Netherlands},
volume = {1},
pages = {107},
year = {1922},
url = {https://ui.adsabs.harvard.edu/abs/1922BAN.....1..107P}
}

@article{Alterman2018,
doi = {10.3847/1538-4357/aad23f},
url = {https://doi.org/10.3847/1538-4357/aad23f},
year = {2018},
month = {sep},
publisher = {The American Astronomical Society},
volume = {864},
number = {2},
pages = {112},
author = {Alterman, B. L. and Kasper, Justin C. and Stevens, Michael L. and Koval, Andriy},
title = {A Comparison of Alpha Particle and Proton Beam Differential Flows in Collisionally Young Solar Wind},
journal = {ApJ},

}

@article{Alterman2025,
doi = {10.3847/2041-8213/adb48e},
url = {https://doi.org/10.3847/2041-8213/adb48e},
year = {2025},
month = {mar},
publisher = {The American Astronomical Society},
volume = {982},
number = {2},
pages = {L40},
author = {Alterman, B. L. and D’Amicis, Raffaella},
title = {Cross Helicity and the Helium Abundance as an In Situ Metric of Solar Wind Acceleration},
journal = {ApJL},

}

@article{Yogesh2026,
doi = {10.3847/1538-4357/ae4582},
url = {https://doi.org/10.3847/1538-4357/ae4582},
year = {2026},
month = {mar},
publisher = {The American Astronomical Society},
volume = {999},
number = {2},
pages = {225},
author = {Yogesh and Ofman, Leon and Klein, Kristopher G. and Niranjana and Martinović, Mihailo and Howes, Gregory G. and Mostafavi, Parisa and Boardsen, Scott A. and Sadykov, Viacheslav M. and Pal, Sanchita and Jian, Lan K. and Gupta, Aakash and Chakrabarty, D. and Alterman, B. L. and Verniero, Jaye L. and Paulson, K. W. and Huang, Jia and Livi, Roberto and Larson, Davin E. and Möstl, Christian and Davies, Emma E. and Weiler, Eva},
title = {Solar Wind Heating near the Sun: A Radial Evolution Approach},
journal = {ApJ},

}

@article{Mason2007,
  author  = {Mason, G. M.},
  title   = {{^3He}-Rich Solar Energetic Particle Events},
  journal = {Space Sci. Rev.},
  year    = {2007},
  volume  = {130},
  number  = {1},
  pages   = {231--242},
  doi     = {10.1007/s11214-007-9156-8}
}

@ARTICLE{Durovcova2019,
       author = {{{\v{D}}urovcov{\'a}}, Tereza and {N{\v{e}}me{\v{c}}ek}, Zden{\v{e}}k and {{\v{S}}afr{\'a}nkov{\'a}}, Jana},
        title = "{Evolution of the {\ensuremath{\alpha}}-proton Differential Motion across Stream Interaction Regions}",
      journal = {ApJ},
         year = 2019,
        month = mar,
       volume = {873},
       number = {1},
          eid = {24},
        pages = {24},
          doi = {10.3847/1538-4357/ab01c8},
       adsurl = {https://ui.adsabs.harvard.edu/abs/2019ApJ...873...24D}
}

@ARTICLE{Suess2009,
       author = {{Suess}, S.~T. and {Ko}, Y. -K. and {von Steiger}, R. and {Moore}, R.~L.},
        title = "{Quiescent current sheets in the solar wind and origins of slow wind}",
      journal = {JGR: Space Physics},
         year = 2009,
        month = apr,
       volume = {114},
       number = {A4},
          eid = {A04103},
        pages = {A04103},
          doi = {10.1029/2008JA013704},
       adsurl = {https://ui.adsabs.harvard.edu/abs/2009JGRA..114.4103S}
}

@ARTICLE{Yogesh2023,
       author = {{Yogesh} and {Chakrabarty}, D. and {Srivastava}, Nandita},
        title = "{New insights on the behaviour of solar wind protons and alphas in the stream interaction region in solar cycle 23 and 24}",
      journal = {MNRAS},
         year = 2023,
        month = nov,
       volume = {526},
       number = {1},
        pages = {L13-L19},
          doi = {10.1093/mnrasl/slad112},
archivePrefix = {arXiv},
       eprint = {2304.00274},
 primaryClass = {astro-ph.SR},
       adsurl = {https://ui.adsabs.harvard.edu/abs/2023MNRAS.526L..13Y}
}

@ARTICLE{Ofman2025,
       author = {{Ofman}, L. and {Yogesh} and {Boardsen}, S.~A. and {Mostafavi}, P. and {Jian}, L.~K. and {Sadykov}, V.~M. and {Klein}, K. and {Martinovic}, M.},
        title = "{Modeling Hot, Anisotropic Ion Beams in the Solar Wind Motivated by the Parker Solar Probe Observations near Perihelia.}",
      journal = {ApJ},
         year = 2025,
        month = jan,
       volume = {984},
          eid = {174},
        pages = {174},
          doi = {10.48550/arXiv.2504.00659},
archivePrefix = {arXiv},
       eprint = {2504.00659},
 primaryClass = {astro-ph.SR},
       adsurl = {https://ui.adsabs.harvard.edu/abs/2025ApJ...984..174O},
}

@article{Bowen2025,
  title = {Stochastic Heating in the Sub-Alfv\'enic Solar Wind},
  author = {Bowen, Trevor A. and Ervin, Tamar and Mallet, Alfred and Chandran, Benjamin D. G. and Sioulas, Nikos and Isenberg, Philip A. and Bale, Stuart D. and Squire, Jonathan and Klein, Kristopher G. and Pezzi, Oreste},
  journal = {Phys. Rev. Lett.},
  volume = {135},
  issue = {25},
  pages = {255201},
  numpages = {13},
  year = {2025},
  month = {Dec},
  publisher = {American Physical Society},
  doi = {10.1103/rxd8-22m9},
  url = {https://link.aps.org/doi/10.1103/rxd8-22m9}
}

@ARTICLE{Yogesh2025,
       author = {{Yogesh} and {Ofman}, Leon and {Boardsen}, Scott A. and {Klein}, Kristopher and {Martinovi{\'c}}, Mihailo and {Sadykov}, Viacheslav M. and {Verniero}, Jaye L. and {Shankarappa}, Niranjana and {Jian}, Lan K. and {Mostafavi}, Parisa and {Huang}, Jia and {Paulson}, K.~W.},
        title = "{Evidence of Interaction between Ion-scale Waves and Ion Velocity Distributions in the Solar Wind}",
      journal = {ApJ},
         year = 2025,
        month = jun,
       volume = {986},
       number = {2},
          eid = {119},
        pages = {119},
          doi = {10.3847/1538-4357/add467},
archivePrefix = {arXiv},
       eprint = {2505.02999},
 primaryClass = {astro-ph.SR},
       adsurl = {https://ui.adsabs.harvard.edu/abs/2025ApJ...986..119Y}
}

@ARTICLE{Martinovic2025,
       author = {{Martinovi{\'c}}, Mihailo M. and {Klein}, Kristopher G. and {De Marco}, Rossana and {Verscharen}, Daniel and {Bruno}, Roberto and {D'Amicis}, Raffaella},
        title = "{Impact of Two-population {\ensuremath{\alpha}}-particle Distributions on Plasma Stability}",
      journal = {ApJL},
         year = 2025,
        month = jul,
       volume = {988},
       number = {1},
          eid = {L25},
        pages = {L25},
          doi = {10.3847/2041-8213/adeaac},
archivePrefix = {arXiv},
       eprint = {2412.04885},
 primaryClass = {astro-ph.SR},
       adsurl = {https://ui.adsabs.harvard.edu/abs/2025ApJ...988L..25M}
}

@article{Mostafavi_etal_2024_collision,
  title = {Parker Solar Probe observations of collisional effects on thermalizing the young solar wind},
  volume = {682},
  ISSN = {1432-0746},
  url = {http://dx.doi.org/10.1051/0004-6361/202347134},
  DOI = {10.1051/0004-6361/202347134},
  journal = {A\&A},
  publisher = {EDP Sciences},
  author = {Mostafavi,  P. and Allen,  R. C. and Jagarlamudi,  V. K. and Bourouaine,  S. and Badman,  S. T. and Ho,  G. C. and Raouafi,  N. E. and Hill,  M. E. and Verniero,  J. L. and Larson,  D. E. and Kasper,  J. C. and Bale,  S. D.},
  year = {2024},
  month = feb,
  pages = {A152}
}

@article{Mostafavi2025,
  title = {Preferential Energization of Solar Wind Ions Below the Alfvénic Surface},
  volume = {991},
  ISSN = {2041-8213},
  url = {http://dx.doi.org/10.3847/2041-8213/ae0732},
  DOI = {10.3847/2041-8213/ae0732},
  number = {2},
  journal = {ApJL},
  publisher = {American Astronomical Society},
  author = {Mostafavi,  Parisa and Jagarlamudi,  V. K. and Raouafi,  N. E. and Palacios,  J. C. and Allen,  R. C. and Hill,  M. E. and Ofman,  L. and Ho,  G. C.},
  year = {2025},
  month = sep,
  pages = {L35}
}

@INPROCEEDINGS{Jia2022AGU,
       author = {{Huang}, Jia and {Kasper}, Justin and {Liu}, Mingzhe and {Jagarlamudi}, Vamsee Krishna and {Larson}, Davin E. and {McManus}, Michael and {Rahmati}, Ali and {Livi}, Roberto and {Whittlesey}, Phyllis L. and {Verniero}, Jaye and {Klein}, Kristopher G. and {Niembro Hernandez}, Tatiana and {Paulson}, Kristoff W. and {Stevens}, Michael Louis and {Case}, Anthony W. and {Halekas}, Jasper S. and {Moncuquet}, Michel and {Bale}, Stuart D.},
        title = "{The Radial Evolution of Solar Wind Plasma in the Inner Heliosphere: PSP, Helios and Wind Observations}",
    booktitle = {AGU Fall Meeting Abstracts},
         year = 2022,
       series = {AGU Fall Meeting Abstracts},
       volume = {2022},
        month = dec,
          eid = {SH35B-06},
        pages = {SH35B-06},
       adsurl = {https://ui.adsabs.harvard.edu/abs/2022AGUFMSH35B..06H}
}

@ARTICLE{Maruca2013,
       author = {{Maruca}, B.~A. and {Bale}, S.~D. and {Sorriso-Valvo}, L. and {Kasper}, J.~C. and {Stevens}, M.~L.},
        title = "{Collisional Thermalization of Hydrogen and Helium in Solar-Wind Plasma}",
      journal = {Phys. Rev. Lett.},
         year = 2013,
        month = dec,
       volume = {111},
       number = {24},
          eid = {241101},
        pages = {241101},
          doi = {10.1103/PhysRevLett.111.241101},
archivePrefix = {arXiv},
       eprint = {1311.5473},
 primaryClass = {physics.space-ph},
       adsurl = {https://ui.adsabs.harvard.edu/abs/2013PhRvL.111x1101M}
}

@ARTICLE{Howes2024,
       author = {{Howes}, Gregory G.},
        title = "{The fundamental parameters of astrophysical plasma turbulence and its dissipation: non-relativistic limit}",
      journal = {J. Plasma Phys.},
         year = 2024,
        month = oct,
       volume = {90},
       number = {5},
          eid = {905900504},
        pages = {905900504},
          doi = {10.1017/S0022377824001090},
archivePrefix = {arXiv},
       eprint = {2402.12829},
 primaryClass = {astro-ph.SR},
       adsurl = {https://ui.adsabs.harvard.edu/abs/2024JPlPh..90e9004H}
}

@ARTICLE{Martinovic2020,
       author = {{Martinovi{\'c}}, Mihailo M. and {Klein}, Kristopher G. and {Kasper}, Justin C. and {Case}, Anthony W. and {Korreck}, Kelly E. and {Larson}, Davin and {Livi}, Roberto and {Stevens}, Michael and {Whittlesey}, Phyllis and {Chandran}, Benjamin D.~G. and {Alterman}, Ben L. and {Huang}, Jia and {Chen}, Christopher H.~K. and {Bale}, Stuart D. and {Pulupa}, Marc and {Malaspina}, David M. and {Bonnell}, John W. and {Harvey}, Peter R. and {Goetz}, Keith and {Dudok de Wit}, Thierry and {MacDowall}, Robert J.},
        title = "{The Enhancement of Proton Stochastic Heating in the Near-Sun Solar Wind}",
      journal = {ApJS},
         year = 2020,
        month = feb,
       volume = {246},
       number = {2},
          eid = {30},
        pages = {30},
          doi = {10.3847/1538-4365/ab527f},
archivePrefix = {arXiv},
       eprint = {1912.02653},
 primaryClass = {astro-ph.SR},
       adsurl = {https://ui.adsabs.harvard.edu/abs/2020ApJS..246...30M}
}

@article{Chandran2010,
doi = {10.1088/0004-637X/720/1/503},
url = {https://doi.org/10.1088/0004-637X/720/1/503},
year = {2010},
month = {aug},
publisher = {The American Astronomical Society},
volume = {720},
number = {1},
pages = {503},
author = {Chandran, Benjamin D. G. and Li, Bo and Rogers, Barrett N. and Quataert, Eliot and Germaschewski, Kai},
title = {PERPENDICULAR ION HEATING BY LOW-FREQUENCY ALFVÉN-WAVE TURBULENCE IN THE SOLAR WIND},
journal = {ApJ},

}

@ARTICLE{McComas1998,
       author = {{McComas}, D.~J. and {Bame}, S.~J. and {Barraclough}, B.~L. and {Feldman}, W.~C. and {Funsten}, H.~O. and {Gosling}, J.~T. and {Riley}, P. and {Skoug}, R. and {Balogh}, A. and {Forsyth}, R. and {Goldstein}, B.~E. and {Neugebauer}, M.},
        title = "{Ulysses' return to the slow solar wind}",
      journal = {GRL},
         year = 1998,
        month = jan,
       volume = {25},
       number = {1},
        pages = {1-4},
          doi = {10.1029/97GL03444},
       adsurl = {https://ui.adsabs.harvard.edu/abs/1998GeoRL..25....1M}
}

@ARTICLE{Martinovic2026,
       author = {{Martinovi{\'c}}, Mihailo M. and {Klein}, Kristopher G. and {Ofman}, Leon and {Yogesh} and {Howes}, Gregory G. and {Verniero}, Jaye L. and {Yoon}, Peter H. and {Verscharen}, Daniel and {Alterman}, Benjamin L.},
        title = "{How the Oblique Drift Instability Alters Solar Wind Heating and Constrains the Distribution of Solar Wind Observations}",
      journal = {Phys. Rev. Lett.},
         year = 2026,
        month = jun,
       volume = {136},
       number = {25},
          eid = {255201},
        pages = {255201},
          doi = {10.1103/nlq9-2g37},
archivePrefix = {arXiv},
       eprint = {2512.18485},
 primaryClass = {astro-ph.SR},
       adsurl = {https://ui.adsabs.harvard.edu/abs/2026PhRvL.136y5201M}
}

@article{Alterman2025c,
    author = {{Alterman, B. L.} and {Rivera, Y. J.} and
              {Lepri, S. T.} and {Raines, J. M.} and
              {D'Amicis, R.}},
    title = {Heavy ion abundances evolve with solar activity},
    doi = {10.1051/0004-6361/202554299},
    url = {https://doi.org/10.1051/0004-6361/202554299},
    journal = {A\&A},
    year = {2025},
    volume = {700},
    pages = {A23}
}

@ARTICLE{Starkey2024_ICME,
       author = {{Starkey}, M.~J. and {Fuselier}, S.~A. and {Dayeh}, M.~A.},
        title = "{Conditions of High Helium Concentrations in Coronal Mass Ejections}",
      journal = {JGR: Space Physics},
         year = 2024,
        month = dec,
       volume = {129},
       number = {12},
        pages = {2024JA033099},
          doi = {10.1029/2024JA033099},
       adsurl = {https://ui.adsabs.harvard.edu/abs/2024JGRA..12933099S}
}

\end{document}